\pdfoutput=1
\documentclass[11pt]{article}
\usepackage[letterpaper,top=1in,bottom=1in,left=1in,right=1in]{geometry}

\usepackage{enumitem}
\usepackage{amsmath,calc}
\usepackage{amssymb,mathtools}
\usepackage{amsthm}
\usepackage{thmtools,thm-restate}
\usepackage[kerning]{microtype}
\usepackage{comment,cprotect}
\usepackage[svgnames]{xcolor}
\usepackage[%
colorlinks,linkcolor=NavyBlue,citecolor=DarkGreen]{hyperref}
\usepackage[nameinlink,noabbrev,capitalize]{cleveref}

\usepackage[left,mathlines]{lineno}
\usepackage{bm,nicefrac,csquotes}

\usepackage{algorithm}
\usepackage[noend]{algpseudocode}

\usepackage[most]{tcolorbox}

\usepackage{tikz}
\usepackage{graphicx}
\usetikzlibrary{positioning, arrows.meta, calc, tikzmark}

\usepackage{caption}
\newtheorem{theorem}{Theorem}
\newtheorem{theorem*}{Theorem}
\newtheorem{lemma}{Lemma}

\newtheorem*{claim*}{Claim}
\newtheorem{fact}{Fact}

\newtheorem{corollary}{Corollary}
\theoremstyle{definition}
\newtheorem{remark}{Remark}
\newtheorem{claim}{Claim}
\newtheorem{observation}{Observation}
\newtheorem{definition}{Definition}
\newtheorem*{buildingblock*}{Building Block}
\newtheorem*{subroutine*}{Subroutine}

\makeatletter
\if@cref@capitalise
\crefname{observation}{Observation}{Observations}
\crefname{property}{Property}{Properties}
\crefname{case}{Case}{Cases}
\crefname{claim}{Claim}{Claims}
\crefname{fact}{Fact}{Facts}
\crefname{step}{Step}{Steps}
\crefname{requirement}{Req.}{Reqs}
\else
\crefname{observation}{observation}{observations}
\crefname{property}{property}{properties}
\crefname{case}{case}{cases}
\crefname{claim}{claim}{claims}
\crefname{fact}{fact}{facts}
\crefname{step}{step}{steps}
\crefname{requirement}{req.}{reqs}
\fi
\makeatother

\newcommand{\tO}{\tilde{O}}
\newcommand{\Tr}{\operatorname{Tr}}
\newcommand{\polylog}{\operatorname{polylog}}
\newcommand{\capc}{\operatorname{cap}}
\newcommand{\diag}{\operatorname{diag}}

\newcommand{\q}{q^*}
\newcommand{\bal}{\beta^*}

\newcommand{\Cin}{C_{\text{in}}}
\newcommand{\Cout}{C_{\text{out}}}
\newcommand{\Cfin}{C_{\text{final}}}

\newcommand{\Tsc}{T_{\operatorname{sc}}}

\newcommand{\vu}{{V \setminus U}}

\newcommand{\nH}{z}

\newcommand{\pairs}{\operatorname{pairs}}

\newcounter{sdpcount}
\newcommand{\sdptag}{%
  \stepcounter{equation}%
  \stepcounter{sdpcount}%
  \tag{SDP \thesdpcount}%
}

\newcommand{\algFC}[0]{\hyperref[bb:algFC]{\textnormal{\textsc{FairCutFlow}}}}
\newcommand{\algSC}[0]{\hyperref[bb:algSC]{\textnormal{\textsc{SparsestCutApx}}}}
\newcommand{\algSP}[0]{\hyperref[bb:algSP]{\textnormal{\textsc{SparsePrune}}}}

\newcommand{\algBalsepTerm}[0]{\hyperref[lemma:balsep]{\textnormal{\textsc{BalSep}}}}

\newcommand{\algMatching}[0]{\hyperref[bb:algMatch]{\textnormal{\textsc{Matching}}}}

\newcommand{\magicpart}{\hyperref[bb:part]{\textnormal{\textsc{PartitionCluster}}}}

\newcommand{\algCH}[0]{\hyperref[bb:algCH]{\textnormal{\textsc{ConstructHierarchy}}}}

\def\one{\mathbf{1}}
\def\P{{\mathcal{P}}}
\def\B{\mathcal{B}}
\def\X{{\mathcal{X}}}
\def\Y{{\mathcal{Y}}}
\def\C{{\mathcal{C} }}
\def\cong{\mathbf{con}}

\def\con{\mathbf{con}_e}
\def\parent{\text{par}}
\def\partialc #1{\operatorname{deg}_{#1}}
\def\pp #1{\partial #1}
\def\v #1{\bm{#1}}
\def\t{\tau^*}
\newcommand{\mb}[1]{\v{#1}}
\newcommand{\mycong}{3\log\log n\,(1+f_\P(X))/\gamma + 11 f_\P(X^{(i+1)}_e)}
\newcommand{\fcong}{6\log\log n\,(L+\log_2 n)/\gamma + 22 \log n}
\newcommand{\sa}[0]{{S \setminus U}}

\def\Z{Z}

\begin{document}

\title{Better Approximation for Sparsest Cut Oracles with Balance Guarantees}
\author{
Monika Henzinger\thanks{Institute of Science and Technology Austria (ISTA), Klosterneuburg, Austria}
\and
Robin Münk\thanks{Technical University of Munich, Germany}
\and
Harald Räcke\footnotemark[2]
}

\date{}

\makeatletter
\renewcommand{\@fnsymbol}[1]{\@arabic{#1}}
\makeatother
\maketitle

\begin{abstract}
An approximate sparsest-cut oracle is given a sparsity threshold
$\phi>0$ and either certifies that a graph has expansion at least
$\phi$ or returns a cut of sparsity at most $q\phi$, where $q$
is the approximation quality. For applications in recursive
graph decompositions, a stronger guarantee is desirable:
the oracle should only return highly unbalanced cuts if all
sufficiently balanced cuts have sparsity $\Omega(\phi)$.
Such oracles have been developed with approximation quality
$O(\log n)$ and have been used to construct expander
decompositions and hierarchical congestion approximators.

We improve the approximation quality of these oracles to
$O(\sqrt{\log n/\kappa})$ for a parameter 
$\kappa\in[c_1/\log n,c_2]$, where $c_1,c_2>0$ are
constants, with expected running time
$\tilde{O}(m+n^{1+\kappa})$. Our algorithm handles vertex-weighted instances
and builds on the SDP-based sparsest-cut framework of Arora
and Kale. 

As applications, we obtain improved hierarchical congestion
approximators and vertex-weighted expander decompositions, in expected
time $\tilde{O}(m+n^{1+\kappa})$. Our hierarchical congestion
approximators have quality $O(\log n\log\log n\sqrt{\log n/\kappa})$, which matches the best known polynomial-time
guarantee for constant $\kappa$.
For vertex-weighted expander
decompositions, we improve the polylogarithmic factor in the
inter-cluster capacity bound of previous almost-linear time
constructions from $O(\log^2 n)$ to $O(\log n\sqrt{\log n/\kappa})$.
\end{abstract}

\clearpage
\tableofcontents
\clearpage

\section{Introduction}
Given an undirected graph $G=(V,E)$ with edge capacities
$c:E\to\mathbb{R}_{>0}$ and vertex weights
$\pi:V\to\mathbb{R}_{\geq 0}$, we say that a cut
$(S,V\setminus S)$ is $\phi$-sparse if
\[
    \operatorname{cap}(S,V\setminus S)
    \leq \phi\cdot\min\{\pi(S),\pi(V\setminus S)\}\enspace,
\]
where $\pi(S)=\sum_{v\in S}\pi(v)$ and
$\operatorname{cap}(S,V\setminus S)$ denotes the total
capacity of edges crossing the cut.
The $\pi$-weighted expansion of $G$ is the minimum sparsity
over all cuts with positive weight on both sides.
Throughout, we assume that the edge capacities are polynomially bounded such that
after scaling, $c_e\in[1,n^{O(1)}]$ for all $e\in E$.

Sparse cuts identify bottlenecks in networks and
play an important role in numerous graph algorithms, including
algorithms for graph partitioning, minimum linear arrangement,
crossing number, and VLSI layout~\cite{LR99}.
Consequently, the design of efficient approximation
algorithms for
Sparsest Cut has received considerable attention.

Early approaches to approximating Sparsest Cut were based on spectral methods,
which provided relatively weak approximation guarantees. A major breakthrough
was achieved by Leighton and Rao~\cite{LR99}, who obtained an
$O(\log n)$-approximation
using a linear programming relaxation based on multicommodity flows.
A landmark result was obtained by Arora, Rao, and Vazirani~\cite{ARV04} in
2004. They
developed an $O(\sqrt{\log n})$-approximation algorithm for general graphs,
improving upon the Leighton-Rao bound. This remains the best known
approximation guarantee for Sparsest Cut in general undirected graphs.

While these results focused on improving the approximation guarantee, another
major line of research has aimed at reducing the running time of Sparsest Cut
algorithms. A central approach has been to reduce the problem to a small
number of flow computations. Two closely related techniques have emerged:
cut-matching games and multiplicative-weights methods.
The cut-matching game was introduced by Khandekar, Rao, and
Vazirani~\cite{KRV06}. In each round of this game, a cut player chooses a
bisection of the vertices, and a matching player responds with a perfect
matching across the
cut. The goal of the cut player is to ensure that the union of these matchings
quickly becomes an expander.
Khandekar, Rao, and Vazirani obtained an $O(\log^2 n)$-approximation using
$O(\log^2 n)$ single-commodity maximum-flow computations. Orecchia, Schulman,
Vazirani, and Vishnoi~\cite{OSVV08} improved the approximation
factor to $O(\log n)$, requiring the same number of rounds. They also proved
that no cut player, even
computationally unbounded, can achieve an approximation factor better than
$\Omega(\sqrt{\log n})$ within this framework. This lower bound is tight: there
is an (inefficient) cut-player strategy that achieves an
$O(\sqrt{\log n})$-approximation~\cite{She09}.

A closely related approach uses primal-dual algorithms for semidefinite
programming. Arora, Hazan, and Kale~\cite{AHK04} obtained an
$O(\sqrt{\log n})$-approximation in $\tilde O(n^2)$ time using $O(\log n)$
rounds of multiplicative weights, each involving a multicommodity flow
computation.
Arora and Kale~\cite{AK16} subsequently developed a general framework based on
matrix
multiplicative weights, obtaining an $O(\log n)$-approximation using a
polylogarithmic number of single-commodity maximum-flow computations.
Sherman~\cite{She09} improved the tradeoff between approximation quality and
running time, obtaining
an $O(\sqrt{\log n/\varepsilon})$-approximation while using
$O(n^\varepsilon\log^{O(1)}n)$ maximum-flow computations. More recently,
Kolmogorov~\cite{Kol24} simplified Sherman's algorithm and showed how to
parallelize it, retaining the same approximation guarantee and sequential
running-time bound.

These approximation algorithms can be formulated as decision oracles.
Given a sparsity threshold $\phi>0$, such an oracle either certifies
that the graph has sparsity at least $\phi$, or returns a cut of
sparsity at most $q\phi$, where $q\ge1$ is the approximation factor.

While this guarantee is sufficient for approximating Sparsest Cut, it can be
problematic when the oracle is used repeatedly in a recursive graph
decomposition. Such decompositions are central to the construction of expander
decompositions and hierarchical congestion approximators, which have become
important tools in the design of fast algorithms for graph problems, including
maximum flow and dynamic graph algorithms. In these applications, an oracle may
repeatedly return highly unbalanced sparse cuts, even when more balanced sparse
cuts exist. Consequently, the recursion may make very little progress,
requiring many expensive oracle calls on graphs of nearly the original size.

Building on ideas from~\cite{SW19,RST14}, Henzinger, Münk, and
Räcke~\cite{DBLP:conf/stoc/HenzingerMR26} introduced a stronger type of
sparsest-cut oracle with approximation factor $q=O(\log n)$. In addition to the
standard approximation guarantee, their oracle ensures that whenever it returns
a highly unbalanced sparse cut, the larger side induces an expanding subgraph.
Consequently, every sufficiently balanced cut must have sparsity
$\Omega(\phi)$. They used this stronger guarantee to construct expander
decompositions and hierarchical congestion approximators. Their algorithm is
based on a non-stop version of the cut-matching framework. Improving the
approximation factor within this framework appears difficult, as the best known
efficiently implementable cut player only guarantees an
$O(\log n)$-approximation.

In this paper, we improve the approximation guarantee of the stronger
sparsest-cut oracle introduced by Henzinger, Münk, and
Räcke~\cite{DBLP:conf/stoc/HenzingerMR26}. Our approach departs from the cut-matching framework and
instead builds
on the primal-dual SDP framework of Arora and Kale~\cite{AK16},
particularly its refinements by Sherman~\cite{She09} and
Kolmogorov~\cite{Kol24}. We extend these techniques to
obtain the additional structural guarantees required by the stronger
oracle. Our main result is the following.

\begin{theorem}\label{thm:intro-main}
Let $G=(V,E)$ be an undirected graph with $n$ vertices, $m$ edges,
and edge capacities $c_e\geq 1$ for all $e\in E$. There exist constants $c_1,c_2>0$ and
$\beta=\Omega(1/\log^5 n)$ such that the following holds.
Let $\pi:V\to\mathbb{R}_{\geq 0}$ be any vertex weighting.
For every sparsity threshold $\phi>0$ and every
$\kappa\in[c_1/\log n,c_2]$, there is a randomized algorithm that
returns a (possibly empty) set $S\subseteq V$ with
$\pi(S)\leq\pi(V\setminus S)$ and w.h.p.\ satisfies
\begin{enumerate}[itemsep=0pt]
    \item
    $\operatorname{cap}(S,V\setminus S)
    =O\bigl(\phi\sqrt{(\log n)/\kappa}\bigr)\cdot\pi(S)$,
    and
    \item
    if $\pi(S)<\beta\pi(V)$, then $G[V\setminus S]$
    has expansion at least $\phi$ with respect to $\pi$.
\end{enumerate}
The expected running time is $\tO(m+n^{1+\kappa})$.
\end{theorem}

For constant $\kappa$, this gives an $O(\sqrt{\log n})$
approximation, improving upon the $O(\log n)$ guarantee of
Henzinger, Münk, and Räcke~\cite{DBLP:conf/stoc/HenzingerMR26}, at the expense of a mildly superlinear
running time.

As a first application, we obtain improved hierarchical congestion
approximators. While hierarchical congestion approximators with
approximation factor $O(\log n\log\log n)$ are known to exist,
the best known polynomial-time construction, due to
Räcke and Shah~\cite{RS14}, achieves an approximation factor of
$O(\log^{3/2}n\log\log n)$.
More recently, Henzinger, Münk, and Räcke constructed a hierarchical
congestion approximator with approximation factor
$O(\log^2 n\log\log n)$ in near-linear time.
By refining the analysis of their construction to exploit
our improved sparsest-cut oracle, we match the approximation factor
of Räcke and Shah for constant $\kappa$, with a running time of
$\tO(m+n^{1+\kappa})$. Alternatively, one can choose $\kappa=o(1)$
and would obtain an almost linear time algorithm that nearly matches 
the currently best guarantee for polynomial time constructions.

\begin{theorem}
For the graph $G$ and every $\kappa$ as in
\cref{thm:intro-main}, there is a randomized algorithm
that, in expected time $\tO(m+n^{1+\kappa})$,
constructs a hierarchical congestion approximator
with approximation factor
\(
O(\log n\log\log n\sqrt{\log n/\kappa})
\).
\end{theorem}

Our second main application concerns expander decompositions with
respect to arbitrary nonnegative vertex weights. For unweighted
graphs, Agassy, Dorfman, and Kaplan~\cite{ADK25} obtain a
decomposition cutting at most $O(\phi\pi(V)\log^2 n)$ edges in near-linear
time, under
polynomial boundedness assumptions on the vertex weights.
For constant $\kappa$, we improve the polylogarithmic factor to
$O(\log^{3/2}n)$, while also handling capacitated graphs
and arbitrary vertex weights.

\begin{corollary}\label{cor:exp-dec}
For the graph $G$, vertex weighting $\pi$, and every $\kappa$
as in \cref{thm:intro-main}, and every $\phi>0$,
there is a randomized algorithm that computes a partition
$\mathcal P$ of $V$ such that, with high probability,
\begin{enumerate}[itemsep=0pt]
    \item
    for every $C\in\mathcal P$, the induced subgraph $G[C]$
    has expansion at least $\phi$ with respect to $\pi|_C$,
    and
    \item
    the total capacity of edges between clusters is at most
    $O\bigl(\phi\pi(V)\log n
    \sqrt{(\log n)/\kappa}\bigr)$.
\end{enumerate}
The expected running time is $\tO(m+n^{1+\kappa})$.
\end{corollary}

Additionally, we note that one of the core components of our algorithm, our new oracle for the multiplicative weights framework of Arora and Kale, can be used directly to approximate the Sparsest Cut of a graph (without accounting for balance). 
This matches the best known trade-off \cite{She09,Kol24} but allows for arbitrary vertex weights and comes with an explicit running time of $\tO(m+n^{1+\kappa})$ rather than a bound on the number of maximum flow computations.

\begin{corollary}\label{cor:sparsest-cut}
    For the graph $G$, vertex weighting $\pi$, and every $\kappa$
as in \cref{thm:intro-main}, there is a randomized algorithm to approximate the Sparsest Cut of $G$ within a factor $O\bigl(\sqrt{(\log n)/\kappa}\bigr)$ w.h.p. in expected running time $\tO(m+n^{1+\kappa})$.
\end{corollary}

Finally, regarding the sparsity of the produced sets we remark that in some cases our algorithm actually obtains a slightly stronger result than \cref{thm:intro-main} states. In particular, all the cuts that guarantee expansion of the larger side are $O(\phi)$-sparse rather than only $O(q \phi)$-sparse for $q = O(\sqrt{(\log n)/\kappa})$. 

\begin{remark}\label{rem:sparse-unbalanced}
    The set $S$ returned by the algorithm of \cref{thm:intro-main} is either
    \begin{itemize}[itemsep=0pt]
        \item $O(q \phi)$-sparse and $\pi(S) \geq \beta \pi(V)$, or
        \item $O(\phi)$-sparse and $G[V \setminus S]$ has expansion at least $\phi$ w.r.t. $\pi$.
    \end{itemize}
\end{remark}

\subsection{Technical Contribution}
While cut-matching games have been highly successful in designing fast
approximation algorithms for Sparsest Cut, SDP-based approaches currently
achieve better approximation guarantees. This motivates us to build on the
primal-dual SDP framework of Arora and Kale~\cite{AK16}. Their framework uses
the matrix multiplicative weights method to approximately solve semidefinite
programs through a sequence of oracle calls. In each iteration, the oracle
either identifies a suitable primal solution or returns a dual candidate, and
the information obtained from these calls is combined to construct an
approximate solution.

The main challenge is to adapt this framework to obtain the stronger guarantee
required by our oracle. In particular, the algorithm cannot simply
terminate upon finding an unbalanced sparse cut, since our stronger oracle may
only return such a cut if the larger side is guaranteed to have large
expansion. Thus, we need a way to continue the algorithm when an unbalanced
sparse cut is encountered, while eventually obtaining the required expansion
guarantee.

Henzinger, Münk, and Räcke~\cite{DBLP:conf/stoc/HenzingerMR26} and Agassy,
Dorfman, and Kaplan~\cite{ADK22,ADK25} obtain their results using variants of
the cut-matching game. In this framework, the cut player repeatedly proposes a
balanced partition of the vertices, while the matching player either finds a
sparse cut or routes a matching across the partition. The routed matchings are
accumulated in an auxiliary graph, which eventually becomes an expander unless
a sparse cut is found earlier.

To obtain the additional balance guarantee, these algorithms employ a non-stop
variant of the cut-matching game. Unlike the original approach of Khandekar,
Rao, and Vazirani~\cite{KRV06}, the game does not terminate when an unbalanced
sparse cut is found. Instead, a small set of vertices is removed, and the game
continues on the remaining graph. This requires transferring the auxiliary
graph and its associated routing to the smaller vertex set. Maintaining these
structures throughout the vertex removals makes the algorithms technically
involved.

An alternative approach was introduced in~\cite{CGL+20}. Rather
than removing vertices during the cut-matching game, this approach adds
artificial edges whenever the matching player encounters an unbalanced sparse
cut. These additional edges allow the matching player to return a matching
instead of the sparse cut, so that the cut-matching game can continue without
modifying its vertex set. Once the game has terminated, a pruning procedure
removes the artificial edges together with a small set of vertices, ensuring
that the remaining graph still has large expansion. Thus, vertex removals are
deferred until the end of the algorithm, avoiding the need to maintain the
state of the game under a changing vertex set.

We adapt the idea of introducing artificial edges to the
SDP-based framework of Arora and Kale. In the standard
application of this framework to Sparsest Cut, the oracle
attempts to construct a flow satisfying certain conditions.
If this fails, it identifies a sparse cut, which is returned
as the output of the algorithm. For our stronger oracle,
however, an unbalanced sparse cut is not a valid output
unless the larger side is guaranteed to have large expansion.
Instead of terminating when such a cut is encountered,
we add artificial edges to the graph that allow the oracle
to construct a suitable flow response. The MMWU process
can then continue without removing any vertices from the
graph.

This approach requires a substantial extension of the
Arora-Kale framework. In the SDP formulation of Sparsest
Cut, the graph is represented by the objective matrix.
Consequently, adding artificial edges changes the objective
function of the underlying SDP. The standard Arora-Kale
framework, however, assumes a fixed objective function
throughout the MMWU process. We extend the framework to
allow the objective matrix to be updated between iterations,
provided that these updates are positive semidefinite.
In particular, the oracle responses obtained in earlier
iterations must remain useful even though they were
computed with respect to a different objective matrix.
We show that the MMWU analysis can be adapted to this
setting, yielding the usual primal-dual guarantees with
respect to the final objective matrix.

After the MMWU process terminates, we need to remove the
artificial edges while preserving expansion on a large
subset of the vertices. Standard expander-pruning procedures,
such as that of Saranurak and Wang~\cite{SW19}, can be used
to identify a large expanding subgraph. However, they do
not necessarily guarantee that the vertices removed during
pruning form a sparse cut in the original graph. This is
essential for our stronger sparsest-cut oracle, which must
return a sparse cut whose larger side has large expansion.
We therefore develop a different pruning procedure that
removes the artificial edges, possibly together with some
additional vertices, while ensuring both that the remaining
graph has large expansion and that the removed vertices
form a sparse cut.

We achieve this using two applications of a fair-flow
algorithm. The first follows the general approach of
Saranurak and Wang: it attempts to reroute the flow
previously carried by the artificial edges and identifies
a set $U$ such that the remaining set $X=V\setminus U$ is large
and expanding in the original graph.
However, the cut $(U,X)$ need not
be sparse. We therefore perform a second fair-flow
computation that sends flow from $U$ to $X$. This computation
identifies a set $P$ such that the cut
$(P,V\setminus P)$ is sparse. At the same time,
the fairness guarantees ensure that the graph induced by
$V\setminus P$ has large expansion, as the remaining vertices of $U$
are well connected to the remaining vertices of $X$.

A second challenge is to extend the SDP-based approach
to vertex-weighted Sparsest Cut. We formulate a weighted
version of the sparsest-cut SDP and adapt the oracle
construction of Kolmogorov~\cite{Kol24} to arbitrary
nonnegative vertex weights. This requires a further
extension of the Arora--Kale framework. While the
standard framework assumes a trace constraint
$\operatorname{Tr}(X)\leq\tau$, our weighted formulation
leads to a more general constraint
$D\bullet X\leq\tau$, where $D$ is positive definite.
We extend the matrix multiplicative weights analysis
to handle this constraint without weakening the
approximation guarantees. 
These extensions are essential for our applications, which
require sparsest-cut oracles for nonuniform vertex weights.

Finally, our application to hierarchical congestion approximators
requires a refined analysis of the construction by Henzinger,
Münk, and Räcke~\cite{DBLP:conf/stoc/HenzingerMR26}.
Their analysis yields a congestion approximator of quality
$O(q\log n\log\log n)$ when using a sparsest-cut oracle
with a balance guarantee and approximation quality
$q\geq\log n$.
In particular, their analysis does not exploit improvements
in the oracle's approximation quality below $O(\log n)$.
We show that the same construction admits a sharper analysis
that allows us to exploit the improved approximation quality
of our sparsest-cut oracle.

\subsection{Further Related Work}
\paragraph{Sparsest Cut.}
For restricted graph classes, stronger approximation
guarantees are known. In particular, constant-factor
approximations are possible for graphs excluding a fixed
minor~\cite{KPR93}, including planar graphs. For the latter,
Rao~\cite{Rao92} obtained an $O(\log n)$-approximation in
nearly linear time and a $3.5$-approximation in nearly
quadratic time. More recently, Abboud, Cohen-Addad, and
Klein~\cite{ACK20} improved this to a $3.3$-approximation
in nearly linear time.

\paragraph{Expander Decompositions.}
An expander decomposition partitions the vertices of a graph
into clusters that induce expanding subgraphs, while ensuring
that only a small number of edges connect different clusters.
Saranurak and Wang~\cite{SW19} developed an algorithm
that computes a decomposition into $\phi$-expanders
while removing at most $O(\phi m\log^3 n)$ edges,
in time $\widetilde{O}(m/\phi)$.

Li, Nanongkai, Panigrahi, and Saranurak~\cite{LNPS23}
introduced the notion of fair cuts and used it to
obtain expander decompositions with
$\widetilde{O}(\phi m)$ inter-cluster edges in
$\widetilde{O}(m)$ time, eliminating the polynomial
dependence on $1/\phi$ in the running time.
Fair cuts are also an important tool in our algorithm.
Agassy, Dorfman, and Kaplan~\cite{ADK22} improved
the number of inter-cluster edges to
$O(\phi m\log^2 n)$ using a spectral cut player.
More recently, they extended their approach to
nonuniform vertex measures~\cite{ADK25}.

More recently, Bansal, Jambulapati, and
Saranurak~\cite{BJS26} obtained a decomposition
with at most a $\phi\log^{1+o(1)}n$ fraction of
inter-cluster edges, while guaranteeing that
every remaining component is a $\phi$-flow-expander,
a stronger requirement than ordinary cut expansion.
Their algorithm runs in polynomial time.

\paragraph{Congestion Approximators.}
A congestion approximator estimates the minimum congestion
required to route a collection of demands in a graph.
Its approximation quality measures the worst-case ratio
between the optimal congestion and the estimate.
A hierarchical congestion approximator is based on a
hierarchy of nested vertex partitions, which defines
an associated tree. The congestion required to route
the demands in this tree approximates their optimal
congestion in the original graph.

Räcke~\cite{Rae02} introduced hierarchical congestion approximators for
multicommodity demands, establishing the existence of constructions with
approximation quality $O(\log^3 n)$. Harrelson, Hildrum, and Rao~\cite{HHR03}
improved this to $O(\log^2 n\log\log n)$ and gave a polynomial-time
construction. Räcke, Shah, and Täubig~\cite{RST14} developed construction
algorithms that run in almost linear time and guarantee an approximation
quality of $O(\log^4 n)$. Subsequently, Peng~\cite{Pen16} improved the running
time of this construction to nearly linear time.
For single-commodity demands, Räcke and Shah~\cite{RS14}
gave a polynomial-time construction with approximation
quality $O(\log^{3/2}n\log\log n)$.
 More recently, Henzinger, Münk,
and Räcke~\cite{DBLP:conf/stoc/HenzingerMR26} and, independently, Agassy,
Dorfman, and Kaplan~\cite{ADK26} obtained quality $O(\log^2 n\log\log n)$ in
nearly linear time for single-commodity demands.
Complementing these theoretical results, a random-walk-based algorithm was introduced as a scalable approach for computing
expander decompositions and congestion approximators in practice~\cite{HHMRV24}. An improved and parallelizable version of this algorithm, with a refined analysis and implementation, can be found in~\cite{Mun26}.

\section{Preliminaries}
\paragraph{Graphs.} We are given an undirected graph $G=(V,E)$ with $|V| = n$
and $|E|=m$. Without loss of generality we assume throughout the paper that the
graph is connected as otherwise a Sparsest Cut can easily be computed in linear
time. For an edge $e\in E$, $\capc(e)=c_e$ describes the \emph{capacity} of the
edge. We extend this function to all vertex pairs, by defining $\capc(u,v)=0$
if $u=v$, $\capc(u,v)=\capc(\{u,v\})$ if $\{u,v\}\in E$ and $\capc(u,v)=0$
otherwise.

We use $W:=\sum_{e\in E}c_e$ to denote the total edge capacity.
We assume that edge capacities are polynomially bounded, i.e., after scaling, all input
edges have capacity in $[1,n^{O(1)}]$, and thus $W\leq n^{O(1)}$.
During the algorithm, we may consider graphs that have edges of capacity less than $1$, but
we ensure that all capacities are always at least $1/n^{O(1)}$.

For vertices $u,v\in V$, let
\(
    L_{uv}=(e_u-e_v)(e_u-e_v)^\top
\)
be the Laplacian of a unit-capacity edge,
where $e_v$ denotes the $v$-th unit vector.
Note that $L_{uu}= 0$. The Laplacian of a graph is then given as
\(
    C = \sum_{\{u, v\}\in E} \capc(u, v) L_{uv}
\).

A \emph{cut} usually refers to an edge set $E(S,V \setminus S)$ for a
vertex set $S \subset V$, but, by abuse of notation, we sometimes also refer to
the set $S$ itself as a cut. For $S \subseteq V$ we use $G[S]$ to denote the subgraph induced by the vertices in
$S$.

\paragraph{Sequences.}
For a vertex sequence $p=(p_1,\ldots,p_k)$,
let $|p|:=k$ denote its number of vertices,
and define the multiset
\(
    \pairs(p):= 
    \bigl\{\!\bigl\{\{p_s,p_{s+1}\}: 1\leq s<|p|,\ p_s\ne p_{s+1}\bigr\}\!\bigr\}
\).
We write $\mathcal P_n$ for the set of vertex
sequences of length at most $c_{\P}n$ for some constant $c_{\P}$ to be chosen
later. 
An important property of sequences in $\P_n$ is that consecutive elements are 
not necessarily connected by edges in a graph.

\paragraph{Vertex weight functions.} We call a function
$x:V \rightarrow {\mathbb R}$ a \emph{(vertex) weight function} for the vertices
of $V$. Let $S \subseteq V$. Then $x(S) = \sum_{v \in S} x(v)$. For an edge set $F\subseteq E$, let $\deg_F(v)$ be the sum of the
capacities of the edges of $F$ incident to $v$, and write $\deg(v):=\deg_E(v)$.

We use
$x|_S: V \rightarrow {\mathbb R}$ to denote the function where $x|_S(v) = x(v)$
for $v \in S$ and $x|_S(v) = 0$ for $v \not\in S$. Given two weight functions
$x$ and $x'$ we use $x \le x'$ when $x(v) \le x'(v)$ for all $v \in V$ and use
$|x|$ to be the function where $|x|(v) = |x(v)|$ for all $v \in V$. 

\paragraph{Flows.} A \emph{demand} or \emph{demand function} is a vertex weight
function $d$ such that $\sum_{v \in V} d(v) = 0.$ { A flow
  $f:V \times V \rightarrow \mathbb{R}$ satisfies $f(u,v) = -f(v,u)$ for all
  $u,v \in V$ and $f(u,v) =0$ for all pairs $\{u,v\}\notin E$. A flow is
  \emph{feasible} if $\capc(u,v)\ge |f(u,v)|$ for all $\{u,v\}\in E$. If
  $f(u,v) >0$ then we say that \emph{flow mass is routed from $u$ to $v$}. For
  each vertex $u \in V$ the \emph{net-flow out of $u$} is
  $f(u) = \sum_{v \in V} f(u,v)$, i.e., the total flow mass routed from $u$ to
  its neighbors in $G$ minus the total flow mass routed from its neighbors to
  $u$.}
The \emph{net-flow into $u$} is $-f(u)$. 

A flow \emph{routes a demand}
$d$ if the net-flow out of each vertex $v$ is $d(v) \in \mathbb R$ (which might be negative in which case the net-flow into $v$ is positive). For
$S \subseteq V$, a flow within an induced sub-graph $G[S]$ routes
$d:V\rightarrow\mathbb{R}$ if the net-flow out of each vertex $v$ is $d(v)$ and $d(v) = 0$ for all $v \not\in S$.

Given two vertex weight functions $\mb{s},\mb{t}: V\rightarrow\mathbb{R}$ with $\sum_v \v{s}(v) = \sum_v \v{t}(v)$, we say that a flow $f$ is
an $(\mb{s},\mb{t})$-flow if it routes the demand $\mb{s}-\mb{t}$. If $|f(u,v)| \le c \cdot \capc(u,v)$ for all $u,v \in V$, then $f$ has \emph {congestion $c$}. If $c=1$, then $f$ is feasible. 

\bigskip We also use a path-based representation of flows. A \emph{path flow}
$\mathcal F=(f_p)_{p\in\mathcal P_n}$ assigns a nonnegative value $f_p$ to each
vertex sequence $p$. For distinct vertices $i,j$, the \emph{load} induced on $\{i,j\}$ is
$
f_{ij}:=\sum_{p\in\mathcal P_n}
\sum_{e\in\operatorname{pairs}(p), \, e=\{i,j\}}f_p.
$
Thus each traversal is counted with multiplicity, and consecutive
repetitions contribute no load. For an edge $e=\{i,j\}$, we
also write $f_e$ instead of $f_{ij}$. The path flow is \emph{feasible} if
$f_{ij}\leq\capc(i,j)$ for every vertex pair $\{i,j\}$, where $\capc(i,j)=0$
for non-edges. Note that the above definition defines flows along \emph{vertex
  sequences}. However, a flow can only be feasible if its sequences $p$ with
$f_p>0$ only contain consecutive vertices that are equal or connected by
an edge.

For vertices $i,j$, let
\(
    \mathcal F_{ij}:=
    \sum_{p:\{p_1,p_{|p|}\}=\{i,j\}}f_p
\)
denote the total flow between the endpoints $i$ and $j$.
The \emph{endpoint load} at vertex $i$ is
$\sum_{j\ne i}\mathcal F_{ij}$.
We say that $\mathcal F$ is \emph{$d$-bounded}
with respect to $\pi$ if
$\sum_{j\ne i}\mathcal F_{ij} \leq d\pi(i)$ for every $i\in V$.
Finally, we define its \emph{demand Laplacian}
by
\(
    D_{\mathcal F}:=
    \sum_{\{i,j\}\in\binom{V}{2}}
        \mathcal F_{ij}L_{ij}
\). Further we define the \emph{edge-load Laplacian} as 
\(
    F:=
    \sum_{\{i,j\}\in\binom{V}{2}}
        f_{ij}L_{ij}
\).

\paragraph{Expansion.}
We call $G=(V,E)$ \emph{$\v{\pi}$-expanding with quality $q>0$}, if every set
$X\subseteq V$ with $\v{\pi}(X)\le\v{\pi}(V \setminus X)$ fulfills
$\capc(X,V\setminus X)\ge q\cdot\v{\pi}(X)$. If this holds for $q=1$, we just call the
graph \emph{$\v{\pi}$-expanding.} Note that the larger $q$, the stricter the
requirement. For $S \subset V$, we say that \emph{$G[S]$ is $\v{\pi}$-expanding
  with quality $q$} if it is $\v{\pi}|_S$-expanding with quality $q$. A cut $X$ with
$\v{\pi}(X)\le\v{\pi}(V \setminus X)$ is \emph{$q \cdot \v{\pi}$-sparse}
if $\capc(X,V \setminus X) \le q \cdot \v{\pi}(X)$. There is an equivalent characterization of
expansion using flows. The following lemma is due to a simple application
of the max-flow min-cut theorem.
\begin{lemma}\label{lem:cutflow}
A graph $G=(V,E)$ is $\v{\pi}$-expanding with quality $q$ iff every
demand function $\v{d}$ with $|\v{d}|\le\v{\pi}$ can be routed with congestion
at most $1/q$.
\end{lemma}

\paragraph{Matrices.}
A \emph{density matrix} $P \in \mathbb{R}^{n \times n}$ for a positive integer
$n$ is a positive semidefinite matrix with unit trace, i.e.,
$\sum_{i=1}^n p_{i,i} = 1$. For a symmetric matrix $M$, we write
$\lambda_{\min}(M)$ for its smallest eigenvalue and $\|M\|_2$ for its
spectral norm. For symmetric matrices $A$ and $B$ of the same size, we write
$A\bullet B:=\Tr(AB)$ for their Frobenius inner product and $A\preceq B$
when $B-A$ is positive semidefinite.

\begin{definition}[Fair Cut/Flow Pair]\label{def:fair-cut}
Let $G=(V,E)$ be a graph with nonnegative edge capacities $\capc$ and let
$s$ and $t$ be two nonnegative vertex weight functions. For
any parameter $\omega \geq 1$, we say that a set $U \subseteq V$ and a feasible
flow $f$ is an $\omega$-fair ($s$,$t$)-cut/flow pair $(U,f)$
if the following hold
\begin{enumerate}
    \item net sources do not send too much:\hfill\\
    for each vertex $v$ with $s(v)-t(v)\ge0$: $0\le f(v)\le s(v)-t(v)$\label[property]{prop:fc:net-s}

    \item net targets do not absorb too much:\hfill\\
     for each vertex $v$ with $s(v)-t(v)\le0$: $0\ge f(v)\ge s(v)-t(v)$\label[property]{prop:fc:net-t}

    \item net sources in $V\setminus U$ are nearly saturated:\hfill\\
     for each vertex $v$ with $s(v)-t(v)\ge0$, $v \in V \setminus U$: $f(v)\ge (s(v)-t(v))/\omega$
     \label[property]{prop:fair-cut:generate}

    \item net targets in $U$ are nearly saturated:\hfill\\
     for each vertex $v$ with $s(v)-t(v)\le0$, $v \in U$: $f(v)\le (s(v)-t(v))/\omega$
     \label[property]{prop:fair-cut:absorb}

    \item edges from $U$ to $V \setminus U$ are nearly saturated:\hfill\\
      each edge $\{u,v\} \in E(U, V \setminus U)$  with $u\in U$ and
      $v \in V \setminus U$ sends at least $\capc(u, v)/\omega$
      flow in the direction from $u$ to $v$. In particular, no flow is sent in
      the reverse direction on these
      edges. \label[property]{prop:fair-cut:cross-cut}
    \end{enumerate}
 An \emph{$\omega$-fair $(s,t)$-cut $U$ in $V$} is a vertex set for
    which a flow $f$ exists such that $(U,f)$ is an
    $\omega$-fair ($s$,$t$)-cut/flow pair in $V$.
\end{definition}

\begin{subroutine*}[\algFC$(G, s, t, \omega)$]\label{bb:algFC}
    Given a capacitated graph $G = (V, E)$, two nonnegative vertex weight functions $s, t$, and a fairness parameter $\omega \geq 1$, the algorithm \algFC{} outputs an $\omega$-fair $(s, t)$-cut/flow pair $(U, f)$.
\end{subroutine*}

We call an instance $(G,s,t)$ of \algFC{} \emph{polynomially bounded} if all edge capacities of $G$ and all nonzero values of $|s-t|$ lie within a factor $n^{O(1)}$ of each other.

\begin{theorem}[\cite{LNPS23}]\label{thm:fair-cut}
    For every $\omega\in(1,2]$, there is an algorithm for \algFC$(G,s,t,\omega)$ that succeeds with high probability and, on polynomially bounded instances with $m$ edges, takes time $\tO(m/(\omega-1)^3)$.
\end{theorem}

The algorithm of \cite{LNPS23} only computes the cut; they remark that a corresponding flow can be obtained within the same time bound using Sherman's approximate maximum flow algorithm~\cite{She17}. Their result is stated for a single source and a single sink vertex. As in~\cite{DBLP:conf/stoc/HenzingerMR26}, we reduce to this case by adding a super-source and a super-sink, and connecting each vertex $v$ to the super-source by an edge of capacity $s(v)-t(v)$ if $s(v)>t(v)$, and to the super-sink by an edge of capacity $t(v)-s(v)$ if $s(v)<t(v)$. For polynomially bounded instances, the resulting graph has a polynomially bounded capacity ratio.

In this paper, we always use the constant fairness parameter $\omega = 2$. Hence, by the above theorem, \algFC{} takes time $\tO(m)$ on polynomially bounded instances with $m$ edges.
We use the following known properties of fair cuts.

\begin{claim}[Lemma 7 in \cite{DBLP:conf/stoc/HenzingerMR26}]\label{claim:fair-cut-ineq}
If $U$ is an $\omega$-fair $(\bm{s},\bm{t})$-cut in $G=(V,E, \capc)$, then each of the following holds

\begin{enumerate}
    \item $\capc(U, V\setminus U) + \bm{t}(U) \leq \omega \cdot \bm{s}(U)$ \label[property]{prop:fc-cap-u}
    
    \item $\capc(U, V\setminus U) + \bm{s}(\vu) \leq \omega \cdot \bm{t}(\vu)$\label[property]{prop:fc-cap-vu}

    \item for all $A \subseteq U$: \quad
    $\capc(A, \vu) + \bm{t}(A) \leq \omega \cdot \big( \bm{s}(A) + \capc(A,
    U \setminus A) \big)$\label[property]{prop:fc-cap-ua}

  \item for all $B \subseteq \vu$: \quad $\capc(B, U) + \bm{s}(B) \leq \omega \cdot \big( \bm{t}(B) + \capc(B, (\vu) \setminus B) \big)$. \label[property]{prop:fc-cap-vua}
\end{enumerate}
\end{claim}

\section{Generalized Primal-Dual for SDPs}
\label{sec:arorakale}
\subsection{The Arora-Kale Framework: A Short Overview}

We follow the approach of Arora and Kale for approximately solving
SDPs via a Matrix Multiplicative Weights Update (MMWU) framework.
The MMWU method can be viewed as a repeated game
in which, at each iteration $t$, the \emph{MMWU-player}
chooses a density matrix $P^{(t)}$, while an adversary
chooses a symmetric matrix $M^{(t)}$, called the
\emph{loss matrix}. The MMWU-player then incurs
a loss of $M^{(t)}\bullet P^{(t)}$.
The following theorem bounds the cumulative loss
of the MMWU-player in this game.

\begin{theorem}[Matrix Multiplicative Weights]\label{theorem:mmw}\cite{AK16}
For any $T \geq 1$, $0 < \eta \leq 1$ and any sequence of
symmetric loss matrices
$M^{(1)}, \ldots, M^{(T)} \in \mathbb{R}^{n \times n}$ with
$\|M^{(t)}\|_2 \leq 1$ for every $t$, the Matrix Multiplicative
Weights Algorithm produces density matrices
$P^{(1)}, \ldots, P^{(T)}$ such that
\begin{equation}
    \sum_{t=1}^T M^{(t)} \bullet P^{(t)}
    \leq
    \lambda_{\min}\Big(\sum_{t=1}^T M^{(t)}\Big)
    + \eta T + \frac{\ln n}{\eta}
    \enspace .
\end{equation}
\end{theorem}
The theorem gives a \emph{regret bound}, comparing
the cumulative loss of the MMWU player with that
of the best fixed density matrix chosen in hindsight.
The left-hand side is the cumulative loss incurred
by the MMWU player, while the first term on the
right-hand side is the minimum cumulative loss
achievable by any fixed density matrix $P$.
Indeed,
$\lambda_{\min}(\sum_t M^{(t)}) =
\min_{P \succeq 0,\Tr[P]=1}
\{\sum_t M^{(t)} \bullet P\}$.\footnote{This follows
  since $M \bullet P \geq \lambda_{\min}(M)$ for every density matrix $P$,
  with equality for $P=vv^\top$, where $v$ is a unit eigenvector corresponding
  to $\lambda_{\min}(M)$.}

\paragraph{Setting up the generalized primal-dual framework.}
We now formally define the setup for the primal-dual algorithm. Consider the
following minimization SDP with $m$ symmetric constraint matrices $A_j$,
$j\in[m]$, where the last constraint is a normalization $D\bullet X\leq\tau$
for some positive definite matrix $D\succ 0$ and some $\tau > 0$. Equivalently,
the normalization is encoded by setting $A_m=-D$ and $b_m=-\tau$. Throughout
the paper, we assume that $D=-A_m$ and $\tau=-b_m$ are fixed. 

\makeatletter
\let\sdplabel\label
\newcommand{\manualtag}[2]{%
  \begingroup
    \phantomsection%
    \def\@currentlabel{#1}%
    \sdplabel[equation]{#2}%
  \endgroup
  \text{(#1)}%
}
\makeatother

\noindent
\begin{minipage}[t]{0.45\textwidth}
\begin{equation*}
\begin{array}{@{}rr@{\,}c@{\,}l@{~}c@{~}l@{}}
          \min & C   &\bullet &X \\[0.3em]
   \text{s.t.} & A_j &\bullet &X & \geq & b_j \quad \forall j\in[m-1]\\[0.3em]
               & D   &\bullet &X & \leq & \tau\\[0.3em]
\manualtag{Primal}{sdp:primal}& && X & \succeq & 0
\end{array}
\end{equation*}
\end{minipage}%
\hfill
\begin{minipage}[t]{0.45\textwidth}
\begin{equation*}
\begin{array}{@{}rr@{~}c@{~}l@{}}
\max        & \sum_{j=1}^{m} b_jy_j \\[0.3em]
\text{s.t.} & \sum_{j=1}^{m} y_j A_j &\preceq &C\\[0.3em]
            & y_j &\geq &0 \quad \forall j\in[m]\\[0.3em]
            &&&\hspace*{5em}\manualtag{Dual}{sdp:dual}
\end{array}
\end{equation*}
\end{minipage}

\bigskip

We first explain the primal-dual framework for the special case
$D=I$, where the \emph{normalization constraint} $D \bullet X \le \tau$ becomes
$\Tr[X]\leq\tau$. This is the setting studied by Arora and Kale
in \cite{AK16}.
For a target value $\alpha>0$ and approximation parameter
$0<\epsilon\leq 1$, the algorithm implements an approximate
decision procedure: it either finds a primal solution of value
at most $\gamma\alpha$, for some approximation factor
$\gamma\geq 1$, or constructs a dual solution of value at least
$(1-\epsilon)\alpha$.

In each iteration $t$, MMW produces a density matrix $P^{(t)}$.
An oracle is then asked to find dual variables $y^{(t)}\geq 0$
and an auxiliary matrix $F^{(t)}\preceq C$ such that
\begin{equation}
    \sum_{j=1}^m b_j y_j^{(t)}\geq\alpha
    \quad\text{and}\quad
    \Big(F^{(t)}-\sum_{j=1}^m y_j^{(t)}A_j\Big)
        \bullet P^{(t)}\geq 0.
\label{eqn:oracleconditionA}
\end{equation}
Define the \emph{feedback matrix}
$\Z^{(t)}:=F^{(t)}-\sum_j y_j^{(t)}A_j$.
The \emph{width} of the oracle is a bound $\rho$ on the
spectral norm of these matrices, i.e.,
$\|\Z^{(t)}\|_2\leq\rho$ in every iteration.
Since the number of MMWU iterations depends
quadratically on $\rho$, keeping the width small
is crucial for efficiency.
Allowing the oracle to choose an auxiliary matrix
$F^{(t)}\preceq C$, rather than requiring $F^{(t)}=C$,
can substantially reduce the width and thereby
improve the running time.

The density matrix $P^{(t)}$ can be viewed as a normalized
primal candidate solution: Note that $X^{(t)}=\tau P^{(t)}$ is positive
semidefinite and satisfies the normalization constraint,
although it need not satisfy the remaining primal constraints.
The oracle response \enquote{\emph{refutes}} this candidate
in the sense that either it is not
primal feasible or its objective value is at
least $\alpha$. Indeed, if $X^{(t)}$ is primal
feasible, then
\begin{equation*}
\begin{split}
C\bullet X^{(t)}&\geq F^{(t)}\bullet X^{(t)}
=\textstyle\sum_j y_j^{(t)}(A_j\bullet X^{(t)})
  +\Z^{(t)}\bullet X^{(t)}\\
&\geq b^\top y^{(t)}+\Z^{(t)}\bullet X^{(t)}
\geq\alpha + \tau (\Z^{(t)}\bullet P^{(t)})  \ge \alpha.
\end{split}
\end{equation*}
Thus, the oracle response rules out the possibility that
$X^{(t)}$ is primal feasible with objective value strictly
below $\alpha$. 

If the oracle cannot produce such a response, it is required
to return an approximate primal certificate (e.g., a cut of
sparsity at most $\gamma\alpha$ in the sparsest-cut
application), and the algorithm terminates.

Otherwise, assuming $\|\Z^{(t)}\|_2\leq\rho$, we use
$M^{(t)}=\Z^{(t)}/\rho$ as the loss matrix for MMW
and proceed to the next iteration.

Suppose the oracle succeeds in all $T$ iterations.
By the oracle condition (\cref{eqn:oracleconditionA}), we have
$M^{(t)}\bullet P^{(t)}\geq0$ for every $t$.
Hence, the regret bound from \cref{theorem:mmw} implies
\[
0\leq\sum_t M^{(t)}\bullet P^{(t)}
\leq\lambda_{\min}\Big(\sum_t M^{(t)}\Big)
    +\eta T+\frac{\ln n}{\eta}.
\]
Rearranging and substituting $M^{(t)}=\Z^{(t)}/\rho$
gives
\[
\lambda_{\min}\Big(\frac1T\sum_t \Z^{(t)}\Big)
\geq-\rho\Big(\eta+\frac{\ln n}{\eta T}\Big).
\]
Choosing
\[
\eta=\frac{\epsilon\alpha}{2\rho\tau},
\qquad
T=\left\lceil
\frac{4\rho^2\tau^2\ln n}{\epsilon^2\alpha^2}
\right\rceil
\]
ensures that the right-hand side is at least
$-\epsilon\alpha/\tau$, assuming
$\rho\geq\epsilon\alpha/(2\tau)$.

Consequently, with
$\bar y=\frac1T\sum_t y^{(t)}$ and
$\bar F=\frac1T\sum_t F^{(t)}$, we obtain
\[
b^\top\bar y\geq\alpha,
\qquad
\sum_j\bar y_j A_j
\preceq\bar F+\frac{\epsilon\alpha}{\tau}I
\preceq C+\frac{\epsilon\alpha}{\tau}I.
\]
Since $A_m=-I$ and $b_m=-\tau$, increasing
$\bar y_m$ by $\epsilon\alpha/\tau$ gives an
exactly feasible dual solution $y^*$ satisfying
\[
b^\top y^*
\geq\alpha-\epsilon\alpha
=(1-\epsilon)\alpha.
\]

\subsection{Extensions of the Framework}
We extend the Arora-Kale framework in two ways.
First, we extend it to SDPs with a general
normalization $D\bullet X\leq\tau$, where $D\succ0$,
rather than the standard trace normalization
$\Tr[X]\leq\tau$.
 We show that the primal-dual
algorithm can be adapted so that every candidate $X^{(t)}$
passed to the oracle satisfies
$D\bullet X^{(t)}=\tau$.
This allows the oracle to work directly with the more
general normalization, while the underlying MMW algorithm
remains unchanged.

Second, we allow the oracle to modify the objective matrix.
In iteration $t$, the oracle receives the current objective
matrix $C^{(t)}$ and may return an updated matrix
$C^{(t+1)}\succeq C^{(t)}$.
Starting from $C^{(1)}=C_{\mathrm{orig}}$, this produces
a sequence
\[
C_{\mathrm{orig}}=C^{(1)}
\preceq C^{(2)}\preceq\cdots
\preceq C^{(T+1)}=C_{\mathrm{final}}.
\]
If the oracle succeeds in every iteration, the algorithm
produces a feasible dual solution certifying an approximate
lower bound on the optimum for the final objective
$C_{\mathrm{final}}\bullet X$.

We now formalize these extensions and show that the resulting algorithm retains
the guarantees of the standard Arora–Kale framework.

\subsection{The Primal-Dual Algorithm}

\paragraph{Reduction to trace normalization.}
We first show how an SDP in the form of \eqref{sdp:primal}
with a general normalization matrix $D\succ0$ can be
reduced to an equivalent \emph{trace-normalized formulation},
i.e., one with normalization $\Tr[Y]\leq\tau$.

We refer to the given SDP as the \emph{original formulation}.
Since $D\succ0$, it has a unique positive definite
square root $D^{1/2}$, which is invertible. Let $\Gamma=D^{-1/2}$.
 We obtain the trace-normalized
formulation by the change of variables
\[
    Y=D^{1/2}XD^{1/2},
    \qquad X=\Gamma Y\Gamma.
\]
For each constraint matrix $A_j$ and the objective matrix
$C$, define
\[
    \widetilde A_j=\Gamma A_j\Gamma,
    \qquad \widetilde C=\Gamma C\Gamma.
\]
The resulting trace-normalized formulation is
\begin{equation}
\sdptag\label{sdp:transformed}
\begin{array}{rcll}
& \min & \widetilde C \bullet Y \\[0.3em]
& \text{s.t.}
& \widetilde A_j \bullet Y \geq b_j
& \forall j \in [m-1], \\[0.3em]
&& \Tr[Y] \leq \tau \\[0.3em]
&& Y \succeq 0.
\end{array}
\end{equation}
To establish the equivalence of the two formulations,
we first recall that positive semidefiniteness is
preserved under multiplication by an invertible matrix.

\begin{fact}\label{fact:loewner}
For any symmetric matrix $B\in\mathbb{R}^{n\times n}$
and invertible matrix $R\in\mathbb{R}^{n\times n}$,
$B\succeq0
    \Leftrightarrow
    R^\top B R\succeq0$.
\end{fact}

\begin{proof}
Recall that a symmetric matrix $B$ is positive
semidefinite if and only if it admits a Gram
factorization $B=U^\top U$.
If $B\succeq0$, then $R^\top B R=(UR)^\top(UR)\succeq0$ as positive semidefiniteness is
preserved under multiplication by an invertible matrix.
Conversely, if $R^\top B R\succeq0$, then
$B=(R^{-1})^\top(R^\top B R)R^{-1}\succeq0$.
\end{proof}

\noindent
The following lemma formally shows that the original version and
the trace-normalized version of the SDP are equivalent.
\begin{lemma}\label{claim:sdp-equivalence}
The change of variables $Y=D^{1/2}XD^{1/2}$
defines a bijection between the feasible solutions
of the original and trace-normalized formulations
that preserves objective values.
\end{lemma}

\begin{proof}
For any $X$, let $Y=D^{1/2}XD^{1/2}$.
Since $D^{1/2}$ is invertible with inverse
$\Gamma=D^{-1/2}$, this change of variables is a
bijection with inverse $X=\Gamma Y\Gamma$.

For symmetric matrices $B_1$ and $B_2$ of the same size,
the trace identity gives $B_1\bullet B_2=\Tr[B_2B_1]$.
For any symmetric matrix $B$, writing
$\widetilde B=\Gamma B\Gamma$, we obtain
\begin{equation*}\label{eq:translation}
    \widetilde B\bullet Y
    =\Tr
      [\Gamma B\Gamma D^{1/2}XD^{1/2}]
    =\Tr[BX]
     =B\bullet X.
\end{equation*}
In particular,
$\widetilde C\bullet Y=C\bullet X$,
so the objective values coincide.
Furthermore,
$\widetilde A_j\bullet Y=A_j\bullet X$
for every $j$, and $D\bullet X =\Tr[Y]$.
Thus, all linear constraints are preserved.

Finally, since $D^{1/2}$ is invertible,
\cref{fact:loewner} implies that
$X\succeq0$ if and only if
$Y=D^{1/2}XD^{1/2}\succeq0$.
Consequently, $X$ is feasible for the original
formulation if and only if $Y$ is feasible for the
trace-normalized formulation, and corresponding
solutions have the same objective value.
\end{proof}

We use MMWU on the trace-normalized formulation.
To translate its width requirement back to the original
formulation, consider the feedback matrix
$Z=F-\sum_j y_jA_j$
for dual variables $y$ and an auxiliary matrix $F$.
The corresponding feedback matrix in the trace-normalized
formulation is $\widetilde \Z=\Gamma\Z\Gamma$.

The standard MMWU width bound
$\|\widetilde\Z\|_2\leq\rho$, or equivalently
$-\rho I\preceq\widetilde\Z\preceq\rho I$,
then translates into
$-\rho D\preceq\Z\preceq\rho D$.

\phantomsection
\label{par:generalized-oracle}
\paragraph{The generalized oracle.}
We now extend the oracle from the standard Arora-Kale
framework to allow the objective matrix $C$ to change
between iterations.

Given a candidate matrix $X\succeq0$ with $D\bullet X=\tau$, a current
objective matrix $C_{\mathrm{in}}$, and a target value $\alpha$, the oracle
either \emph{succeeds} or \emph{fails}, returning the following information
in each case.

\begin{itemize}
\item \textbf{Failure:}
The oracle returns an approximate primal certificate, i.e., an integral
solution to the underlying optimization problem with objective value at most
$\gamma\alpha$ for an approximation factor $\gamma \ge 1$.
\item\textbf{Success:}
The oracle returns
dual variables $y_j\geq0$, an auxiliary matrix $F$,
and an updated objective matrix $C_{\mathrm{out}}$
satisfying
\begin{equation*}
    b^\top y\geq\alpha,\qquad
    C_{\mathrm{in}}\preceq C_{\mathrm{out}},
    \qquad F\preceq C_{\mathrm{out}},
\end{equation*}
and
\begin{equation}
\label{eqn:oracleconditionB}
    \big(F-\textstyle\sum_j y_jA_j\big)\bullet X\geq0\enspace.
\end{equation}
$\Z:=(F-\textstyle\sum_j y_jA_j)$ is called the \emph{feedback matrix}.
We say that the oracle has \emph{width $\rho$
relative to $D$} if every successful response
satisfies
\(
    -\rho D\preceq
    \Z
    \preceq\rho D
\).
\end{itemize}

\paragraph{The algorithm.}
We now describe the primal-dual algorithm, which combines the generalized
oracle with the matrix multiplicative weights update (MMWU) method 
to either obtain a primal certificate or establish
a lower bound on the optimal value of the generalized minimization SDP.
The
complete algorithm with all three components is given in
\cref{alg:primal-dual-sdp}, and \cref{fig:overview} illustrates the interaction
between the components.

The MMWU component maintains a density matrix
$P^{(t)}$, initialized to $I/n$.
In each iteration, the primal-dual component
scales this matrix to obtain
$Y^{(t)}=\tau P^{(t)}$, which satisfies
$\Tr[Y^{(t)}]=\tau$.
The corresponding iterate for the original formulation is
\[
    X^{(t)}=\Gamma Y^{(t)}\Gamma
           =\tau\Gamma P^{(t)}\Gamma.
\]
Thus, $X^{(t)}\succeq0$ and
$D\bullet X^{(t)}=\tau$, so the normalization
constraint of the original SDP formulation is satisfied
with equality.

The primal-dual component also maintains the
current objective matrix $C^{(t)}$,
initialized to $C$.
It passes $C^{(t)}$ together with $X^{(t)}$
to the generalized oracle.
If the oracle reports failure, the algorithm
terminates and returns the corresponding result.
Otherwise, the oracle returns dual variables
$y^{(t)}$, an auxiliary matrix $F^{(t)}$,
and an updated objective matrix
$C_{\mathrm{out}}^{(t)}$.
The primal-dual component sets
$C^{(t+1)}=C_{\mathrm{out}}^{(t)}$.

The successful oracle response provides the
primal-dual component with the information needed
to compute the feedback matrix
\[
    \Z^{(t)}
    =F^{(t)}-\textstyle\sum_j y_j^{(t)}A_j.
\]
The primal-dual component then transforms and
scales this matrix to obtain the loss matrix
\[
    M^{(t)}=\frac{1}{\rho}\Gamma\Z^{(t)}\Gamma,
\]
which is passed to the MMWU component.

The oracle's width guarantee ensures that
$-I\preceq M^{(t)}\preceq I$.
The MMWU component uses $M^{(t)}$ to update
its weight matrix and obtain the next density
matrix $P^{(t+1)}$.

If all $T$ iterations complete successfully,
the algorithm averages the dual variables
returned by the oracle and adds a correction
to the coordinate corresponding to the
normalization constraint:
\[
    y^*
    =\frac1T\sum_{t=1}^T y^{(t)}
     +\frac{\epsilon\alpha}{\tau}e_m.
\]
As we show below, this correction ensures
dual feasibility while decreasing the dual
objective value by at most $\epsilon\alpha$.

\def\helpbox #1#2{%
\makebox[\widthof{$#1$}][c]{$#2\,$}
}
\algrenewcommand\algorithmicindent{2em}
\begin{algorithm}[t]
    \small
\renewcommand{\baselinestretch}{1.25}\selectfont
\caption{Primal-Dual Algorithm for SDPs}
\label{alg:primal-dual-sdp}
\begin{algorithmic}[1]

\Procedure{PrimalDualSDP}{$\{A_j\}_{j \in [m]}, b, C, D, \tau, \rho, \alpha, T, \epsilon$}
    \State \helpbox{C^{(1)}}{\Gamma}$\gets D^{-1/2}$
    \State \helpbox{C^{(1)}}{\eta}$\gets {\epsilon\alpha}/{2\rho \tau}$
    \State \helpbox{C^{(1)}}{P^{(1)}}$\gets I/n$
    \State \helpbox{C^{(1)}}{C^{(1)}}$\gets C$

    \For{$t = 1, \ldots, T$}
        \State \helpbox{X^{(t)}}{X^{(t)}}$\gets \tau\Gamma P^{(t)}\Gamma$
        \Comment{variable translation}

        \State \helpbox{X^{(t)}}{r}$\gets \textsc{Oracle}(X^{(t)}, C^{(t)}, \alpha)$
        \If{\text{fail}} \Return $r$ 
            \Comment{$r$ is approximate primal certificate}
        \EndIf

        \State $(y^{(t)}, F^{(t)}, \Cout^{(t)}) \gets r$
        \Comment{extract successful response}

        \State \helpbox{W^{(t+1)}}{Z^{(t)}}$\gets F^{(t)}-\sum_j A_j y_j^{(t)}$
        \Comment{feedback matrix}
        \State \helpbox{W^{(t+1)}}{M^{(t)}}$\gets \frac{1}{\rho}\Gamma Z^{(t)}\Gamma$
        \Comment{loss matrix for MMWU}

        \State \helpbox{W^{(t+1)}}{W^{(t+1)}}$\gets
            \exp\big(-\eta\sum_{s=1}^t M^{(s)}\big)$
        \Comment{MMW update step}

        \State \helpbox{W^{(t+1)}}{P^{(t+1)}}$\gets
            W^{(t+1)} / \Tr[W^{(t+1)}]$
        \Comment{normalize $P^{(t+1)}$}

        \State \helpbox{W^{(t+1)}}{C^{(t+1)}}$\gets \Cout^{(t)}$
        \Comment{update objective}

    \EndFor

    \State $y^* \gets
        \frac{1}{T}\sum_{t=1}^T y^{(t)}
        + \frac{\epsilon\alpha}{\tau}e_m$
    \State \Return $y^*$
\EndProcedure

\end{algorithmic}
\end{algorithm}

\makeatletter
\newcommand{\textwidthcm}{%
  \strip@pt\dimexpr\textwidth*100/2845\relax
}
\makeatother

\def\bheight{5}
\def\bwidth{4.5}
\def\theight{1}
\def\btextwidth{4} %
\def\tw{\textwidthcm}
\def\titletextdist{0.3}
\def\extrasep{0.6cm}
\pgfmathsetmacro\mmwX{0.5*\bwidth}
\pgfmathsetmacro\pdX{0.5*\tw}
\pgfmathsetmacro\orX{\tw-0.5*\bwidth}

\begin{figure}[htbp]
\centering
\begin{tikzpicture}[remember picture,
    box/.style={
        draw,
        rectangle,
        minimum width=\bwidth cm,
        minimum height=\bheight cm,
        anchor=north
    },
    tbox/.style={
        minimum width=\bwidth cm,
        minimum height=\theight cm,
        anchor=north,
        font=\bfseries,
    },
    arrow/.style={-Latex, thick}
]

\node[box] (mmw) at (\mmwX,0) {};
\node[box] (pd)  at (\pdX ,0)  {};
\node[box] (or)  at (\orX ,0)  {};

\node[tbox] (mmwTitle) at (mmw.north) {MMW};
\node[tbox] (pdTitle)  at (pd.north)  {Primal-Dual};
\node[tbox] (orTitle)  at (or.north)  {Oracle};

\def\hindent{\hspace*{1em}}
\node[font=\small, anchor=north, minimum width=\bwidth cm, inner sep=0pt,
text width=\btextwidth cm,font=\small] at ($(mmwTitle.south)+(0,-\titletextdist)$)
{ \setlength{\baselineskip}{1.2\baselineskip}%
  $W=I$\\
  for $t=1,\dots,T$\\
  \hindent $P=W/\operatorname{Tr}(W)$\tikzmark{top}\\
  \vspace*{\extrasep}
  \hindent obtain loss matrix $M$\tikzmark{bot}\\
  \hindent update weights W\\
};

\node[font=\small, anchor=north, minimum width=\bwidth cm, inner sep=0pt,
text width=\btextwidth cm,font=\small] at ($(pdTitle.south)+(0,-\titletextdist)$)
{ \setlength{\baselineskip}{1.2\baselineskip}%
  \phantom{W}\hindent\\
  \hindent\\
  $Y=\tau P$\\
  \vspace*{\extrasep}
  $M=\tfrac{1}{\rho}\Gamma Z\Gamma$\\
  $C=C_{\textrm{out}}$\\
};

\node[font=\small, anchor=north, minimum width=\bwidth cm, inner sep=0pt,
text width=\btextwidth cm,font=\small] at ($(orTitle.south)+(0,-\titletextdist)$)
{ \setlength{\baselineskip}{1.2\baselineskip}%
  \phantom{W}\hindent\\
  \hindent\\
  $X=\Gamma Y\Gamma$\\
  \vspace*{\extrasep}
  compute $y,F,C_{\textrm{out}}$\\
  $Z=F-\sum_jy_jA_j$\\
  \hindent\\
};

\coordinate (topline) at ([yshift=0.7ex]pic cs:top);
\coordinate (botline) at ([yshift=0.7ex]pic cs:bot);

\draw[arrow] (topline -| mmw.east) -- node[pos=0.4,above,font=\small,inner sep=2pt] {$P$}   (topline -| pd.west);
\draw[arrow] (topline -|  pd.east) -- node[pos=0.4,above,font=\small,inner sep=1.5pt] {$Y,C$} (topline -| or.west);
\draw[arrow] (botline -|  or.west) -- node[pos=0.4,above,font=\small,inner sep=1.5pt] {$y,F$} 
                                      node[pos=0.4,below,font=\small,inner sep=2pt] {$C_{\textrm{out}}$}    (botline -| pd.east);
\draw[arrow] (botline -|  pd.west) -- node[pos=0.4,above,font=\small,inner sep=2pt] {$M$} (botline -| mmw.east);
\end{tikzpicture}%

\caption{Interactions between the different components of
  \cref{alg:primal-dual-sdp}. The MMW component works on the trace-normalized
  formulation of the SDP, while the oracle component works on the original formulation.
  The Primal-Dual component translates back and forth between formulations and
  maintains the current objective matrix $C$.}
\label{fig:overview}
\end{figure}
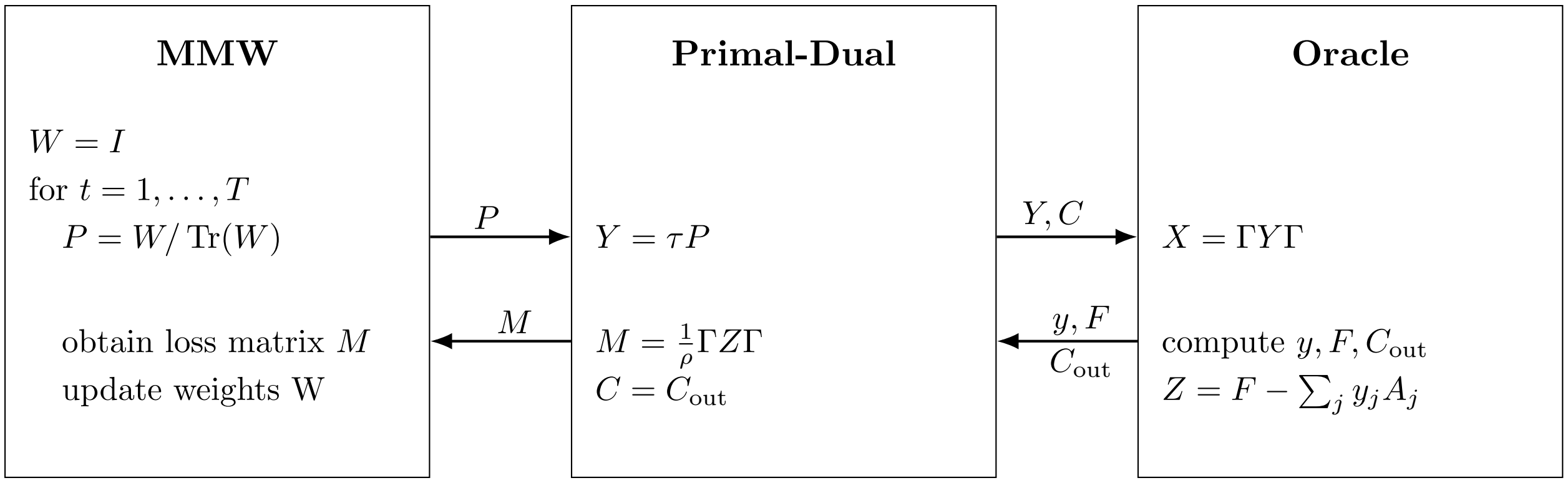

\paragraph{Correctness analysis.}
We now establish the guarantee of the primal-dual
algorithm. If the oracle reports failure, the algorithm
terminates and returns the corresponding result.
Otherwise, the dual variables obtained from the
successful oracle calls can be combined into a feasible
dual solution certifying a lower bound of
$(1-\epsilon)\alpha$ on the optimal value of the SDP
with the final objective matrix. 

The algorithm takes as input a desired accuracy
parameter $\epsilon\in(0,1)$ and a known upper
bound $\rho$ on the oracle's width. These parameters,
together with the target value $\alpha$, determine
the learning rate and the number of iterations.
We assume that
${\epsilon\alpha}/{2\rho\tau}\leq1$;
otherwise, we increase $\rho$ accordingly.

\begin{theorem}\label{thm:primal-dual-guarantee}
Consider an SDP of the form \eqref{sdp:primal}
and a target value $\alpha>0$.
Suppose the generalized oracle has width $\rho$
relative to $D$.
Let $\epsilon\in(0,1)$,
$\eta={\epsilon\alpha}/{2\rho\tau}\leq1$,
and
$T\geq{4\rho^2\tau^2\ln n}/{\epsilon^2\alpha^2}$.

Then the primal-dual algorithm either terminates
with an oracle failure or returns a dual solution
$y^*\geq0$ certifying a lower bound of
$(1-\epsilon)\alpha$ on the optimal value
of the SDP with final objective matrix
$C_{\mathrm{final}}:=C^{(T+1)}$.
More precisely, $y^*$ satisfies
$C_{\mathrm{final}}-\sum_j y_j^*A_j\succeq0$
and $b^\top y^*\geq(1-\epsilon)\alpha$.
\end{theorem}

\begin{proof}
Recall that
\[
\Z^{(t)} =F^{(t)}-\textstyle\sum_j y_j^{(t)}A_j, \qquad M^{(t)}=\frac1\rho\Gamma\Z^{(t)}\Gamma.
\]
Since $F^{(t)}$ and all $A_j$ are symmetric,
$\Z^{(t)}$ is symmetric. As $\Gamma$ is symmetric,
the loss matrix $M^{(t)}$ is symmetric as well.
By the width guarantee, $-I\preceq M^{(t)}\preceq I$. 
Furthermore, the oracle
condition \cref{eqn:oracleconditionB} and $X^{(t)}=\tau\Gamma P^{(t)}\Gamma$ imply
\[
    M^{(t)}\bullet P^{(t)}
    =\tfrac{1}{\rho\tau}
       \Z^{(t)}\bullet X^{(t)}
    \geq0.
\]
Applying the MMWU guarantee from \cref{theorem:mmw}, we obtain
\begin{equation*}
\begin{split}
  \lambda_{\min}\left(
  \tfrac1T\textstyle\sum_t M^{(t)}
  \right)
  &\geq
    \tfrac1T\textstyle\sum_{t}
    M^{(t)}\bullet P^{(t)}
    -\eta-\tfrac{\ln n}{\eta T}
  \geq-\eta-\tfrac{\ln n}{\eta T}.
\end{split}
\end{equation*}
Our choices of $\eta$ and $T$ ensure that
$\eta+\frac{\ln n}{\eta T} \leq\frac{\epsilon\alpha}{\rho\tau}$.
Consequently,
    $\tfrac1T\textstyle\sum_t M^{(t)}
    \succeq
    -\tfrac{\epsilon\alpha}{\rho\tau}I$.
Plugging in the definition of $M^{(t)}$ and using $\Gamma^{-2}=D$, gives
$\tfrac1T\textstyle\sum_t \Z^{(t)}
    \succeq-\frac{\epsilon\alpha}{\tau}D$.
Let
\[
    \bar y=\frac1T\sum_{t=1}^T y^{(t)}.
\]
Since the objective matrices are nondecreasing (i.e., $C^{(t)} \preceq C^{(t+1)}$), and every successful oracle
response satisfies $F^{(t)}\preceq C^{(t+1)}$, we have
$F^{(t)}\preceq C^{(T+1)}$ for all $t\in[T]$.
It follows that
\begin{equation*}
\begin{split}
  C^{(T+1)}-\sum_j\bar y_jA_j
  &\succeq
    \frac1T\sum_{t=1}^T
    \Big(F^{(t)}
    -\sum_j y_j^{(t)}A_j\Big)
  =\frac1T\sum_{t=1}^T \Z^{(t)}
  \succeq-\frac{\epsilon\alpha}{\tau}D.
\end{split}
\end{equation*}

Recall that the normalization constraint is represented by $A_m=-D$ and
$b_m=-\tau$. The algorithm returns
\[
    y^*=\bar y+\tfrac{\epsilon\alpha}{\tau}e_m.
\]
Since all $y^{(t)}\geq0$, we have $\bar y\geq0$ and hence $y^*\geq0$.
Moreover,
\begin{equation*}
\begin{split}
    C^{(T+1)}-\sum_{j=1}^m y_j^*A_j
    &=C^{(T+1)}-\sum_{j=1}^{m}\bar y_jA_j
      +\tfrac{\epsilon\alpha}{\tau}D
    \succeq0.
\end{split}
\end{equation*}
Thus $y^*$ is dual feasible.
Finally, every successful oracle call
satisfies $b^\top y^{(t)}\geq\alpha$.
Therefore,
\begin{equation*}
\begin{split}
    b^\top y^*
    &=\tfrac1T\sum_t b^\top y^{(t)}
      +\frac{\epsilon\alpha}{\tau}b_m
    \geq\alpha-\epsilon\alpha
    =(1-\epsilon)\alpha.\qedhere
\end{split}
\end{equation*}
\end{proof}

\def\OPT{\mathrm{OPT}}

\section{An Oracle for Weighted Sparsest Cut}\label{sec:oracle}
In this section, we construct an oracle for
vertex-weighted Sparsest Cut, following the
generalized oracle framework introduced earlier
(see \hyperref[par:generalized-oracle]
{\enquote{The generalized oracle}}).

Throughout this section, we fix a vertex set
$V=[n]$ and strictly positive vertex weights
$\pi:V\to\mathbb{R}_{>0}$. We write
$\Pi=\pi(V)$.
For an undirected graph $G=(V,E)$ with edge capacities
$\capc$, we define the $\pi$-weighted sparsity
of a nontrivial cut $S\subset V$ as
\begin{equation*}\label{eq:weighted-sparsity}
    \phi_G(S)
    :=
    \frac{\capc(S,V\setminus S)}
         {\min\{\pi(S),\pi(V\setminus S)\}}\enspace.
\end{equation*}
The minimum $\pi$-weighted sparsity of $G$ is
denoted by
$\phi_G^* :=
\min_{\emptyset\neq S\subsetneq V}\phi_G(S)$.

\mathversion{bold}
\subsection{\texorpdfstring{The $\pi$-Weighted SDP Relaxation}{The pi-Weighted SDP Relaxation}}
\mathversion{normal}

We first define the $\pi$-weighted Sparsest Cut
SDP that the oracle will be working on.
After introducing its constraint matrices,
we show that every nontrivial cut $S$ has a
feasible representation of objective value
at most $2\Pi\phi_G(S)$.
Consequently, the SDP optimum divided by
$2\Pi$ is a lower bound on $\phi_G^*$.

\paragraph{Notation and constraint matrices.}
Let $C$ be the Laplacian of a graph
$G=(V,E)$ with $n = |V|$ and edge capacities $\capc$.
Recall that $\Pi=\pi(V)$, and define
$D_\pi:=\diag(\pi)$ and $J_\pi:=\pi\pi^\top$.

Recall that $\P_n$ is the set of 
vertex sequences over vertices in $G$ of linear length.
For each $p=(p_1,\ldots,p_k)\in\mathcal{P}_n$, define
\[
    T_p:=
    \sum_{i=1}^{k-1}L_{p_ip_{i+1}}
    -L_{p_1p_k}\enspace.
\]
For a singleton sequence, this gives $T_p=0$ since $L_{uu}=0$.
Let $X$ be the $n \times n$-dimensional Gram matrix of vectors
$(x_v)_{v\in V}$, i.e.,
$X_{uv}=\langle x_u,x_v\rangle$.
Then $L_{uv}\bullet X=\|x_u-x_v\|^2$.
Thus, $T_p\bullet X\geq0$ expresses
the following \enquote{path} inequality for the
vertex sequence $p$:
\[
    \sum_{i=1}^{k-1}
    \|x_{p_i}-x_{p_{i+1}}\|^2
    \geq
    \|x_{p_1}-x_{p_k}\|^2\enspace.
\]
Inequalities for sequences with repeated vertices follow from those for
sequences with distinct vertices: removing portions between repetitions
preserves the endpoints and only removes nonnegative squared distances.
Finally, define
\(
    K_\pi:=\Pi D_\pi-J_\pi.
\)
The following fact identifies $K_\pi$ as
a graph Laplacian and establishes a useful
matrix inequality.
\begin{fact}\label{fact:J-eigenvalues}
    The matrix $K_\pi$ is the Laplacian
    of the complete graph with edge
    capacities $\pi(u)\pi(v)$.
    Moreover,
    \(
        0\preceq J_\pi\preceq\Pi D_\pi.
    \)
\end{fact}
\begin{proof}
    We have
    \begin{equation*}
        \sum_{\{u,v\}\in\binom{V}{2}}
            \pi(u)\pi(v)L_{uv}
        =\frac12\sum_{u,v\in V}
            \pi(u)\pi(v)
            (e_u-e_v)(e_u-e_v)^\top
        =\Pi D_\pi-\pi\pi^\top
        =K_\pi.
    \end{equation*}
    Hence $K_\pi\succeq0$, which implies
    $J_\pi\preceq\Pi D_\pi$.
    The inequality $J_\pi\succeq0$
    follows from $J_\pi=\pi\pi^\top\succeq0$.
\end{proof}

\paragraph{The SDP.}

We consider the following SDP relaxation
of $\pi$-weighted Sparsest Cut: 
\begin{equation}
\sdptag\label{sdp:weighted-sparsest-cut}
\begin{array}{rr@{\,}c@{\,}lcl}
\min        & C    &\bullet&X &\\[0.3em]
\text{s.t.} & T_p  &\bullet&X &\ge&0 \qquad \forall p\in\mathcal{P}_n\\[0.2em]
            & J_\pi&\bullet&X &=&0\\[0.2em]
            & D_\pi&\bullet&X &=&\Pi\\[0.2em]
            &      &       &X &\succeq&0
\end{array}
\end{equation}
The constraints $T_p\bullet X\geq0$
enforce the squared-distance path inequalities.
The constraint $J_\pi\bullet X=0$
is equivalent to $\|\textstyle\sum_v\pi(v)x_v\|^2=0$, which means the $\pi$-weighted $x_v$-vectors
must be centered around the origin, while
$D_\pi\bullet X=\Pi$ is equivalent to
$\sum_v\pi(v)\|x_v\|^2=\Pi$ which normalizes
the weighted squared lengths of the vectors.

To apply the generalized primal-dual framework,
we express the equality constraints as
inequalities. The constraints $T_p\bullet X\geq0$ for all sequences $p\in\P_n$ give
the first $m-3$ inequalities
of the SDP.
$J_\pi\bullet X\ge 0$ always holds as $J_\pi,X\succeq0$. Hence, $J_\pi\bullet
  X=0$ is equivalent to $-J_\pi\bullet X\geq0$.
This gives constraint $m-2$ of the generalized SDP, i.e., $A_{m-2} = -J_\pi$ and $b_{m-2} = 0.$
Similarly, we replace
$D_\pi\bullet X=\Pi$ by
$D_\pi\bullet X\geq\Pi$ (giving constraint $m-1$ in the generalized SDP) and
$D_\pi\bullet X\leq\Pi$ (giving constraint $m$). 

The following lemma establishes the relationship
between the SDP optimum and the minimum
$\pi$-weighted sparsity.

\begin{lemma}\label{lemma:weighted-integral-cut-representation}
    Let $\OPT_{\mathrm{SDP}}$ denote the optimum
    of \ref{sdp:weighted-sparsest-cut}. Then
    \(
        \OPT_{\mathrm{SDP}}\leq 2\Pi\phi_G^*
    \).
\end{lemma}
\begin{proof}
    Let $S\subset V$ be a sparsest cut and write
    $\bar S:=V\setminus S$.
    Let $a:=\pi(S)$ and $b:=\pi(\bar S)$,
    so that $a+b=\Pi$.
    For a unit vector $q$, set
    \[
        x_v=
        \left\{
        \begin{array}{r@{}ll}
             &\sqrt{b/a}\cdot q & \text{if }v\in S\\[0.5ex]
            -&\sqrt{a/b}\cdot q & \text{if }v\in\bar S
        \end{array}
        \right.
    \]
    and let $X_S$ be the Gram matrix
    of these vectors.
    Since
    $a\sqrt{b/a}=b\sqrt{a/b}=\sqrt{ab}$,
    we have $\sum_v\pi(v)x_v=0$.
    Consequently,
    \[
        J_\pi\bullet X_S
        =\big\|\textstyle\sum_v\pi(v)x_v\big\|^2
        =0\enspace.
    \]
    Moreover,
    \[
        D_\pi\bullet X_S
        =a\tfrac ba+b\tfrac ab
        =\Pi\enspace.
    \]
    Squared distances are zero within
    either side of the cut and equal to $(\sqrt{b/a}+\sqrt{a/b})^2={\Pi^2}/ab$
    across the cut.
    The path inequalities hold because
    every vertex sequence whose endpoints
    lie on opposite sides of the cut
    crosses the cut at least once.
    Thus, $X_S$ is feasible.
    Its objective value is
    \[
    \begin{split}
        C\bullet X_S
        =\frac{\Pi^2}{ab}\capc(S,\bar S)
        =\frac{\Pi^2}{\max\{a,b\}}\frac{\capc(S,\bar{S})}{\min\{a,b\}}
        =\frac{\Pi^2}{\max\{a,b\}}\phi_G(S)
        \leq 2\Pi\phi_G(S) =  2\Pi\phi_G^*\enspace,
    \end{split}
    \]
    where the inequality follows from
    $\max\{a,b\}\geq\Pi/2$.
\end{proof}
For the unweighted special case $\pi=\mathbf{1}$, we have $\Pi=n$,
$D_\pi=I$, and $J_\pi=\mathbf{1}\mathbf{1}^\top$, so
\ref{sdp:weighted-sparsest-cut} reduces to the standard unweighted
relaxation.

\subsection{The Oracle Guarantees}

The generalized primal-dual framework
allows the oracle
to modify the graph between iterations by adding
edges. The oracle takes the Laplacian $\Cin$
of the current graph as input and returns the
Laplacian $\Cout$ of the augmented graph, which
serves as input to the oracle in the next iteration.

The following theorem summarizes the guarantees
of our oracle. The width of the oracle
is measured relative to the normalization matrix
$D_\pi:=\diag(\pi)\succ0$.
To vastly simplify the presentation, we first analyze the oracle assuming access to the exact matrix $X$. For this we bound the number of fair-flow calls and the number of iterations. Later, in \cref{sec:eff-impl} we discuss how the oracle can be implemented efficiently using an approxmation of $X$.

\begin{theorem}\label{theorem:weighted-sparsest-cut-oracle}
    There are constants $c_1,c_2, b>0$ such that
    for every $\kappa\in[c_1/\log n,c_2]$,
    $\alpha>0$, and $0\le\beta\le b\le1/12$,
    there is an oracle for the $\pi$-weighted
    Sparsest Cut SDP of width
    $\rho=\tO(\alpha/\Pi)$ relative to $D_\pi$. 

The input matrix $\Cin$ for the oracle is the
Laplacian of a graph $G=(V,E)$ with edge
capacities $\capc$.
Depending on whether the oracle succeeds or
fails, it provides the following additional
guarantees:
\begin{enumerate}[
    label={},
    leftmargin=1.5em,
    itemsep=0.6em
]
    \item \textbf{Success.}
    The new Laplacian $\Cout$ corresponds to
    a supergraph of $G$ obtained by adding
    edges with total capacity at most
    $O(\alpha\beta)$.

    \item \textbf{Failure.}
    The oracle outputs a cut $S\subset V$
    satisfying
    \begin{equation}\label{eq:weighted-oracle-cut-guarantee}
        \beta\Pi \leq \pi(S) \leq \pi(V \setminus S)
        \quad \text{and} \quad
        \capc(S, V \setminus S) =  O\Big(\tfrac\alpha\Pi\sqrt{\tfrac{\log n}{\kappa}}\,\Big) \pi(S)\enspace.
    \end{equation}
\end{enumerate}
    The oracle implementation requires
    $\tO(n^\kappa)$ calls in expectation to
    \algFC{} with fairness parameter $2$ in graphs with $\Theta(|V|)$ nodes and $\Theta(|E|)$ edges.
\end{theorem}

For $\beta=0$, the oracle never modifies the graph: on success, $\Cout=\Cin$, and on
failure, it returns a sparse cut without any balance guarantee.

As in \cref{sec:arorakale}, $\alpha$ denotes
a target value (or guess) for the SDP optimum.
However, the SDP relaxation introduced above
is normalized such that its optimum
$\OPT_{\mathrm{SDP}}(G)$ satisfies
\[
    \OPT_{\mathrm{SDP}}(G)
    \leq 2\Pi\cdot\phi_G^*.
\]
Consequently, certifying an SDP lower bound
of $\alpha$ certifies a lower bound
of $\alpha/2\Pi$ on the minimum
$\pi$-weighted sparsity.
This explains why, in the failure case, the oracle
returns a cut whose sparsity is within a factor
$O(\sqrt{\log n/\kappa})$ of the target sparsity
$\alpha/2\Pi$.

Our new idea is now as follows: Ideally, we would like to certify
that the graph is a good expander, or otherwise
find a sparse cut that is balanced with respect
to $\pi$. When the oracle encounters a highly
unbalanced sparse cut, it can add \emph{artificial
edges} of bounded edge capacity to the graph to increase the capacity of this cut,
rather than returning it. This allows the
oracle to succeed even in the presence of
small sparse cuts, reserving the failure case
for cuts that are sufficiently balanced.

We achieve a bound of $O(\alpha\beta)$ on the additional
edge capacity, which is asymptotically optimal: Consider a very sparse
cut whose smaller side has $\pi$-weight slightly
less than $\beta\Pi$. To increase its sparsity
to $\alpha/\Pi$, we may need to add edge capacity
of order $\alpha\beta$ across the cut.
Thus, even a single highly unbalanced sparse cut
may require $\Omega(\alpha\beta)$ additional
edge capacity to prevent the oracle from
returning it.

If all oracle calls succeed, the primal-dual
algorithm certifies that the graph that is augmented by 
the artificial edges added during
the iterations, is $\Omega(\alpha/\Pi)$-expanding
with respect to $\pi$.
This, however, does not imply expansion
guarantees for the original graph.
Nevertheless, if the total capacity of artificial edges is at most
$\alpha/768$, we can apply a variant of expander pruning. This
removes a part $P\subseteq V$ with $\pi(P)\le\Pi/2$ from the graph, s.t.\ the
remaining graph is nearly $\alpha/\Pi$-expanding with respect to $\pi$ (without
fake edges). Crucially, the cut $(P,V\setminus P)$ that we compute for this
expander pruning step is sparse in the original graph; this property is not
guaranteed by e.g.\ the expander pruning approach introduced by Saranurak and
Wang~\cite{SW19}. We give an algorithm that generalizes their expander pruning algorithm to find such a cut in \cref{theorem:sparse-expander-pruning}.

To implement the generalized primal-dual algorithm we apply
\cref{theorem:weighted-sparsest-cut-oracle} with $\beta\le c/T$, where $T$ is
the number of oracle calls and $c>0$ is a sufficiently small constant. Since
each oracle call adds edges of total capacity $O(\alpha\beta)$, choosing $c$
sufficiently small bounds the total added capacity $O(T\alpha\beta)$ by
$\alpha/768$. If all oracle calls succeed, the augmented graph is certified to be roughly $\tfrac{\alpha}{\Pi}\pi$-expanding. It is
easy to see that such a graph must have $\Omega(\alpha)$ edges. Hence, the
added capacity over all rounds is only a small constant fraction
of the overall capacity in the graph. This is an important precondition for
the pruning step.

\subsection{Oracle Implementation}\label{sec:oracle-impl}
The oracle is given as input an $n\times n$ matrix $X \succeq 0$ with
$D_\pi \bullet X = \Pi$, the graph Laplacian $\Cin$ of some graph $G=(V,E)$
with edge capacities $\capc$ and a target value $\alpha$. Let $(v_i)_{i\in V}$
be some Gram representation of $X$, and fix
$\beta \in [0, 1/12]$ and $\kappa \in [c_1 / \log n, \, c_2]$ for constants
$c_1, c_2$ to be chosen later.

We write $x,z,f_p\geq0$ (instead of $y_1, y_2, \dots$) for the multipliers of
$D_\pi\bullet X\geq\Pi$, $(-J_\pi)\bullet X\geq0$, and the path inequalities,
respectively. The multiplier of the distinguished normalization constraint
$(-D_\pi)\bullet X\geq-\Pi$ is set to zero in every oracle response. The goal
is to find the remaining multipliers (i.e., $z$ and $f_p$ for $p\in\mathcal{P}_n$), and
symmetric matrices $F$ and $\Cout$ with  $F \preceq \Cout$ and $\Cout \succeq \Cin$ such that
\[F \bullet X -  \textstyle \Big( xD_\pi - zJ_\pi + \sum_{p\in\mathcal{P}_n} f_p T_p \Big)
\bullet X \ge 0\enspace,
\]
i.e., \cref{eqn:oracleconditionB} is satisfied for
\ref{sdp:weighted-sparsest-cut}. Additionally, the oracle 
has to satisfy \( b^\top y \ge \alpha \) for the given value
$\alpha > 0$. The oracle achieves this by setting $x = \alpha/\Pi$ in
  every successful response; then $b^\top y=x\Pi\ge\alpha$.
The response of a successful oracle is a dual variable assignment $y_i,
i\in[m-1]$, an auxiliary matrix $F$, and a new objective function
$C_{\mathrm{out}}$. The associated feedback matrix is
$
    \Z=F-\frac{\alpha}{\Pi}D_\pi+zJ_\pi-\sum_{p\in\mathcal P_n}f_pT_p
$.

Thus, the remaining problem is the following:

\begin{tcolorbox}[breakable, colback=white, colframe=black, boxrule=0.5pt]
Given a graph $G=(V,E)$ with capacities $\capc$ and an $X \succeq 0$ with
$D_\pi \bullet X = \Pi$,
\begin{itemize}
    \item either find variables $(z, f_{p_1}, \ldots)$ and matrices $F$ and $\Cout$ with $F\preceq\Cout$ such that
\begin{equation}\label{eq:task-oracle}
    \Big( \sum_{p\in\mathcal{P}_n} f_p T_p - F \Big) \bullet X - zJ_\pi \bullet X \leq - \alpha
\end{equation}
    and $\Cout$ is the Laplacian of a super-graph of $G$ with at most $O(\alpha\beta)$ extra edge capacity;

    \item or report \textbf{Fail} and produce a cut $S \subset V$ that satisfies \cref{eq:weighted-oracle-cut-guarantee}, i.e.,
    \begin{equation*}
        \textstyle
        \beta\Pi \leq \pi(S) \leq \pi(V \setminus S)
        \quad \text{and} \quad
        \capc(S, V \setminus S) =  O\Big(\frac\alpha\Pi\sqrt{\frac{\log n}{\kappa}}\,\Big) \pi(S) .
    \end{equation*}
\end{itemize}
\end{tcolorbox}

We call an assignment of $F$, $\Cout$, and $(z, f_p, \ldots)$ a \emph{valid (oracle)
  response} if it satisfies all conditions of the \enquote{either} case above.
The \emph{width} of such a response is a value $\rho$ such that $-\rho
D_\pi\preceq \Z\preceq\rho D_\pi$ for the
feedback matrix $\Z$.

\paragraph{Obtaining a response from a flow.}
One way for the oracle to generate a response is to treat the $f_p$ variables
as a flow in the graph defined by the Laplacian $\Cin$.
\def\F{\mathcal{F}}
If $D_\F$ is the demand Laplacian of a flow $\F$ we automatically have
\[
    D_\mathcal{F} \bullet X = \sum_{i<j} \mathcal{F}_{ij} \|v_i - v_j\|^2\enspace.
\]

\begin{lemma}\label{lemma:progress-flow}
Given a supergraph $\widetilde{G}$ of $G$ on the same vertex set and a
feasible, $d$-bounded flow $\mathcal{F}$ in $\widetilde{G}$ with
$D_\mathcal{F} \bullet X \geq \alpha$, we can directly set a valid oracle
response whose feedback matrix has
$-\frac\alpha\Pi D_\pi \preceq \Z \preceq 2dD_\pi$.
\end{lemma}
\begin{proof}
We set $\Cout$ to be the Laplacian of $\widetilde G$ and
$F:=\sum_{e\in E(\widetilde G)}f_eL_e$ the Laplacian of the edge loads of
$\mathcal F$. Further we set $x=\alpha/\Pi$, $z=0$, and use the path-flow
values as the multipliers $f_p$. Since the flow is feasible in $\widetilde G$,
$F\preceq\Cout$; also $\Cout\succeq\Cin$ as $\widetilde G$ is a supergraph of
$G$. Collecting consecutive-edge terms with their multiplicities gives
$\sum_p f_pT_p=F-D_{\mathcal F}$, so $b^\top y=\Pi x=\alpha$ and
$\Z\bullet X=D_\mathcal F\bullet X - \alpha\geq0$.

    Finally, $D_\mathcal F\succeq0$, and the $d$-boundedness of the flow gives, for every vector $u$,
    \[ \textstyle
        u^\top D_\mathcal F u
        =\sum_{i<j}\mathcal F_{ij}(u_i-u_j)^2
        \leq 2\sum_i u_i^2\sum_{j\ne i}\mathcal F_{ij}
        \leq 2d\,u^\top D_\pi u.
    \]
    Thus $\Z=D_\mathcal F-\frac\alpha\Pi D_\pi$ satisfies the claimed bounds.
\end{proof}

Note that in particular, the response of the lemma above has width
$O(\alpha/\Pi)$ when $d=O(\alpha/\Pi)$. The goal is thus to find a feasible,
$O(\alpha/\Pi)$ bounded flow that connects endpoints whose Gram vectors are
sufficiently far apart.

\paragraph{Outline of the algorithm.}

We give a description of the full oracle algorithm first and then proceed with its analysis alongside a more precise definition of each step. The main structure is similar to \cite{AK16,Kol24}, with a crucial additional step to handle unbalanced cuts.

Consider \cref{alg:oracle-sc}. We distinguish three cases based on the shape of the $(v_i)$ vectors. Case A is a simple base case, that we check initially. The
weighted average of the $v_i$ vectors should be at zero to satisfy the
constraint $J_\pi \bullet X = 0$. If however the condition $J_\pi \bullet X \geq \Pi^2/5$ holds, then the
vectors are so far off-center that we can immediately produce a valid oracle
response of sufficiently low width.
If instead the vectors are sufficiently well-centered, the guaranteed normalization $D_\pi \bullet X = \Pi$ forces the vectors to be spread out in the sense that the sum of squared distances is large. We differentiate two more cases based on whether a dense region exists using random sampling described below.

We are in Case B if there is a dense ball around some vector. Given that the
vectors are in total well-spread apart, there must be many vectors that lie far
away from this \enquote{core}. We set up a flow instance to pair up the vectors
across this \enquote{gap}. If this flow is routable respecting the capacities
in the graph (Case B1), we directly obtain a valid oracle response following
\cref{lemma:progress-flow} without the need to add artificial edge capacity.
Otherwise, there is a sparse cut $U$ as the flow could not be routed (Case B2).
Here is where we extend previous algorithms by analyzing the balance of $U$. If
$U$ is sufficiently well balanced (Case B2a) we return it, as it satisfies the
required properties. If otherwise, $U$ is very unbalanced (Case B2b) we cannot
return it. Our observation is that in this case we may \enquote{patch} the flow
computed above by adding a small amount of extra capacity across $U$. We hence
terminate this case with a valid oracle response in a slightly enlarged graph.

Finally, we are in Case C if the sampling did not unveil a dense region in the vectors. In that case we can shift the vectors around a common center to obtain vectors of constant length. 
Handling such \enquote{uniformly spread} vectors is in a sense the hardest case. 
We defer its full analysis to the next section. There we use the core algorithm of \cite{Kol24}, which handles this case in unweighted graphs by producing either a balanced sparse cut or a response. We adapt it to the node-weighted setting by running it on a \emph{reduction graph} and translating the resulting outputs back to the original graph.

\paragraph{Sampling.}
For $i\in V$ and $r\geq0$, define the Euclidean ball
$\B(i,r):=\{j\in V:\|v_i-v_j\|\leq r\}$ and set
$r_0:=\frac{1}{2\sqrt{10}}$.
Once Case~A has been excluded, draw $k=\lceil c\log n\rceil$ vertices
independently with replacement, choosing vertex $i$ with probability
$\pi(i)/\Pi$, where $c>0$ is a sufficiently large constant. Let
$\mathcal I$ be the set of sampled vertices. For each $i\in\mathcal I$,
compute $\pi(\B(i,2r_0))$. If some sampled vertex $i_0$ satisfies
$\pi(\B(i_0,2r_0))\geq\Pi/4$, enter Case~B with this center.
Otherwise, after none satisfied this condition, enter Case~C.

Suppose there is an $i\in V$ with
$\pi(\B(i,r_0))\geq\Pi/4$. Each sample lies in this ball with
probability at least $1/4$. We test radius $2r_0$ because the sampled
vertex may lie anywhere inside a dense $r_0$-ball. Thus doubling the radius
ensures that its ball contains the entire dense region.
For any sampled $i_0\in\B(i,r_0)$, the
triangle inequality gives
$\B(i,r_0)\subseteq\B(i_0,2r_0)$, so the test detects Case~B.
The probability that all samples miss this ball is at most
$(3/4)^k=n^{-\Omega(c)}$. Thus, with high
probability, entering Case~C implies
$\pi(\B(i,r_0))<\Pi/4$ for every $i\in V$.
We will use this condition.

Note that the two cases overlap: all $r_0$-balls may have weight less than
$\Pi/4$ while some $2r_0$-ball has weight at least $\Pi/4$.
In this situation, either case's analysis applies.

\begin{algorithm}[t]
    \small
\renewcommand{\baselinestretch}{1.25}\selectfont
\caption{Oracle for $\pi$-Weighted Sparsest Cut}
\label{alg:oracle-sc}
\begin{algorithmic}[1]
\Procedure{Oracle}{$G, \capc, X, \alpha$, $\beta$ $\kappa$}

    \If{$J_\pi \bullet X \geq \Pi^2 / 5$}
        \Comment{{\color{DarkGray} Case A: vectors far from origin}}
        \State set $z \gets 5\alpha/\Pi^2$, $y \gets (\alpha / \Pi, z, 0, \ldots, 0)$ and $F \gets 0$
        \State \Return $y, F, G$ \label[line]{alg-line:early-return}
    \EndIf 

    \State set $r_0 \gets 1/(2\sqrt{10})$
    \State form $\mathcal I$ by sampling $\lceil c\log n\rceil$ vertices independently from $V$ with probabilities $\pi(i)/\Pi$

    \If{$\exists i_0 \in \mathcal I: \pi(\B(i_0,2r_0))\ge \Pi/4$}
        \Comment{{\color{DarkGray} Case B: vectors contain a dense region}}

        \State compute fair cut/flow pair $(U,\F)$ between $L = \B(i_0,2r_0)$ and $R = V \setminus L$

        \If{$R\setminus U = \emptyset$}
            \Comment{{\color{DarkGray} Case B1: the flow is good enough}}
            \State \Return the paths of $\F$ as $(f_p)$ without adding edge capacity
        \Else
            \State let $S$ be the side of $(U, V \setminus U)$ with smaller $\pi$ weight
            \If{$\pi(S) \geq \beta \Pi$}
                \Return $S$
                \Comment{{\color{DarkGray} Case B2a: sparse cut is balanced}}
            \Else
                \Comment{{\color{DarkGray} Case B2b: sparse cut is unbalanced}}
                \State patch the flow $\F$ by adding edges across $S$
                \State \Return the resulting paths as $(f_p)$ and the modified graph 
            \EndIf
        \EndIf
    \Else
        \Comment{{\color{DarkGray} Case C: vectors are spread uniformly}}
        \State compute reduction graph $H$ (\cref{sec:reduction-graph})

        \State run the algorithm of \cref{lemma:balsep} on $H$ with $\kappa$ and scaled $\alpha$ yielding either a cut or a response

        \State translate the resulting output to $G$ (\cref{sec:translate}) and \Return it
    \EndIf
\EndProcedure

\end{algorithmic}
\end{algorithm}

\subsubsection{Case A: The Vectors Are Not Well Centered.}

\begin{claim}
    If $J_\pi \bullet X \geq \Pi^2/5$, then setting $x=\alpha/\Pi$, $z = 5\alpha/\Pi^2$, $f_p = 0$ for all $p \in \mathcal{P}_n$, $F=0$, and $\Cout=\Cin$ is a valid oracle response of width $4\alpha/\Pi$ relative to $D_\pi$.
\end{claim}
\begin{proof}
All multipliers are nonnegative, and $b^\top y=\Pi x=\alpha$. Since $\Cin$ is a
graph Laplacian, $F=0\preceq\Cout=\Cin$. The
feedback matrix is
$\Z=\frac{5\alpha}{\Pi^2}J_\pi-\frac{\alpha}{\Pi}D_\pi$, and
$D_\pi\bullet X=\Pi$ gives
    \( \textstyle
        \Z\bullet X
        =\frac{5\alpha}{\Pi^2}J_\pi\bullet X-\alpha\geq0
    \),
    as required for \cref{eqn:oracleconditionB}. Finally,
    $0\preceq J_\pi\preceq \Pi D_\pi$
    (\cref{fact:J-eigenvalues}) implies
    \(
        -\tfrac\alpha\Pi D_\pi
        \preceq \Z
        \preceq \tfrac{5\alpha}{\Pi}D_\pi-\tfrac\alpha\Pi D_\pi
        =\tfrac{4\alpha}{\Pi}D_\pi,
    \)
    which gives the width bound.
\end{proof}

This handles the case of returning at line~\ref{alg-line:early-return} of \cref{alg:oracle-sc}. From now on, we assume that $J_\pi \bullet X \leq \Pi^2/5$. It follows that
\begin{equation}
\textstyle
    \frac45\Pi^2\leq K_\pi\bullet X\leq\Pi^2
\end{equation}
as $K_\pi = \Pi D_\pi - J_\pi$ and $D_\pi \bullet X = \Pi$.

\subsubsection{Case B: The Vectors Have a Dense Region.} There is a vertex $i_0$ with
$\pi(\B(i_0,2r_0))\ge \Pi/4$.

\begin{lemma}\label{lem:caseB}
    Suppose $\frac45\Pi^2\leq K_\pi\bullet X\leq\Pi^2$. Given an $i_0 \in V$
    with $\pi(\B(i_0,2r_0))\geq\Pi/4$, we can either 
    \begin{enumerate}
        \item produce a valid oracle response of width $O(\alpha/\Pi)$ after
        adding a total edge capacity of $O(\alpha\beta)$ to the graph,
        \item or find a balanced sparse cut, i.e., a cut that satisfies the
        conditions in \cref{eq:weighted-oracle-cut-guarantee}.
    \end{enumerate}
\end{lemma}
\begin{proof}
    Set $L:=\B(i_0,2r_0)$, $R:=V\setminus L$, and
    let for any vertex $j$, $i_j$ be its closest vertex in $L$ and let
        $\Delta_j$ denote the squared distance to this vertex, i.e.,
        $\Delta_j:=\min_{i\in L}\|v_i-v_j\|^2$. 
Further, let $d_j$ denote the squared distance $\|v_j-v_{i_0}\|^2$ to the center
$i_0$ of the ball $L$. As $i_j\in L$ we have $d_{i_j}\le(2r_0)^2\le1/10$. 
This gives $d_j=\|v_j-v_{i_j}+v_{i_j}-v_{i_0}\|^2\le
2\Delta_j+1/5$ (using $\|a-b\|^2\le 2\|a\|^2+2\|b\|^2$). Now, we get 
\[
\begin{split}
\tfrac45\Pi^2
  &\le K_\pi\bullet X
   =\textstyle\sum_{\{i,j\}\in\binom{V}{2}}\pi(i)\pi(j)\|v_i-v_j\|^2
   \le\textstyle\sum_{\{i,j\}\in\binom{V}{2}}\pi(i)\pi(j)(2d_i+2d_j)\\
  &\le2\Pi\textstyle\sum_j\pi(j)d_j
            \leq4\Pi\textstyle\sum_{j}\pi(j)\Delta_j+\frac25\Pi^2
\leq4\Pi\textstyle\sum_{j\in R}\pi(j)\Delta_j+\frac25\Pi^2\enspace,
\end{split}
\]
where the last step uses that $\Delta_j=0$ for all $j\in L$.
Rearranging gives that $\sum_{j\in R}\pi(j)\Delta_j\geq\Pi/10$.
In particular, $R\ne\emptyset$.

Now, we set up a fair flow between $L$ and $R$, as follows. Let
$k:=\pi(R)/\pi(L)\leq3$. We define the source vector 
$s:=(60k\alpha/\Pi)\cdot\pi|_L$ and the target vector
$t:=(20\alpha/\Pi)\cdot\pi|_R$. Observe, that by this definition the total
source supply is exactly 3 times the total sink capacity.
We call $\algFC(G,s,t,2)$ to obtain a fair cut flow pair $(U,f)$.
Since $s(V)=3t(V)$, \cref{prop:fc-cap-vu} gives 
$s(V\setminus U)\leq2t(V\setminus U)\leq2s(V)/3$, which in turn means that
at least a third of the source supply is inside $U$. As the source supply 
is proportional to $\pi|_L$ we get $\pi(L\cap U)\ge\pi(L)/3\ge\Pi/12$. In
particular, $U\neq\emptyset$.

After removing flow cycles, decompose $f$ into simple $L$-to-$R$ paths
to obtain a feasible path flow $\mathcal F$. (The paths are only used in the analysis; the
algorithm only needs their endpoints and amounts, see \cref{sec:projections}.)
By
\cref{prop:fc:net-s,prop:fc:net-t}, the endpoint load at a vertex $i$ is at
most $s(i)+t(i)=O(\pi(i)\cdot\alpha/\Pi)$, so the flow is
$O(\alpha/\Pi)$-bounded. Every path ending at $j\in R$ has squared endpoint
distance at least $\Delta_j$, and \cref{prop:fair-cut:absorb} guarantees that
each $j\in R\cap U$ receives at least $t(j)/2=10\alpha\pi(j)/\Pi$ units. Hence
    \begin{equation}\label{eq:flow-deficiency}
        \begin{split}
            D_{\mathcal F}\bullet X
            &=\textstyle\sum_{(i,j)\in L\times R}\mathcal F_{ij}\|v_i-v_j\|^2 
             \geq\textstyle\sum_{j\in R\cap U}\Delta_j\sum_{i\in L}\mathcal F_{ij} \\
            &\geq\tfrac{10\alpha}{\Pi}\textstyle\sum_{j\in R\cap U}\pi(j)\Delta_j 
             =\tfrac{10\alpha}{\Pi}\big(\textstyle\sum_{j\in
              R}\pi(j)\Delta_j-\textstyle\sum_{j\in R\setminus U}\pi(j)\Delta_j\big) \\
            &\geq\alpha-\tfrac{10\alpha}{\Pi}\textstyle\sum_{j\in R\setminus U}\pi(j)\Delta_j\enspace.
        \end{split}
    \end{equation}

\noindent
\textbf{Case B1: The flow is good enough.}
    If $R\setminus U$ is empty then $D_{\mathcal F}\bullet X\ge\alpha$ and the
    oracle can give a \emph{flow response} according to
    \cref{lemma:progress-flow} without adding any new edge-capacity (i.e.,
    $\widetilde G = G$ and $\Cout=\Cin$). The response has width
    $\rho = O(\alpha/\Pi)$ as $\mathcal F$ is $O(\alpha/\Pi)$ bounded.

\medskip\noindent
\textbf{Case B2: Sparse cut.}
    Otherwise, we show that $U$ gives rise to a sparse cut. Indeed, by
    \cref{prop:fc-cap-u,prop:fc-cap-vu},
    $\capc(U,V\setminus U)\leq2s(U) \le 360 \alpha \pi(U)/\Pi$ and
    $\capc(U,V\setminus U)\leq2t(V\setminus U) \le 40 \alpha \pi(V \setminus
    U)/\Pi$. Let $S$ be the side of $\{U, V \setminus U\}$ with
    $\pi(S)\leq\pi(V\setminus S)$. $S$ is a cut of sparsity $O(\alpha/\Pi)$.
    Now we differentiate two cases according to the balance of $S$. 
\begin{itemize}
\item \textbf{Case B2a: Sparse cut is balanced}. If $\pi(S)\ge\beta\Pi$, we have a
balanced sparse cut that we can return as a failed oracle response.
\item  \textbf{Case B2b: Sparse cut is unbalanced}. If, however, $\pi(S)<\beta\Pi$, the cut is unbalanced and cannot be
returned. Note that in this case $S=V\setminus U$ as
$\pi(U)\ge\pi(L\cap U)\ge \Pi/12\ge\beta\Pi$ as $\beta\le1/12$. We now add
edges to the graph and increase the flow along these edges so that the new flow
$\mathcal F'$ satisfies $D_{\mathcal F'}\bullet X\geq\alpha$.

By \cref{eq:flow-deficiency}, it is sufficient to
connect each vertex $j\in R\setminus U$ with an edge of capacity
$\pi(j)\cdot10\alpha/\Pi$ to an arbitrary vertex in $L$ (as this will have
squared distance at least $\Delta_j$ to $j$). The resulting flow then satisfies
$D_{\mathcal F'}\bullet X\geq\alpha$.

Let $q:=10\alpha/\Pi$. We extend $\mathcal F$ by sending additional flow from
$L$ to $R\setminus U$ such that each $j\in R\setminus U$ receives $q\pi(j)$
units and each $i\in L$ sends $q\pi(i)\pi(R\setminus U)/\pi(L)$ units. Such a
flow can be constructed greedily: repeatedly choose a vertex in $L$ with
remaining supply and a vertex in $R\setminus U$ with remaining demand, and 
increase the capacity between them
by the minimum of these two amounts,
sending that amount of flow along the edge. Each step exhausts at least one
vertex, so the construction takes at most $O(n)$ time.

The total edge capacity added by the above process is
$q\pi(R\setminus U)\leq10\alpha\beta$. Moreover, since $\pi(L)\ge\Pi/4$,
the additional flow incident to each vertex is $O(\alpha/\Pi)$ times its
weight. Thus, $\mathcal F'$ remains $O(\alpha/\Pi)$-bounded.
Now we set $\widetilde G$ as the new graph and use 
\cref{lemma:progress-flow} to get a flow response.\qedhere
\end{itemize}
\end{proof}

\subsubsection{Case C: The Vectors Are Spread Uniformly.} In this case
$\pi(\B(i,r_0))<\Pi/4$ for all $i\in V$. Before constructing the reduction
graph, we use \cref{lemma:balsep-instance} to find a set $A$ and a center
$i_0$ for shifting the vectors.

\begin{lemma}\label{lemma:balsep-instance}
Suppose $\frac45\Pi^2\leq K_\pi\bullet X\leq\Pi^2$. If
$\pi(\B(i,r_0))<\Pi/4$ for all $i \in V$, then we can find a set
$A\subseteq V$ with $\pi(A)\geq\Pi/2$ and an $i_0\in A$ such that
$\|v_i-v_{i_0}\|^2\leq16$ for all $i\in A$ and
    \begin{equation}\label{eq:balsep-spread}
    \textstyle
        \sum_{i,j \in A}\pi(i)\pi(j)\|v_i-v_j\|^2 \geq (1/320)\Pi^2\enspace.
    \end{equation}
\end{lemma}
\begin{proof}
We first show that some node $i$ has $\pi(\B(i,2))\geq\Pi/2$. Otherwise, for
every $i$ more than half the weight lies at distance greater than $2$, and thus
    \[ \textstyle
        K_\pi\bullet X
        =\frac12\sum_i\pi(i)\sum_j\pi(j)\|v_i-v_j\|^2
        >\frac12\sum_i\pi(i)\cdot\frac\Pi2\cdot4
        =\Pi^2,
    \]
    contradicting $K_\pi\bullet X\leq\Pi^2$.

    Fix such an $i$ only for the analysis; the algorithm does not need to know
    it. By the triangle inequality, every $i_0\in\B(i,2)$ satisfies
    $\B(i,2)\subseteq\B(i_0,4)$. Thus, when choosing  $i_0$ as a random vertex
    according to the probability distribution $\pi/\Pi$ it will fulfill
    $\pi(\B(i_0,4))\geq\Pi/2$ with probability at least $1/2$. Hence, we can find such a
    vertex with $O(\log n)$ trials, w.h.p.

    Let now $i_0$ be a vertex with $\pi(\B(i_0,4))\geq\Pi/2$. We set $A:=\B(i_0,4)$,
    which gives $\pi(A)\geq\Pi/2$ and $\|v_i-v_{i_0}\|^2\leq16$ for every $i\in A$.

    For every $j\in A$ we have
    $\pi(A\setminus\B(j,r_0))\geq\pi(A)-\pi(\B(j,r_0))\ge \Pi/2 - \Pi/4 =
    \Pi/4$. Since $r_0^2=1/40$, it follows that
    \[ \textstyle
        \sum_{\{i,j\}\in\binom{A}{2}}\pi(i)\pi(j)\|v_i-v_j\|^2
        \ge\frac12\pi(A)\cdot\frac\Pi4\cdot\frac1{40}
        \geq\frac{\Pi^2}{640}\enspace.
    \]
    The sum over ordered pairs is twice this sum, proving \cref{eq:balsep-spread}.
\end{proof}

Now we use the set $A\subset V$ from the above lemma and define
\emph{shifted vectors} $(w_i)_{i \in V}$ by $w_i:=v_i-v_{i_0}$,
and use $X_W$ to denote their Gram matrix. These choices fulfill
the conditions for the following lemma with $R=4$ and $\xi=1/320$.

\begin{lemma}\label{lemma:weighted-balsep}
Let $G=(V,E)$ be a graph on $n$ vertices with Laplacian $C$,
$\pi:V \rightarrow \mathbb{R}_{\geq 0}$ a vertex-weighting with
$\Pi = \pi(V)>0$, and let $X_W \succeq 0$ have Gram
representation $(w_i)_{i\in V}$. 
Further, let $A \subseteq V$ with
$\pi(A) \geq \Pi/2$ and
\[
    \|w_i\|\leq R\quad(i\in A),\qquad
    \sum_{i,j\in A}\pi(i)\pi(j)\|w_i-w_j\|^2\geq\xi \Pi^2
\]
for fixed constants $\xi,R>0$.
Then there are constants $c_1,c_2,b>0$, depending only on $\xi$ and $R$, such that for all
$\kappa\in[c_1/\log n,c_2]$ and $\alpha>0$, we can either 
\begin{enumerate}
    \item find nonnegative $(f_p)_{p\in\P_n}$ and a Laplacian matrix $F \preceq
    C$ such that the matrix 
    $ Q = \sum_{p\in\mathcal P_n}f_p T_p-F$
    fulfills $Q \bullet X_W \leq -\alpha$ and
    $-\rho D_\pi\preceq Q\preceq \rho D_\pi$ for
    $\rho = O((\alpha/\Pi) \log^2 n)$.

    \item or find a $b$-balanced sparse cut, i.e., a set $S \subset V$ with
\begin{equation*}
    \textstyle
    b\Pi \leq \pi(S) \leq \pi(V \setminus S)
    \quad \text{and} \quad
    \capc(S, V \setminus S) =  O\Big(\frac\alpha\Pi\sqrt{\tfrac{\log n}{\kappa}}\,\Big)\pi(S)\enspace.
\end{equation*}
\end{enumerate}
This succeeds with high probability and requires $\tO(n^\kappa)$ calls in expectation to \algFC{} with fairness parameter $2$ in a graph with $\Theta(n)$ nodes and $O(|E|)$ edges.    
\end{lemma}
We defer the proof of this lemma to the next section and first show how to use it to complete the implementation of the oracle.

If the lemma returns a cut $S$, then $\pi(S)\geq\beta\Pi$ since $\beta\leq b$. Hence, it is sufficiently balanced and can be returned
as a failed oracle call (i.e., it fulfills \cref{eq:weighted-oracle-cut-guarantee}).

\def\tsum{\textstyle\sum}
Otherwise, we generate an oracle response as follows. We use the returned
multipliers $(f_p)_{p\in\P_n}$ and matrix $F$, and set $x:=\alpha/\Pi$, $z:=0$,
and $\Cout:=\Cin=C$.
We show that $Q \bullet X =Q\bullet X_W\leq -\alpha$. Observe that $Q$ is a linear
combination of Laplacians. Hence, $Q\one=0$ and $\one^\top Q=0$. We get with $a=v_{i_0}$
\[
\begin{split}
Q\bullet X_W
&=\tsum_{i,j}Q_{ij}\langle v_i-a,v_j-a\rangle\\
&=\tsum_{i,j}Q_{ij}\langle v_i,v_j\rangle
   -\tsum_{ij}Q_{ij}\langle v_i,a\rangle
   -\tsum_{ij}Q_{ij}\langle v_j,a\rangle 
   +\tsum_{ij}Q_{ij}\|a\|^2\\
&=\tsum_{i,j}Q_{ij}\langle v_i,v_j\rangle=Q\bullet X\enspace,
\end{split}
\]
where the third equality follows because rows and columns in $Q$ sum to zero.

Since $Q\bullet X_W\leq-\alpha$, \cref{eq:task-oracle} holds and $b^\top y=x\Pi=\alpha$,
giving a valid oracle response without adding edge capacity. Its
feedback matrix is
\[
    \Z=-\frac\alpha\Pi D_\pi-Q,
    \qquad \Z\bullet X=-\alpha-Q\bullet X\geq0.
\]
The bounds on $Q$ give width
at most $\rho+\alpha/\Pi=O((\alpha/\Pi)\log^2 n)$ relative to $D_\pi$.

\subsubsection{Efficient Implementation}\label{sec:eff-impl}

In each iteration $t$, the matrix multiplicative weights algorithm aims to
compute the matrix $X^{(t)}$ given by
\[
A_t=-\frac{\eta}{\rho}\sum_{s<t}
    D_\pi^{-1/2}Z^{(s)}D_\pi^{-1/2},
\qquad
X^{(t)}
=\Pi D_\pi^{-1/2}
   \frac{\exp(A_t)}{\operatorname{Tr}(\exp(A_t))}
   D_\pi^{-1/2},
\]
where $Z^{(s)}$ denotes the feedback matrix returned in iteration $s$.
Computing this matrix
explicitly, however, would be prohibitively expensive. Instead, we follow the
approach of Arora and Kale \cite{AK16} and maintain only an implicit
representation of $A_t$, obtained by storing the feedback
matrices from previous iterations. In each iteration, we then compute an
approximate Gram representation of $X^{(t)}$, which provides the information
required by the oracle without explicitly constructing $X^{(t)}$.

For any matrix $A$, let $t_A$ denote the time required to compute the matrix-vector multiplication $Au$ for any vector $u$. Consider the following lemma, which we prove in \cref{sec:projections}.

\newcommand{\wv}{\widetilde v}

\begin{restatable}[Multiplicative Gram approximation]{lemma}{approxgramlemma}\label{lem:apx-gram}
Let $A$ be a symmetric $n\times n$ matrix, let
$D_\pi=\operatorname{diag}(\pi)$ with $\pi>0$, and let
$\Pi=\sum_{i=1}^n\pi(i)$. Define
\[
X =\Pi D_\pi^{-1/2}
   \frac{\exp(A)}{\operatorname{Tr}(\exp(A))}
   D_\pi^{-1/2}
\]
and let $(v_i)_{i\in[n]}$ be a Gram representation of $X$.
Suppose
that a known bound $L\geq\|A\|_2$ satisfies $L=\log^{O(1)}n$.
For $0<\gamma<1/2$ with $\gamma^{-1}=\log^{O(1)}n$, we can compute
vectors $(\widetilde v_i)_{i\in[n]}$ in $\mathbb R^r$, where
$r=O(\gamma^{-2}\log n)$, in $\tO(t_A+n)$ time such that
$
    \sum_i\pi(i)\|\widetilde v_i\|^2=\Pi
$ and with high probability, simultaneously for all $i,j\in V$,
\begin{align*}
 \big|\|\widetilde v_i\|^2-\|v_i\|^2\big|
 &\leq\gamma\|\widetilde v_i\|^2,\\
 \big|\|\widetilde v_i-\widetilde v_j\|^2-\|v_i-v_j\|^2\big|
 &\leq\gamma\|\widetilde v_i-\widetilde v_j\|^2.
\end{align*}
\end{restatable}

Recall that the primal-dual framework requires each feedback matrix $Z$
returned by the oracle to satisfy $Z\bullet X\ge 0$, where $X$ is the matrix
supplied to the oracle. However, the following lemma shows that the analysis continues to hold if we relax
this condition to $Z\bullet X\ge -{\alpha}/{10}$ with only a small loss
in the approximation guarantee. Its proof is deferred to \cref{sec:projections}.

\begin{restatable}{lemma}{relaxedoraclelemma}\label{lem:relax}
Suppose the generalized oracle has width $\rho$ relative to $D_\pi$
and returns, in every iteration $t$, a dual
solution $y^{(t)}$ and a feedback matrix $Z^{(t)}$ satisfying
$b^\top y^{(t)}\ge\alpha$ and
$Z^{(t)}\bullet X^{(t)}\ge-{\alpha}/{10}$.
Then, choosing $\eta={\alpha}/{20\rho\Pi}\leq1$, after
$T\geq\lceil 400\rho^2\Pi^2\ln n/\alpha^2\rceil$ iterations,
we can construct a feasible dual solution of value at least
$4\alpha/5$.
\end{restatable}

In \cref{sec:projections} we show the following lemma, giving that the feedback matrices returned by our oracle
satisfy $Z\bullet X\ge-\alpha/10$, even when the oracle uses
only an approximate Gram representation of $X$.
Additionally, we show that for all feedback matrices generated by our oracle, the matrix-vector multiplications can be computed sufficiently fast.
In particular, we show that $t_Z = \tO(m + n)$ for all returned feedback matrices $Z$.

Let $\widetilde X$ be the Gram matrix of the approximate vectors obtained from \cref{lem:apx-gram}.
We run all steps of the oracle on $\widetilde X$, including
the choice of $A$ and the construction of $H$.
The exact normalization ($D_{\pi} \bullet \widetilde{X} = \Pi$) above ensures that the arguments of the previous sections
apply to these vectors. In particular, nonnegativity of the multipliers, feasibility
of $F$, the width bounds, and the cut and added-capacity guarantees
remain valid. Also, $b^\top y=x\Pi=\alpha$.
It remains to compare the feedback with the exact
iterate $X$ (which the oracle never sees).

\begin{restatable}{lemma}{approxoraclelemma}\label{lem:approx-oracle}
    There is an approximation $\widetilde{X}$ for the current iterate $X$ such that when given $\widetilde{X}$ as input, the oracle returns either a balanced sparse cut or a valid feedback matrix $Z$ with $Z \bullet X \geq -\alpha/10$ and $t_Z = \tO(m + n)$.
\end{restatable}

Finally, we check that \cref{lem:apx-gram} applies to the MMWU
iterate. With the parameters of \cref{lem:relax} and
$\rho=O((\alpha/\Pi)\log^2 n)$, we have $T=O(\log^5 n)$ and
$
    \|A_t\|_2\leq\eta T=O(\log^3 n)
$.
The matrix $A_t$ is a scaled sum of at most $T$ stored feedback
matrices, each conjugated by the diagonal matrix $D_\pi^{-1/2}$.
Consequently, $t_{A_t} = O(T(t_Z+n))=\tO(m+n)$, and \cref{lem:apx-gram} computes
the approximate vectors in $\tO(m+n)$ time per iteration.
Using a fresh independent sketch in each iteration with sufficiently
small inverse-polynomial failure probability, a union bound over
the $T$ sketches preserves the high-probability guarantee.

This completes the proof of \cref{theorem:weighted-sparsest-cut-oracle}.

\clearpage
\section{Handling Uniformly Spread Vectors}\label{sec:bal-sep}

In this section we handle the remaining difficult case, where the given set of vectors is well-spread, but in a \enquote{uniform} sense. Here, the vectors all have constant length, making it harder to exploit their structure as no well-separated dense region exists. The goal is to either generate a valid oracle response, or to produce a sparse cut. 
For readers familiar with the SDP-based approach of \cite{AK16,Kol24} to solve the balanced separator problem, this might look familiar, as these are exactly the instances occurring there.
Note that any cut found by this procedure will have constant balance.

Our starting point is the core algorithm of \cite{Kol24} for handling instances of this shape 
in the unweighted setting, i.e., instances without weights on the nodes.
To be able to handle node weights, we show how to reduce to an unweighted instance and run the above algorithm on a new graph that we call \emph{reduction graph}.
Additionally, we improve the running time by using \algFC{} instead of an exact maximum flow algorithm. As a first step, the next lemma shows that we are able to use this weaker flow routine while retaining the same asymptotic guarantees as \cite{Kol24}. Note that this lemma works only on unweighted instances.

\begin{lemma}\label{lemma:balsep}
    Let $G=(V,E)$ be a graph with nonnegative edge capacities $\capc$, $V=[n]$, and Laplacian matrix $C$.
    Let $X$ be the Gram matrix of vectors $(v_i)_{i\in V}$, and suppose that $A \subseteq V$ satisfies
\[
    |A|\geq n/2,\qquad
    \|v_i\|^2\leq2\quad(i\in A),\qquad
    \sum_{i,j\in A}\|v_i-v_j\|^2\geq\xi n^2
\]
for a fixed constant $\xi>0$.
There are constants $c_1,c_2,b>0$, depending only on $\xi$, such that for all
$\kappa\in[c_1/\log n,c_2]$ and $\alpha>0$,
using $\tO(n^\kappa)$ calls in expectation to \algFC{} in $G$
the algorithm \algBalsepTerm{} on input $(G, X, A, \kappa, \alpha)$ with high probability produces one of two cases:
\begin{itemize}
    \item \textbf{Case Response:}
    return a Laplacian $F \preceq C$ and nonnegative multipliers $(f_p)_{p\in\P_n}$ positive only on sequences of distinct vertices such that $Q=\sum_{p\in\mathcal P_n}f_pT_p - F$ is supported on $A \times A$ and satisfies $Q\bullet X\leq-\alpha$ and $\|Q\|_2 = O\big((\alpha/n) \log^2 n\big)$.

\item \textbf{Case Cut:} return a cut $S\subset V$ with
    \[
        b \, n \leq \min\{|S\cap A|,\ |A\setminus S|\}
        \quad
        \text{and}
        \quad
        \capc(S,V\setminus S)
        =O\!\left(\frac\alpha n\sqrt{\frac{\log n}{\kappa}}\right) |S \cap A|.
    \]
\end{itemize}
\end{lemma}

The multipliers $(f_p)$ may describe either a feasible flow in $G$ or sequences of nodes in $A$ whose consecutive vertices need not be adjacent in $G$.
In the flow case, paths may pass through $V\setminus A$. The construction
ensures that in both cases all sequences contain distinct nodes and start and end at nodes in $A$.

We first prove the unweighted \cref{lemma:balsep}, then we show how we construct the reduction graph $H$ for a node-weighted graph $G$ and apply the lemma to $H$ to obtain \cref{lemma:weighted-balsep}.

\subsection{Using Fair Flows}

Fix a set $V$ with $|V| = n$ and a family of vectors $(v_i)_{i\in V}$ with Gram matrix $X$. We say that 
$A \subseteq V$ is \emph{$\xi$-well-behaved} for a fixed constant $\xi>0$ if 
\[
    |A|\geq n/2,\qquad
    \|v_i\|^2\leq2\quad(i\in A),\qquad
    \sum_{i,j\in A}\|v_i-v_j\|^2\geq\xi n^2.
\]
Note that this matches the requirements on the vectors in \cref{lemma:balsep}.

\begin{definition}
For a $\xi$-well-behaved set $A$, \textbf{Match}$_\Delta$ is a 
\emph{good matching procedure} for (parameters) $\sigma,\delta,p > 0$ that are constants that only depend on $\xi$ if 
\begin{enumerate}
    \item %
for any input direction $u \in \mathbb{R}^n$ and any threshold $\Delta>0$, it either \label[property]{prop:match-output}
    \begin{enumerate}[ref={\alph*)}]
    \item reports STOP and returns $\emptyset$, or \label[case]{case:stop}
    \item returns a directed matching $M$ between vertices in $A$ such that
            $\langle v_j-v_i,u\rangle \ge\sigma$ and $\|v_i-v_j\|^2\le\Delta$
            holds for $(i,j)\in M$; and\label[case]{case:match}
    \end{enumerate}

    \item for $u\sim N(0,I)$ either \cref{case:stop} occurs with probability at least $p$, or $E_u[|\textbf{Match}_\Delta(u)|]\ge\delta n$; and\label[property]{prop:match-progress}

    \item it is skew-symmetric, i.e., the output distribution of \textbf{Match}$_\Delta(-u)$ is equivalent to that of \textbf{Match}$_\Delta(u)$ after reversing the direction of all matched edges.\label[property]{prop:match-skew}
\end{enumerate}
\end{definition}
We say that a call to \textbf{Match}$_\Delta$ is a \emph{stopping call} if it reaches \cref{case:stop}.
The next theorem summarizes the core result of~\cite{Kol24}.

\begin{theorem}[\cite{Kol24}]\label{theorem:kol}
Given a $\xi$-well-behaved set $A$ and access to a good matching procedure
\textbf{Match}$_\Delta$ and an $\alpha > 0$, 
there are constants $c_1,c_2>0$ depending only on $\xi$, such that for every $\kappa\in[c_1/\log n,c_2]$, one can choose
\(
    \Delta=\Theta(\sqrt{{\kappa}/{\log n}})
\)
with the following guarantee:

There is an algorithm that using an expected number of $\tO(n^\kappa)$ calls to \textbf{Match}$_\Delta$ either encounters a stopping call or returns
nonnegative multipliers $(f_p)_{p\in\P_n}$ that are
\begin{enumerate}
    \item positive only on sequences of distinct vertices of $A$ and
\item such that $Q=\sum_{p\in\mathcal P_n}f_pT_p$ satisfies $Q\bullet X\leq-\alpha$ and $\|Q\|_2 = O\big((\alpha/n) \log^2 n\big)$.
\end{enumerate}
\end{theorem}

In the following we define a good matching procedure that operates in a given graph $G$ and directly gives a valid output for \cref{lemma:balsep} if it reaches \cref{case:stop}. It either produces a sparse cut, matching the guarantees of \textbf{Case Cut}, or it returns a flow that can be decomposed to satisfy those of \textbf{Case Response}.
If sufficiently many calls to our matching procedure resulted in \cref{case:match}, then the above theorem gives a different way to produce an output that satisfies \textbf{Case Response}.
In particular, our matching routine uses \algFC{} to guarantee a fast running time, whereas the corresponding routine in~\cite{Kol24} uses exact max-flow computations.

\paragraph{Matching procedure with fair flow.}
Our procedure agrees with the procedure \texttt{\textbf{Matching}}
of~\cite{Kol24} with different parameters and adapted to use \algFC{} instead
of an exact maximum flow routine. Let $\Delta>0$ and let $\lambda,\sigma>0$ be
constants to be chosen later so that $2\lceil\lambda n\rceil\leq|A|$. Set
$h=\lceil\lambda n\rceil$ and $d=8\alpha/(h\Delta)$.

\medskip\noindent
Given some direction $u\in\mathbb R^n$, the procedure $\algMatching{}$ executes these steps:
\begin{enumerate}\label{bb:algMatch}
    \item Compute $a_i= u^\top v_i$ for $i\in A$. Let
    $L,R\subseteq A$ consist of the $h$ smallest and $h$ largest
    projections, respectively, breaking ties consistently so that
    $L\cap R=\emptyset$.
    \item Call $\algFC(G,d\mathbf1_L,d\mathbf1_R,2)$ to obtain
    $(U,f)$. Let $\nu=\sum_{i\in L}f(i)$ be the value of the total routed flow.
    \item If $\nu<hd/4$, return $U$ as a sparse cut and terminate \textbf{(Case Cut)}.\label[line]{line:case-cut}
    \item Remove flow cycles and decompose $f$ into simple $L$-to-$R$ paths, obtaining a feasible path flow $\mathcal F$ with edge-load Laplacian $F$, demand Laplacian $D_{\mathcal F}$ and path multipliers $(f_p)_p$. \label[line]{line:flow-decomp}
    
    \item If $D_{\mathcal F}\bullet X\geq\alpha$, return $F$ and $(f_p)$ and terminate \textbf{(Case Response)}.\label[line]{line:case-response}
    
    \item Form the set of directed demand pairs
    \[
        E_{\mathrm{short}}(u):=\bigl\{(i,j)\in L\times R:
        \mathcal F_{ij}>0,\quad a_j-a_i\geq\sigma,\quad
        \|v_i-v_j\|^2\leq\Delta\bigr\}.
    \]
    \item Return a maximal matching in $E_{\mathrm{short}}(u)$, oriented from $L$ to $R$.\label[line]{line:matching}
\end{enumerate}

A cut or flow response represents STOP, with the empty matching as output.
To guarantee that \algMatching{} is skew-symmetric, we extend it as follows: On input $u$, we choose an independent uniform sign $\varepsilon\in\{-1,1\}$ and run the procedure above on $\varepsilon u$. If $\varepsilon=-1$, we reverse the returned matching or
flow and complement any returned cut $U$ (i.e., return $V\setminus U$ instead of $U$).
Note that both on input $u$ and on input $-u$, the procedure is run with probability $1/2$ on $u$ and with probability $1/2$ on $-u$. As only the run with $\varepsilon = -1$ reverses the direction of the matching edges, the runs of \algMatching{} on $u$ and on $-u$ will be reversed in distribution.

The paths of the flow decomposition in \cref{line:flow-decomp} are only used in the analysis. The algorithm only needs their endpoints and amounts (see \cref{sec:projections}).

\begin{lemma}
    \algMatching{} is a good matching procedure.
\end{lemma}
\begin{proof}
    \cref{prop:match-output,prop:match-skew} hold by design of the algorithm as any returned matching edge is an element of $E_{\mathrm{short}}(u)$, which has $\langle v_j-v_i,u\rangle \ge\sigma$ and $\|v_i-v_j\|^2\le\Delta$; and skew-symmetry is enforced as described above.

   For \cref{prop:match-progress}, the core argument relies on the following well-known behavior of random projections.

\begin{fact}[{\cite[Lemma~14]{Kal07}}]\label{lemma:gaussian-projection}
There are constants
$\lambda,\sigma,p_0>0$, depending only on $\xi$, such that for
$u\sim N(0,I_n)$, with probability at least $p_0$ there exist
sets $S,T\subseteq A$, each of cardinality at least $\lambda n$ such that for all $i\in S$ and $j\in T$, $\langle v_j-v_i,u\rangle\geq\sigma$.
\end{fact}

Observe that after the construction to make \algMatching{} skew-symmetric, $\varepsilon u$ is Gaussian whenever $u$ is Gaussian, so the above fact applies to the input.
Choose $\lambda,\sigma$ as in the fact and consider a direction
$u$ for which the fact provides separated sets $S,T$. Both sets
contain at least $h=\lceil\lambda n\rceil$ vertices. Recall that $a_i = v_i^\top u$. Since $\sigma>0$, $\langle v_j-v_i,u\rangle > 0$ for $i \in S$ and $j\in T$, i.e., $\min_{j \in T} a_j > \max_{j \in S}a_j$, and $S$ and $T$ are disjoint, so $2h\leq|S|+|T|\leq|A|$. 
Recall that $L$ consists of the $h$ smallest projections $a_i$ for $i\in A$, and $R$ consists of the $h$ largest. Thus, $\min_{j \in R} a_j \ge \min_{j \in T} a_j$ and $\max_{i \in L} a_i \le \max_{i \in S} a_i$, which implies that
\[
    \min_{j\in R}a_j-\max_{i\in L}a_i
    \geq\min_{j\in T}a_j-\max_{i\in S}a_i
    \geq\sigma>0,
\]
which shows that $L$ and $R$ are disjoint. Furthermore, the event
\[
    \mathcal E:=\{a_j-a_i\geq\sigma
                   \text{ for all }i\in L,\ j\in R\}
\]
has probability at least $p_0$.
Set $p:=p_0/2$. 

In the following we condition on event $\mathcal E$.
If conditioned on $\mathcal E$, \algMatching{}$(u)$ terminates with a cut or flow response with probability at least $1/2$, then it terminates in these settings with probability at least $p$ and the stopping-probability alternative holds, concluding the proof.

If this is not the case, then, conditioned on $\mathcal E$, \algMatching{}$(u)$ returns a matching $M(u)$ (i.e., it does not terminate early with a flow or a cut) with probability at least $1/2$. Thus the probability that $\mathcal E$ happens \emph{and} \algMatching{}$(u)$ returns a matching $M(u)$ is at least $p_0/2 = p$.

Fix a run where $\mathcal E$ occurs and the call returns from \cref{line:matching}. Recall that on such a run $\nu \geq hd/4$ and $D_{\F}\bullet X < \alpha$.
Let $k:=|M(u)|$, and let $L_M\subseteq L$ and $R_M\subseteq R$
be the endpoint sets of $M(u)$, each of size $k$. 

Assume for contradiction that $k<h/16$.
At most $2kd$ units of demand have an endpoint in $L_M\cup R_M$.
Hence the demand remaining between unmatched vertices satisfies
\[
    \sum_{i\in L\setminus L_M,\,j\in R\setminus R_M}\mathcal F_{ij}
    \geq\nu-2kd>\frac{hd}{8}.
\]
On $\mathcal E$, every such pair satisfies $a_j-a_i\geq\sigma$.
If a remaining positive-demand pair 
 $(i,j)$ has squared distance $\|v_i-v_j\|^2 \le \Delta$, it would be an edge of $E_{\mathrm{short}}(u)$ between two
unmatched vertices, contradicting maximality of $M(u)$. Thus every
remaining positive-demand pair $(i,j)$ has $\|v_i-v_j\|^2 > \Delta$, giving by the choice of $d$
\[
    D_{\mathcal F}\bullet X>\frac{hd\Delta}{8}=\alpha.
\]
However, if this were the case, then the algorithm would have returned with Case Response in \cref{line:case-response}, giving a contradiction. So $|M(u)|\geq h/16$.
Consequently,
\[
\begin{split}
    \mathbb E_u[|M(u)|]
    \geq\tfrac h{16}\Pr[\mathcal E\text{ and a matching is returned}]
    \geq\frac{p_0h}{32}
    \geq\frac{p_0\lambda}{32}n.
\end{split}
\]
Taking $\delta:=p_0\lambda/32$ finishes the proof of \cref{prop:match-progress}.
\end{proof}

As \algMatching{} satisfies the conditions of a good matching procedure, it can be used in \cref{theorem:kol}. With this, we are ready to prove \cref{lemma:balsep}.

\begin{proof}[Proof of \cref{lemma:balsep}]
    Let $G$ have nonnegative edge capacities $\capc$ and Laplacian $C$, and let $A$ be a $\xi$-well-behaved set. We run the algorithm of \cref{theorem:kol} with \algMatching{} as the matching procedure with constants $\lambda, \sigma, p > 0$.
    Let $c_1,c_2$ be the constants of \cref{theorem:kol}. For every $\kappa \in [c_1/\log n, c_2]$, choose $\Delta = \Theta(\sqrt{\kappa/\log n})$ according to that theorem and use it as the threshold in \algMatching{}.
    We first show that if any call to \algMatching{} results in \cref{case:stop}, we obtain a valid output.

    Assume for any $u$ in the run of the algorithm, $\algMatching(u)$ stops by returning in \cref{line:case-cut}.
    In that case, it holds $\nu<hd/4$. By fairness, each source in
    $V\setminus U$, which is every vertex in $L \setminus U$ sends at least $d/2$, and each target in $V\cap U$, which is every vertex in $R\cap U$,
    receives at least $d/2$. As $\nu$ amount of flow is sent,
    \[
        |L\setminus U| \leq2\nu/d<h/2\quad\text{and}\quad |R\cap U|\leq2\nu/d<h/2.
    \]
    As $|L| =|R| = h$, it follows that $|L\cap U|,|R\setminus U|>h/2 \geq (\lambda/2) n$, proving the balance bound for $b = \lambda / 2$. 
    Every edge crossing from $U$ to $V\setminus U$ carries at
    least half its capacity in that direction. Flow conservation then gives
    \[
    \begin{aligned}
        \capc(U,V\setminus U) &\leq2\sum_{v\in U}f(v)
        \leq2\nu<hd/2=4\alpha/\Delta = \Theta(\alpha\sqrt{(\log n)/\kappa}) \\
        &= \Theta\left(\frac\alpha n\sqrt{(\log n)/\kappa}\right) |U \cap A|,
    \end{aligned}
    \]
    using that as $L,R \subseteq A$, we have $|U \cap A| \geq bn$. These bounds give the sparsity and balance guarantee on $U$ required for \textbf{Case Cut}.
    
    Now assume that for some $u$, the call \algMatching$(u)$ stops by returning in \cref{line:case-response}. 
    The edge-load Laplacian satisfies $F\preceq C$ as the flow is feasible.
    All sources send and targets receive at most $d$ units each, 
    and every vertex outside $L\cup R$ has zero net flow.
    The decomposition yields simple paths where each endpoint is the 
    start or end of paths of combined weight at most $d$.
    As the paths are simple, each strictly positive
    $f_p$ corresponds to a sequence $p$ of \emph{distinct} nodes. The endpoint load bound
    implies $0\preceq D_{\mathcal F}\preceq2dI$, hence 
    \[
        \|D_{\F}\|_2 \leq 2d = 16\alpha/(h\Delta) = O\big((\alpha/n)\log^2 n\big)
    \]
    and the conditional check of \cref{line:case-response} ensures that $D_{\mathcal F}\bullet X\geq\alpha$.

    Although individual flow paths might pass through $V \setminus A$, all internal edge loads cancel in $Q = \sum_{p \in \P_n} f_p T_p -F = -D_{\F}$. Since all flow paths start in $L \subseteq A$ and end in $R \subseteq A$, it follows that $Q= -D_{\F}$ is supported on $A \times A$. Hence, this assignment satisfies all of the conditions of \textbf{Case Response}.

    Lastly, if no call to \algMatching{} results in early stopping, \cref{theorem:kol} gives multipliers $(f_p)$ that satisfy \textbf{Case Response} with $F = 0$ after an expected number of $\tO(n^\kappa)$ calls. Note that in this case, the sequences with strictly positive multiplier only use nodes from $A$, giving that $Q$ is supported on $A \times A$.

    Each matching call uses one call to \algFC{} with fairness parameter $2$, giving the claimed expected call bound. Choose the failure probability of each fair-flow call sufficiently small so that all required guarantees hold with high probability.
\end{proof}

\subsection{The Reduction Graph}\label{sec:reduction-graph}

Assume we are given a fixed graph $G=(V,E)$ with nonnegative edge capacities
$\capc$, $n = |V|$, and node weighting
$\pi:V\rightarrow\mathbb R_{\geq0}$ with $\Pi:=\pi(V)>0$ and a parameter $\alpha > 0$.
Let $A\subseteq V$ satisfy $\pi(A)\geq\Pi/2$, and let
$(w_i)_{i\in A}$ be vectors such that
\[
    \|w_i\|\leq R\quad(i\in A),\qquad
    \sum_{i,j\in A}\pi(i)\pi(j)\|w_i-w_j\|^2\geq\xi\Pi^2
\]
for fixed constants $R,\xi>0$.
To convert this node-weighted graph into an unweighted instance, we discretize the $\pi$-volume into chunks of size $\mu$. Let $\Pi_A = \pi(A)$ and assign each $i \in A$ a total of $k_i$ units, where
\[
    k_i:=\left\lfloor\frac{\pi(i)}{\mu}\right\rfloor \quad \text{and}\quad \mu =  \frac{\xi\Pi_A}{64R^2n}.
\]
Observe that the number of units is rounded down, hence nodes $j \in A$ with $\pi(j) < \mu$ are assigned $k_j = 0$. We define $A'=\{i\in A:k_i\geq1\}$ as the set of nodes with a strictly positive number of units.
Let $N=\sum_{i\in A}k_i$ be the total number of units and define
\[
    \nH=n+N-|A'|,\qquad M=c_M\nH(\capc(E)+\alpha),
\]
where $c_M\geq1$ is a sufficiently large constant\footnote{depending only on
$R$ and $\xi$} that we choose below. In particular, we always have $M>\capc(E)$ and $M > c_M\alpha n$.

\medskip
\noindent
Given $G$, $\pi$ and $A$, the \emph{reduction graph} $H$ is constructed as follows.
\begin{enumerate}
    \item For each $i\in A'$, replace $i$ by the vertex set
    $V_i:=\{ i_u : u \in [k_i]\}$ and connect its vertices
    in a cycle, giving every cycle edge capacity $M$. For $k_i=1$,
    use one vertex and no internal edge; for $k_i=2$, use a single
    edge of capacity $M$ between the two vertices.
    We call these $V_i$ sets \emph{artificial cycles} if $k_i > 1$.

    \item Retain each vertex of $V\setminus A'$ as a single vertex.
    Choose a representative $r_i\in V_i$ for each $i\in A'$,
    and put $r_i:=i$ for $i\in V\setminus A'$. Replace every original
    edge $\{i,j\}\in E$ by $\{r_i,r_j\}$ with the same capacity
    $\capc(\{i,j\})$.
    \item Return the resulting graph $H$ on vertex set $V_H=(V\setminus A')\mathbin{\dot\cup}A_H$, where 
    \[
        A_H=\bigcup_{i\in A'}V_i .
    \]
\end{enumerate}

To complete the unweighted instance, we assign the vector $x_h:=w_i/R$ to
every vertex $h\in V_i$ for all $i\in A'$ and $x_h:=0$ to each vertex of
$V_H\setminus A_H$.
Denote their Gram matrix by $X_H$.  We now show that the reduction graph fulfills all the requirements of Lemma~\ref{lemma:balsep}.

\begin{claim}\label{claim:reduction-graph-properties}
The reduction graph $H=(V_H, E_H)$ has the following properties.
\begin{enumerate}
    \item The size of $H$ is linear in the size of $G$: 
    \[
        \nH:=|V_H|=\Theta(|V|) \quad \text{and} \quad |E_H| = \Theta(|E|)
    \]

    \item The number of vertices in $H$ satisfies
    \begin{equation}\label{eq:reduction-total-weight}
        (1/4)\frac\Pi\mu\leq \nH\leq2\frac\Pi\mu.
    \end{equation}

    \item The instance $(H,X_H,A_H)$ satisfies the input conditions of
    \cref{lemma:balsep}, with
    \[
        |A_H|\geq \nH/2,\qquad \|x_h\|^2\leq2\quad(h\in A_H),
        \qquad
        \sum_{h,h'\in A_H}\|x_h-x_{h'}\|^2
        \geq\xi' \, \nH^2.
    \]
    for some constant $\xi' > 0$ depending only on $\xi$ and $R$.
    \item There is a capacity-preserving bijection
    between cuts of $G$ and cuts of $H$ of capacity less than $M$.
\end{enumerate}
\end{claim}
\begin{proof}
\textbf{Property 1)}
Rounding decreases each multiplicity by less than one, so
\begin{equation}\label{eq:num-nodes-reduction}
    \frac{\Pi_A}{\mu}-|A|<N\leq\frac{\Pi_A}{\mu}
    =\frac{64R^2}{\xi} n.
\end{equation}
Since $\|w_i\|\leq R$, we have $\|w_i-w_j\|\leq2R$ on $A$.
The spread and diameter bounds give
$\xi\Pi^2\leq4R^2\Pi_A^2\leq4R^2\Pi^2$, so $\xi\leq4R^2$
and $N>15n$.
As $R$ and $\xi$ are fixed constants, $N=\Theta(n)$, and hence
$|V_H|=N+n-|A'|=\Theta(n)$.
Choose the integer constant $c_{\P}\geq1+64R^2/\xi$. Then
\begin{equation}\label{eq:reduction-vertex-upper-bound}
    \nH=N+n-|A'|\leq\left(1+\frac{64R^2}{\xi}\right)n
    \leq c_{\P}n.
\end{equation}
Every original edge contributes exactly one edge to $H$, and each
replacement cycle contributes at most $k_i$ internal edges. Thus
\(
    |E|\leq|E_H|\leq|E|+N.
\)
By our standing assumption that $G$ is connected, $|E|\geq n-1$.
Together with $N=\Theta(n)$, this gives $|E_H|=\Theta(|E|)$ and proves
the first property.

\textbf{Property 2)}
For the second property, recall that $\|w_i\| \leq R$ for all $i$, hence for all $i,j$ we have $\|w_i - w_j\|^2 \leq 4R^2$. It follows that $\xi\Pi^2\leq4R^2\Pi_A^2\leq4R^2\Pi^2$, so $\xi\leq4R^2$. Then the definition of $\mu$
gives $n\mu=\xi\Pi_A/(64R^2)\leq\Pi_A/16$. By the
definition of $\nH = n + N - |A'|$, we have
\begin{equation}\label{eq:reduction-weight-PiA}
    \nH\mu\geq N\mu\geq\Pi_A-n\mu\geq\frac12\Pi_A,
    \qquad
    \nH\mu\leq N\mu+n\mu\leq2\Pi_A.
\end{equation}
Together with $\Pi/2\leq\Pi_A\leq\Pi$, these inequalities give
\cref{eq:reduction-total-weight} after dividing by $\mu>0$.

\textbf{Property 3)}
For the third property, $N>15n$ implies $|A_H|=N\geq \nH/2$.
Also, $\|x_h\|^2=\|w_i\|^2/R^2\leq1$ for $h\in V_i$.

For the spread bound, define $\pi'(i):=\mu k_i$ for $i \in A$ and let $\tilde \Pi_A = \pi'(A)$. Now we consider the difference between the original spread
$S = \sum_{i,j\in A}\pi(i)\pi(j)\|w_i-w_j\|^2$ and the new spread $S' = \sum_{i,j\in A}\pi'(i)\pi'(j)\|w_i-w_j\|^2$. 

Since $0\leq\pi(i)-\pi'(i)<\mu$, we have $0 \leq \Pi_A - \tilde\Pi_A \leq n\mu$ and

\begin{equation*}
    \begin{aligned}
        S - S' & \leq 4R^2 \sum_{i,j\in A} \big( \pi(i)\pi(j) - \pi'(i)\pi'(j) \big) \\
        & = 4R^2 (\Pi_A^2 - \tilde\Pi^2_A) \\
        &= 4R^2 (\Pi_A + \tilde\Pi_A) (\Pi_A - \tilde\Pi_A) \\
        & \leq 8R^2 \Pi_A n \mu,
    \end{aligned}
\end{equation*}
where the last inequality uses that $\Pi_A + \tilde \Pi_A \leq 2\Pi_A$. It follows that 
\[
    S' \geq S - 8R^2\Pi_A n \mu \geq \xi \Pi^2 - \xi/8 \Pi^2_A \geq \frac{7\xi}{8} \Pi_A^2
\]
using that $S \geq \xi \Pi^2$ and $\Pi_A \leq \Pi$. I.e., the rounding preserves at least $7/8$ of the original spread.
Now we consider the copies. There are exactly $k_i k_j$ ordered pairs of copies belonging to $V_i \times V_j$. Every such pair has squared vector distance $\|w_i-w_j\|^2/R^2$.
It follows that
\begin{equation*}
    \begin{aligned}
        \sum_{h,h'\in A_H}\|x_h-x_{h'}\|^2 &= \frac{1}{R^2} \sum_{i,j\in A} k_i k_j\|w_i - w_j\|^2 \\
        & = S' / (R^2 \mu^2) \geq \frac{7\xi}{8R^2} \left(\frac{\Pi_A}{\mu}\right)^2 \\
        & \geq\frac{7\xi}{32R^2}\nH^2.
    \end{aligned}
\end{equation*}
Here the last inequality uses $\nH\mu\leq2\Pi_A$ from \cref{eq:reduction-weight-PiA}.

\textbf{Property 4)}
For the fourth property, use that $M>\capc(E)$. Replacing each $i\in A'$
by its entire $V_i$ gives a bijection between cuts of $G$ and cuts of
$H$ that split no $V_i$, preserving capacities. Every such cut has
capacity at most $\capc(E)<M$. Any other cut of $H$ splits some $V_i$
and cuts an internal edge of capacity $M$, so its capacity is at least
$M$.
\end{proof}

\subsection{The Weighted Implementation}\label{sec:translate}
We prove \cref{lemma:weighted-balsep} by applying \cref{lemma:balsep}
to the reduction graph $H$. We show how to convert each of its two
outputs (cut or response) into the corresponding output for the original graph $G$.

\begin{proof}[Proof of \cref{lemma:weighted-balsep}]

Construct $(H,X_H,A_H)$ as above. By
\cref{claim:reduction-graph-properties}, this instance satisfies
the assumptions of \cref{lemma:balsep}. Choose $c_1,c_2$ as supplied
by that lemma.
Since $\nH\geq n$, every $\kappa\in[c_1/\log n,c_2]$ is also
admissible for the instance on $H$. We therefore apply
\cref{lemma:balsep} with input $(H,X_H,A_H,\kappa,\alpha_H)$,
where $\alpha_H:=\alpha/R^2$ accounts for scaling the vectors by $1/R$.

\medskip\noindent
\textbf{Case Cut.}
Suppose that \cref{lemma:balsep} returns a cut $T\subset V_H$ together with the guarantee that for some constant\footnote{\label{fn:constant-dependence} depending only on $R$ and $\xi$} $b_0>0$, it satisfies the balance $\min\{|T\cap A_H|,|A_H\setminus T|\}\geq b_0\nH$ and has capacity
\[
    \capc_H(T,V_H\setminus T)
    =O\!\left(\alpha_H\sqrt{\frac{\log \nH}{\kappa}}\right) = O\!\left(\alpha\sqrt{\frac{\log n}{\kappa}}\right).
\] 
Since $\kappa\geq c_1/\log n$ and $\nH\geq n$, this capacity is at
most $c_0\alpha\log \nH$ for a constant\footref{fn:constant-dependence} $c_0>0$. Choosing $c_M\geq\max\{1,c_0\}$ in the definition of $M$ then gives
\[
    \capc_H(T,V_H\setminus T)
    \leq c_0\alpha\log \nH<c_M\alpha \nH\leq M.
\]
By \cref{claim:reduction-graph-properties}, contracting each artificial $V_i$ cycle
therefore gives a cut $S\subset V$ of the same capacity. Since $T$
splits no $V_i$, we have $|T\cap A_H|=\sum_{i\in S\cap A'}k_i$.
The definition $k_i=\lfloor\pi(i)/\mu\rfloor$ gives
$\pi(i)\geq\mu k_i$, and hence
\[
    \pi(S)\geq\sum_{i\in S\cap A'}\pi(i)
    \geq\mu\sum_{i\in S\cap A'}k_i
    =\mu|T\cap A_H|.
\]
Applying the same argument to the complementary cut gives $\pi(V\setminus S)\geq\mu|A_H\setminus T|$.
By \cref{eq:reduction-total-weight}, $\mu \nH\geq\Pi/4$.
Since $T$ has at least $b_0\nH$ vertices of $A_H$ on each side,
the preceding bounds give
\[
    \min\{\pi(S),\pi(V\setminus S)\}
    \geq\mu b_0\nH\geq\frac{b_0}{4}\Pi.
\]
Set $b=b_0/4$ and take $S$ to be the lighter side, so
$b\Pi\leq\pi(S)\leq\pi(V\setminus S)$. Since $\nH=\Theta(n)$ and
$\alpha\leq (\alpha/\Pi)\pi(S)/b$, the capacity bound becomes
\[
    \capc(S,V\setminus S)
    =O\!\left(\frac{\alpha}{\Pi}\sqrt{\frac{\log n}{\kappa}}\right)\pi(S).
\]

\medskip\noindent
\textbf{Case Response.}
Suppose that \cref{lemma:balsep} instead returns multipliers $(g_q)_{q\in\P_{\nH}}$ and a
matrix $F_H \preceq C_H$, where $C_H$ is the graph Laplacian of $H$.
For $q \in \P_{\nH}$ let $\tilde T_q$ be the $\nH \times \nH$ dimensional path inequality matrix, defined exactly as $T_p$ is defined for sequences $p \in \P_n$.
Then let
\[
    Q_H = \sum_{q \in \P_{\nH}} g_q \tilde T_q-F_H.
\]
By \cref{lemma:balsep}, we have $Q_H\bullet X_H\leq-\alpha_H$,
and $Q_H$ is supported on $A_H\times A_H$.

Let $X_G = X_W$ denote the Gram matrix of the $(w_i)$ vectors, and let $C_G$ be the Laplacian of $G$.
We first show how to construct nonnegative multipliers $(f_p)_{p \in \P_n}$ and a symmetric $F_G \preceq C_G$ such that for
\begin{equation*}
    Q_G=\sum_{p\in\P_n}f_pT_p-F_G,
\end{equation*}
it holds $Q_G \bullet X_G \leq -\alpha$.
In a second step we will then bound the width of this oracle response.

\medskip

Let $\theta:V_H\to V$ map each copy $i_u \in A_H$ to its original $i \in A$ and fix every unduplicated vertex, i.e. $\theta(j)=j$ for $j \notin A_H$. Define the $\nH \times n$-dimensional matrix $P$ with
$P_{hi}:=\mathbf{1}_{\{\theta(h)=i\}}$ for $h\in V_H$ and $i\in V$. Thus $Py$ repeats $y_i$ at every copy of $i$. By construction of $H$, contracting the artificial cycles (the $V_i$) gives the original graph $G$, hence it holds $P^\top C_HP=C$.
Below we use the following relationship:
\begin{claim} \label{claim:gram_mapping}
For all $h,h'\in A_H$, our choice of Gram vectors gives
\[
    (PX_GP^\top)_{hh'}=R^2(X_H)_{hh'}.
\]
\end{claim}
\begin{proof}
Consider copies $h\in V_i$ and $h'\in V_j$ of original nodes $i,j\in A'$.
Their assigned vectors are $x_h=w_i/R$ and $x_{h'}=w_j/R$.
By definition of $P$, row $h$ of $P$ selects row $i$ of $X_G$, and
column $h'$ of $P^\top$ selects column $j$ of $X_G$, so
\begin{equation}\label{eq:XH-XG}
    (PX_GP^\top)_{hh'} = (X_G)_{ij} =  w_i^\top w_j = R^2 x_h^\top x_{h'} = R^2(X_H)_{hh'},
\end{equation}
which completes the proof of the claim.
\end{proof}

We define $F_G=P^\top F_HP$, which directly gives the required
\[
F_G=P^\top F_HP
\preceq P^\top C_HP=C_G.
\]
Here the inequality uses that as $F_H\preceq C_H$, it holds
$v^\top F_Hv\leq v^\top C_Hv$ for every $v\in\mathbb R^{\nH}$.
The result then follows from substituting $v=Py$.

Next, we show that $Q_G\bullet X_G\leq-\alpha$.
Consider a vertex sequence $q=(q_1,\ldots,q_k)\in\P_{\nH}$ with $g_q>0$.
By \cref{lemma:balsep}, its vertices are distinct, so $|q|\leq\nH$.
Replace each vertex of $q$ by its image under $\theta$ and call the
resulting sequence $p(q):=(\theta(q_1),\ldots,\theta(q_k))$.
By \cref{eq:reduction-vertex-upper-bound}, this sequence has at most
$\nH\leq c_{\P}n$ entries, hence $p(q)\in\P_n$. All repetitions are kept.
We explicitly define $p(q) = \emptyset$ if $g_q = 0$ and set $T_\emptyset = 0$.
For all $q \in \P_{\nH}$ it follows that
\begin{equation}\label{eq:Tp}
    g_q P^\top \tilde T_qP = g_q T_{p(q)},
\end{equation}
since $P^\top L_{hh'}P=L_{\theta(h)\theta(h')}$ for all $h,h'\in V_H$.
We set the sequence multipliers in $G$ as
\[
    f_p=\sum_{q\in\P_{\nH}: \ p(q)=p}g_q
    \quad\text{for}\quad
    p \in \P_n.
\]
Observe that every sequence $q\in\P_{\nH}$ with $g_q > 0$ has exactly one
image $p(q)\in\P_n$. Multiple sequences may have the same image, their
coefficients are added together in $f_p$ and sequences with $g_q = 0$ do not contribute to the sums. It follows that
\begin{equation}\label{eq:path-conversion}
\sum_{p\in\P_n}f_pT_p
=\sum_{p\in\P_n}
  \sum_{\substack{q\in\P_{\nH}\\p(q)=p}}g_qT_p
=\sum_{q\in\P_{\nH}}g_qT_{p(q)}
=P^\top\left(\sum_{q\in\P_{\nH}}g_q\widetilde T_q\right)P,
\end{equation}
where the last equality uses \cref{eq:Tp} and the terms with $g_q=0$
do not contribute.

By the definitions of
$Q_G$ and $F_G$ and \cref{eq:path-conversion}, we get
\[
\begin{aligned}
Q_G
&=\sum_{p\in\P_n}f_pT_p-P^\top F_HP\\
&=P^\top\left(\sum_{q\in\P_{\nH}}g_q \tilde T_q-F_H\right)P
=P^\top Q_HP.
\end{aligned}
\]
Hence
\[
    Q_G \bullet X_G = (P^\top Q_HP) \bullet X_G = \Tr[P^\top Q_HPX_G] = Q_H \bullet (P X_G P^\top)
\]
using the cyclic shift property of the trace. Since $Q_H$ is supported
on $A_H\times A_H$, only the entries covered by \cref{eq:XH-XG}
contribute, and by~\Cref{claim:gram_mapping} it follows that
\[
Q_G \bullet X_G = Q_H \bullet (P X_G P^\top) = R^2 Q_H \bullet X_H \leq - R^2 \alpha_H = - \alpha.
\]
This uses that $Q_H \bullet X_H \leq -\alpha_H$ by \cref{lemma:balsep} and justifies our choice of $\alpha_H = \alpha/R^2$.

Having shown that $F_G\preceq C_G$ and $Q_G\bullet X_G\leq-\alpha$
gives that the multipliers $(f_p)$ and the Laplacian $F_G$ satisfy 
Item 1.

\medskip

It remains to bound $Q_G$ relative to $D_\pi$.
By \cref{lemma:balsep}, we have
\[
    r:=\|Q_H\|_2
    =O\!\left(\frac{\alpha_H}{\nH}\log^2 \nH\right).
\]
Now, using $Q_G=P^\top Q_HP$, the support of $Q_H$ on
$A_H\times A_H$, and $\|Q_H\|_2\leq r$, for any $u\in\mathbb R^V$ it follows
\[
\begin{aligned}
    |u^\top Q_Gu|
    &=|(Pu)^\top Q_H(Pu)|\\
    &\leq r\sum_{h\in A_H}(Pu)_h^2
     =r\sum_{i\in A'}k_i u_i^2\\
    &\leq\frac r\mu\sum_{i\in V}\pi(i)u_i^2
     =\frac r\mu\,u^\top D_\pi u.
\end{aligned}
\]
The second equality counts the $k_i$ copies of $u_i$, and the last
inequality uses $k_i\leq\pi(i)/\mu$. Since this holds for every $u$,
we obtain $-(r/\mu)D_\pi\preceq Q_G\preceq(r/\mu)D_\pi$.
Finally,
\[
    \frac r\mu
    =O\!\left(\frac{\alpha_H}{\nH\mu}\log^2 \nH\right)
    =O\!\left(\frac{\alpha}{\Pi}\log^2 n\right),
\]
using $\nH \mu \geq (1/4)\Pi$ by \cref{eq:reduction-total-weight}, $\nH=\Theta(n)$, and
$\alpha_H=\alpha/R^2$, with $R$ fixed.

The invocation of \cref{lemma:balsep} makes
$\tO(\nH^\kappa)=\tO(n^\kappa)$ calls in expectation to \algFC{}
in $H$. By \cref{claim:reduction-graph-properties}, $H$ has
$\Theta(n)$ vertices and $O(|E|+n)$ edges, giving the claimed number
and size of flow computations.
\end{proof}

\clearpage
\section{Expander Pruning with a Sparse Cut}\label{sec:sparse-expander-pruning}
We introduce a modified pruning procedure \algSP{} that handles batch deletions
of edges and, crucially, cuts along a \emph{sparse} cut. The algorithm is given
a fixed non-negative vertex weight $\psi$, a $\psi$-expanding graph $G$, a set
of edges $F$ and returns a possibly empty set $P\subseteq V$ with the guarantee
that $(G \setminus F)[V\setminus P]$ is $\Theta(\psi)$-expanding, and $P$ is a
sparse cut in $G \setminus F$. Saranurak and Wang~\cite{SW19} proved the
so-called expander pruning theorem, which (stated in our terminology) after the
removal of an edge set $F$ with $|F| \le \phi m/10$ in an $\deg$-expanding
graph $G$ with quality $\phi>0$ returns a set $P$ such that
$(G \setminus F)[V\setminus P]$ is $\deg$-expanding with quality $\Theta(\phi)$
together with upper bounds on the volume of $P$ and the size of
$E(P, V \setminus P)$. Our theorem generalizes the expander pruning theorem in
two ways: (a) It works in $\psi$-expanding graphs with arbitrary vertex weight
$\psi$, and (b) it guarantees that the cut $P$ is a $\Theta(\psi)$-sparse cut,
which is a property that cannot be deduced from the upper bounds on the volume
of $P$ and $|E(P,V\setminus P)|$.

Our algorithm uses two calls to \algFC{} on $H:= G \setminus F$. Intuitively,
the first one reroutes the flow of the deleted edges in the remaining graph,
similar to the algorithm in~\cite{SW19} (which uses a maxflow-based subroutine
instead of \algFC{}), returning a subset $U$ such that a large subset
$X := V \setminus U$ of $V$ is $\psi$-expanding with sufficient quality in $H$.
The second call then computes a 2-fair $(\bm{s},\bm{t})$-flow
in which vertices in $U$ can send but not absorb flow,
whereas vertices in $X$ can absorb but not send flow.
More specifically, $\bm{s}(x) = c\psi(x)$ for some constant $c$ and
$\bm{t}(x)=0$ for all vertices in $U$, and $\bm{s}(x) = 0$ and
$\bm{t}(x)= c \psi(x)$ for all vertices in $X$.
Let $P$ be the resulting (possibly empty) cut. The properties of fair flows
directly imply that the cut $P$ is $\Theta(\psi)$-sparse. Let
$A = V \setminus P$. The fact that the second flow sends from vertices in $U$
to vertices in $X$ guarantees that the vertices in $U \cap A$ are
well-connected with the vertices of $X \cap A$, while the vertices in $X\cap A$
are well-connected with each other as they form a subset of the expanding set
$X$. Combined this shows that $A$ is $\psi$-expanding with sufficient quality
in $H$. 

\begin{theorem}\label{theorem:sparse-expander-pruning}\label{bb:algSP}
    Let $G=(V,E)$ be a graph with nonnegative edge capacities that is
    $\psi$-expanding for a vertex weighting
    $\psi:V\rightarrow\mathbb{R}_{\geq 0}$.
    Let $F\subseteq E$ have total capacity $W_F=\capc(F)$, and define
    $H=(V,E\setminus F)$.
    If $W_F\leq\psi(V)/192$, then there exists an algorithm \algSP$(G,\psi,F)$ that, using two
    calls to \algFC{} in $H$ with fairness parameter 2 plus $O(n+|F|)$ time, returns a possibly empty
    set $P\subseteq V$ satisfying
    $\psi(P)\leq 96W_F\leq\psi(V)/2$ such that
    \begin{enumerate}
     \item the graph $H[V\setminus P]$ is
        $\frac{1}{72}\psi|_{V\setminus P}$-expanding, and
        \item $P$ is a sparse cut in $H$:
        $\capc_H(P,V\setminus P)\leq\frac{1}{12}\psi(P)$.
    \end{enumerate}
\end{theorem}

\begin{proof}[Proof of \cref{theorem:sparse-expander-pruning}]
Both fair-cut calls run in $H$. The first finds a set $U$ such that
$H[X]$ is $\frac{1}{6}\psi|_X$-expanding for $X:=V\setminus U$.
The second uses $U$ and $X$ to find the sparse cut $P$ while preserving
expansion in $H[V\setminus P]$.

\medskip
\noindent
Algorithm \algSP$(G,\psi,F)$:
\begin{enumerate}
    \item Set $W_F=\capc(F)$ and form $H=(V,E\setminus F)$. Define the vertex weighting $d_F$ with $d_F(v) = \capc_F(\{v\}, V \setminus \{v\})$ for each $v$ as the incident $F$-volume.
    \item Let $t$ be a vertex weighting with $t(v)=0$ if $d_F(v)>\psi(v)/8$, and $t(v)=\frac{1}{4}\psi(v)$ otherwise.
    Call $\algFC(H,d_F,t,2)$ to obtain
    $(U,f_1)$, and set $X=V\setminus U$. 
    \item Call $\algFC(H,\frac{1}{24}\psi|_U,
    \frac{1}{24}\psi|_X,2)$ to obtain $(P,f_2)$.
    Return $P$.
\end{enumerate}
Setting $t(v)=0$ for vertices with $d_F(v)>\psi(v)/8$ ensures that $d_F(v)$ and $t(v)$
do not almost cancel: every nonzero value of $|d_F-t|$ is either $d_F(v)$ or at least
$\psi(v)/8$. Hence, both calls to \algFC{} are polynomially bounded instances whenever
the capacities of $H$ and the nonzero values of $\psi$ and $d_F$ lie within a factor
$n^{O(1)}$ of each other. This only matters for the running time of \algFC{} (see \cref{thm:fair-cut}). The analysis only uses that $t\leq\frac{1}{4}\psi$ and that $t(v)=\frac{1}{4}\psi(v)$ whenever $d_F(v)\leq\psi(v)/8$.

We first (1) show that $H[X]$ is $\frac{1}{6}\psi|_X$-expanding after the first call to \algFC{}. Then (2) we show that the second call to \algFC{} establishes sparsity of $P$ and expansion of $H[V \setminus P]$.

(1) For any $S\subseteq X$ with $\psi(S)\leq\psi(X)/2$, define
    \[
        h=\capc_H(S,X \setminus S)\quad\text{and}\quad
        z=\capc_H(S,U),
    \]
    and note that $S \cap U = \emptyset$, and, thus, $\capc_H(S, V \setminus S) = h + z$.
    The goal is to show that $h\geq\psi(S)/6$. As $U$ is a $2$-fair cut in $H$, by \cref{prop:fc-cap-vua} of \cref{claim:fair-cut-ineq} for the set $S \subset V \setminus U$, we have
    \[
        \textstyle
        z+d_F(S)
        \leq 2\left(t(S)+h\right)
        \leq 2\left(\frac{1}{4}\psi(S)+h\right)
        =\frac{1}{2}\psi(S)+2h.
    \]
    Intuitively, the flow entering $S$ from $U$ and the supply of the vertices in $S$
    amount to at least $(z+d_F(S))/2$, as the edges from $U$ to $X$ and the sources in $X$
    are nearly saturated. This flow can only be absorbed in $S$, which takes at most
    $t(S)\leq\frac{1}{4}\psi(S)$, or leave towards $X\setminus S$, which takes at most $h$.
    Since $\psi(S)\leq\psi(V)/2$ and $G$ is $\psi$-expanding, we obtain
    \[
        \textstyle
        \psi(S)
        \leq\capc_G(S,V\setminus S)
        \leq h+z+d_F(S)
        \leq 3h+\frac{1}{2}\psi(S),
    \]
    where the second inequality uses that in $H$ the deleted edge capacity is at most $d_F(S)$ from the cut $E(S, V \setminus S)$, i.e. $\capc_G(S, V \setminus S) \leq \capc_H(S, V \setminus S) + d_F(S)$. Rearranging then gives the desired $h\geq\psi(S)/6$ and $H[X]$ is $\frac{1}{6}\psi|_X$-expanding.

    As we need it for (2) we also bound $\psi(U)$. Intuitively, the flow nearly saturates
    all sinks in $U$ and all edges leaving $U$, and this flow has to come from the sources
    inside $U$, which supply $d_F(U)$ in total. Formally, applying
    \cref{prop:fc-cap-u} of \cref{claim:fair-cut-ineq} to the $2$-fair cut $U$ gives
    \[
        \textstyle
        \capc_H(U,X)+t(U)
        \leq 2d_F(U).
    \]
    Every vertex $v$ with $t(v)=0$ has $\frac{1}{4}\psi(v)<2d_F(v)$, so
    $t(U)\geq\frac{1}{4}\psi(U)-2d_F(U)$. Together with $d_F(V)=2W_F$, this gives
    $\frac{1}{4}\psi(U)\leq4d_F(U)\leq8W_F$, and hence $\psi(U)\leq 32W_F \leq \psi(V)/6$. 

    (2) Next, define $A = V \setminus P$ and apply \cref{prop:fc-cap-u} of Claim~\ref{claim:fair-cut-ineq} to the second $2$-fair cut $P$ to obtain
    \[
        \textstyle
        \capc_H(P,A)+\frac{1}{24}\psi(P\cap X)
        \leq\frac{1}{12}\psi(P\cap U).
    \]
    In particular, this gives the desired sparsity of $P$ with $\capc_H(P,A)\leq \frac{1}{12}\psi(P\cap U) \leq \frac{1}{12}\psi(P)$.
    Additionally, we have $\psi(P\cap X)\leq 2\psi(P\cap U)$ and since $X$ and $U$ partition $V$, it follows that
    \[
        \psi(P)
        \leq 3\psi(P\cap U)
        \leq 3\psi(U) \leq 96W_F \leq \psi(V)/2.
    \]

Finally, we show expansion of $A = V \setminus P$. Consider an arbitrary
    cut of $A$ and choose a side $S$ such that $\psi(S\cap X)\leq\psi(X)/2$.
    This is possible because $\psi(S \cap X) + \psi((A \setminus S) \cap X) = \psi(A\cap X)\leq\psi(X)$. Define the two parts  of $S$ as
    $S_X=S\cap X$ and $S_U=S\cap U$. Additionally, define $x=\capc_H(S,A\setminus S)$ and $y=\capc_H(S,P)$ as the outgoing edge capacities of $S$.
    Applying \cref{prop:fc-cap-vua} of Claim~\ref{claim:fair-cut-ineq} to $S \subseteq A$  then gives
    \[
        \textstyle
        y+\frac{1}{24}\psi(S_U)
        \leq 2\left(\frac{1}{24}\psi(S_X)+x\right)
        =\frac{1}{12}\psi(S_X)+2x.
    \]
    Since $S$ is the smaller side in $X$ by $\psi$-volume, the expansion of $H[X]$ implies
    \[
        \textstyle
        \frac{1}{6}\psi(S_X)
        \leq\capc_H(S_X, \, X \setminus S_X)
        \leq x+y.
    \]
    Here the last inequality holds because every edge from $S_X$ to
    $X\setminus S_X$ leaves $S$ and ends either in $A\setminus S$ or in $P$.
    Combining the preceding two inequalities, we get
    \[
        \textstyle
        3x
        \geq x + y - \frac{1}{12}\psi(S_X)+\frac{1}{24}\psi(S_U)
        \geq\frac{1}{12}\psi(S_X)+\frac{1}{24}\psi(S_U)
        \geq\frac{1}{24}\psi(S).
    \]
    Consequently,
    \[
        \textstyle
        \capc_H(S,A\setminus S)
        \geq\frac{1}{72}\psi(S)
        \geq\frac{1}{72}\min\{\psi(S),\psi(A\setminus S)\}
    \]
    and thus $H[A]$ is $\frac{1}{72}\psi|_A$-expanding.
\end{proof}

\section{Our Algorithm}
\label{sec:implement-spx}

With the major subroutines primal-dual algorithm, corresponding oracle and sparse pruning in place, we are ready to prove our main theorem.

We are given a connected graph $G=(V,E)$ with $n$ vertices and edge capacities $\capc(e)\geq1$, a vertex weight function $\pi: V \to \mathbb{R}_{\geq 0}$, and a sparsity parameter $\phi>0$.
For a vertex weighting $\pi$, we call $S\subseteq V$ a \emph{lighter side} if $\pi(S)\leq\pi(V\setminus S)$.
The output guarantee of \cref{thm:intro-main} is captured by the following definition.

\begin{definition}[Valid set]\label{def:valid-set}
Let $\pi:V\to\mathbb{R}_{\geq0}$, $\phi>0$, $q\geq1$, and
$\beta\in(0,1/2]$. A set $S\subseteq V$ is
\emph{$(q,\beta)$-valid for $(\pi,\phi)$} if
\begin{enumerate}
    \item $S$ is a lighter side and
    $\capc(S,V\setminus S)\leq q\phi\,\pi(S)$, and
    \item if $\pi(S)<\beta\pi(V)$, then $G[V\setminus S]$ is
    $\pi$-expanding with quality $\phi$.
\end{enumerate}
\end{definition}

Our goal is to compute a $(q,\beta)$-valid set for $(\pi,\phi)$ with $q=O(\sqrt{(\log n)/\kappa})$, where $\kappa$ is in the admissible range (see below), and $\beta=\Theta(1/\log^5 n)$.
Throughout this section, we make the following assumptions on $\pi$ and $\phi$, where $\Pi=\pi(V)$.
\begin{enumerate}[label=(A\arabic*),ref=A\arabic*,leftmargin=3em]
    \item\label{ass:weights} $\pi(v)\geq1$ for all $v\in V$, and $\Pi\leq n^{O(1)}$.
    \item\label{ass:phi} $1/\Pi\leq\phi\leq W$.
\end{enumerate}
The following lemma shows that these assumptions are without loss of generality, as removing
them only affects the constants in the approximation and balance factors. We prove it in
\cref{subsec:removing-assumptions}.

\begin{lemma}\label{lem:removing-assumptions}
Let $q\geq1$ and $\beta\in(0,1/2]$, and let $\mathcal A$ be an
algorithm that computes a $(q,\beta)$-valid set for $(\pi,\phi)$
whenever
\begin{equation}\label{eq:prerequisites}
    \pi(v)\geq1\ \text{for all $v\in V$},
    \qquad
    \pi(V)\leq4qn^2W/\beta^2,
    \qquad\text{and}\qquad
    1/\pi(V)\leq\phi\leq W.
\end{equation}
Then a $(2q,\beta/2)$-valid set for $(\pi,\phi)$ can be computed for
every $\pi:V\to\mathbb{R}_{\geq0}$ and every $\phi>0$, using at most one
call to $\mathcal A$ and $O(n)$ additional time.
\end{lemma}

The idea is as follows. If $\phi$ is so small or so large that no cut or every cut is sparse,
the problem is trivial. Otherwise, we raise all tiny weights to a common small value, cap the
weight of a single vertex that is heavier than all other vertices combined, and rescale the
weights so that the smallest weight is~$1$. For our choice of $q=O(\log n)$ and
$\beta=\Omega(1/\log^5 n)$, the bound $4qn^2W/\beta^2$ in \eqref{eq:prerequisites} is
$n^{O(1)}$, as $W\leq n^{O(1)}$.

\medskip\noindent
The high-level structure of the algorithm achieving \cref{thm:intro-main} is the following.
\begin{enumerate}
    \item Let $\kappa$ be given according to the range of \cref{theorem:weighted-sparsest-cut-oracle}. Then set $T = \Theta(\log^5 n)$ and $\beta = \Theta(1/T)$
    with proper constants.
    
    \item Run the Primal-Dual iterations of \cref{sec:arorakale} on the $\pi$-weighted sparsest cut SDP of \cref{sec:oracle} using the oracle implementation of \cref{sec:oracle-impl} with $\epsilon = 1/10$, $\alpha = \Theta(\Pi \phi)$, and the final dual correction of \cref{lem:relax}, for $T$ iterations.
    This results in a super-graph $\widetilde G$ with $O(\alpha \beta T)$ artificial edge volume and either a $\beta$-balanced sparse cut or an expansion certificate.

    \item If the Primal-Dual returns a cut in $\widetilde G$, it has balance $\beta$ and sparsity $q\alpha/ \Pi = O(q\phi)$ for $q = O(\sqrt{(\log n)/\kappa})$. We can directly return this cut as removing the artificial edges only makes the cut more sparse without affecting the balance.

    \item Otherwise, we obtain that $\widetilde G$ is $\psi$-expanding for $\psi = \Theta(\alpha/\Pi) \pi= \Theta(\phi) \pi$. We then call \algSP{} to remove the artificial edge volume of $\widetilde G$.
    Note that $\psi(V) = \Theta(\alpha)$, hence there is $O(\psi(V) \beta T)$ edge volume to remove. This results in a cut $P$ that is sparse w.r.t. $\psi = \Theta(\phi) \pi$ and certifies that $G[V \setminus P]$ is $\Theta(\phi) \pi$-expanding. Return $P$.
\end{enumerate}

\begin{proof}[Proof of \cref{thm:intro-main}]
By \cref{lem:removing-assumptions}, it suffices to prove the theorem
under Assumptions \eqref{ass:weights} and \eqref{ass:phi}, allowing constant factors in the cut
approximation and balance while preserving the expansion threshold
$\phi$. In particular, we have $\pi>0$.

\paragraph{Parameters.}
Fix $\kappa$ in the range of
\cref{theorem:weighted-sparsest-cut-oracle}, using its constants
$c_1,c_2$. Let $q:=\sqrt{(\log n)/\kappa}$; since
$\kappa\leq c_2$, we have $q=\Omega(1)$.
Choose a sufficiently small constant $c_\beta>0$ and a sufficiently
large constant $c_T>0$, and set
\[
    \alpha=288\Pi\phi,\qquad
    \epsilon=1/10,\qquad
    T=\lceil c_T\log^5 n\rceil,\qquad
    \beta=c_\beta/T.
\]
The factor $288=4\cdot72$ ensures expansion at least $\phi$ after the
primal-dual and pruning steps: the primal-dual certificate guarantees sparsity at least
$\alpha/(4\Pi)$, and pruning loses another factor $72$, so the final expansion is exactly
$\phi$. The choice $\beta=c_\beta/T$ bounds
the total artificial capacity over all $T$ iterations.
Since $\Pi>0$ and $\phi>0$, we have $\alpha>0$. Choosing $c_\beta$
sufficiently small ensures $0<\beta\leq b$, where $b\leq1/12$ is
the constant in \cref{theorem:weighted-sparsest-cut-oracle}. 

\paragraph{Running the primal-dual algorithm.}
Run the iterations of \cref{alg:primal-dual-sdp} on
\eqref{sdp:weighted-sparsest-cut}, expressed in the generalized form
as in \cref{sec:oracle}. Use $D=D_\pi$, $\tau=\Pi$, the Laplacian
of $G$ as the initial objective matrix $C^{(1)}$, and the parameters
$\alpha,\epsilon,T$ above. For its oracle, use
\cref{theorem:weighted-sparsest-cut-oracle} with the fixed parameters
$\kappa,\alpha,\beta$.
Use the approximate implementation of \cref{lem:approx-oracle}.
If all $T$ iterations succeed, replace the algorithm's final dual
correction by
\[ \textstyle
    y^*=\frac1T\sum_{t=1}^T y^{(t)}+\frac{\alpha}{5\Pi}e_m,
\]
where $y^{(t)}$ is the multiplier vector returned in iteration $t$ and
$e_m$ selects the normalization constraint $(-D_\pi)\bullet X\geq-\Pi$.

We check the remaining preconditions of
\cref{lem:relax}. Since $\pi>0$, the normalization
matrix $D_\pi$ is positive definite. The oracle implementation in
\cref{sec:oracle-impl} gives a uniform width bound
$\rho=O((\alpha/\Pi)\log^2 n)$ relative to $D_\pi$, independent of
the edge capacities. Choose this bound large enough that
$\rho\geq\alpha/(20\Pi)$. The learning rate is then
$\eta=\epsilon\alpha/(2\rho\Pi)=\alpha/(20\rho\Pi)\leq1$.
Moreover, the required number of iterations satisfies
\[
    \frac{4\rho^2\Pi^2\ln n}{\epsilon^2\alpha^2}
    =400\left(\frac{\rho\Pi}{\alpha}\right)^2\ln n
    =O(\log^5 n)\leq T,
\]
by choosing $c_T$ sufficiently large.
The approximate oracle satisfies $Z^{(t)}\bullet X^{(t)}\geq-\alpha/10$
by \cref{lem:approx-oracle}, as required by \cref{lem:relax}.

In iteration $t$, let $G^{(t)}$ be the current graph, whose Laplacian
is $C^{(t)}$. The primal-dual algorithm constructs
\[
    X^{(t)}=\Pi D_\pi^{-1/2}P^{(t)}D_\pi^{-1/2},
\]
where $P^{(t)}$ is its density matrix, and calls the oracle on
$X^{(t)}$ and $C^{(t)}$. Since $P^{(t)}\succeq0$ and
$\Tr[P^{(t)}]=1$, we have $X^{(t)}\succeq0$ and
$D_\pi\bullet X^{(t)}=\Pi$, as required by the oracle. 
If the oracle
returns a cut $S$, stop and return $S$. Otherwise, use its response
for the MMWU update and replace $G^{(t)}$ by the supergraph
$G^{(t+1)}$ with Laplacian $C^{(t+1)}=\Cout^{(t)}$. Adding edges
preserves nonnegative capacities and gives
$C^{(t+1)}\succeq C^{(t)}$, so the same guarantees apply in every
iteration.

Record each artificial capacity increment as a marked parallel edge.
Let $\widetilde G$ be the graph when the primal-dual algorithm
terminates, let $E_{\mathrm{art}}$ be its marked edges, and let
$W_{\mathrm{art}}:=\capc(E_{\mathrm{art}})$. Thus
$\widetilde G\setminus E_{\mathrm{art}}=G$. There are at most $T$
successful oracle calls, each adding $O(\alpha\beta)$ capacity, so
\[
    W_{\mathrm{art}}=O(T\alpha\beta)=O(c_\beta\alpha)
    \leq\frac{\alpha}{768},
\]
where we choose $c_\beta$ sufficiently small for the last inequality
as well.

\paragraph{If an oracle call returns a cut.}
The primal-dual algorithm returns this cut $S$ immediately. By
\cref{eq:weighted-oracle-cut-guarantee}, it satisfies
$\beta\Pi\leq\pi(S)\leq\pi(V\setminus S)$, hence it is sufficiently balanced.
Its capacity in $G$ is no larger than in $\widetilde{G}$, so
\[
    \capc_G(S,V\setminus S)
    \leq\capc_{\widetilde G}(S,V\setminus S)
    =O(\phi q)\pi(S),
\]
as required.

\paragraph{If all $T$ oracle calls succeed.}
By \cref{lem:relax}, our final correction gives a feasible dual solution
of value at least $4\alpha/5\geq\alpha/2$ for the final objective matrix,
which is the Laplacian of $\widetilde G$. Hence, by
\cref{lemma:weighted-integral-cut-representation},
\[
    \frac\alpha2\leq\OPT_{\mathrm{SDP}}(\widetilde G)
    \leq2\Pi\phi_{\widetilde G}^*.
\]
Consequently, every cut of $\widetilde G$ has $\mb{\pi}$-weighted sparsity
at least $\alpha/(4\Pi)$. Set
$\mb{\psi}:=(\alpha/(4\Pi))\mb{\pi}=72\phi\mb{\pi}$.
Then $\mb{\psi}$ is nonnegative and $\widetilde G$ is $\mb{\psi}$-expanding.
Also, $E_{\mathrm{art}}$ is an edge set of $\widetilde G$ whose
total capacity satisfies
\[
    W_{\mathrm{art}}\leq\frac{\alpha}{768}=\frac{\mb{\psi}(V)}{192}.
\]
These are precisely the preconditions of
\cref{theorem:sparse-expander-pruning}. Call
$\algSP(\widetilde G,\mb{\psi},E_{\mathrm{art}})$ and return its output
$P$. Since deleting $E_{\mathrm{art}}$ recovers $G$, the theorem
gives
$
    \mb{\pi}(P)\leq\frac{4\Pi}{\alpha}\,96W_{\mathrm{art}}
    \leq\Pi/2,
$
and
\[
    \capc_G(P,V\setminus P)
    \leq\frac1{12}\mb{\psi}(P)
    =6\phi\mb{\pi}(P)=O(q \phi)\mb{\pi}(P).
\]
Note that $P$ is hence actually $6\phi$-sparse rather than just $O(q \phi)$-sparse. Since the
reduction of \cref{lem:removing-assumptions} increases the sparsity by at most a factor~$2$,
this justifies \cref{rem:sparse-unbalanced}.
Moreover, $G[V\setminus P]$ is expanding with respect to
\[
    \frac1{72}\mb{\psi}|_{V\setminus P}
    =\frac{\alpha}{288\Pi}\mb{\pi}|_{V\setminus P}
    =\phi\mb{\pi}|_{V\setminus P}.
\]
Thus $P$ satisfies the cut bound and smaller-side requirement, and
its complement has expansion at least $\phi$, regardless of whether
$\mb{\pi}(P)<\beta\Pi$ or not.

The two cases establish the guarantees under Assumptions \eqref{ass:weights} and \eqref{ass:phi}
with cut approximation factor $O(q)$, balance factor
$\beta=\Theta(1/\log^5 n)$, and expansion threshold $\phi$.
By \cref{lem:removing-assumptions}, removing the assumptions
doubles the cut approximation factor and halves the balance factor,
while preserving expansion at least $\phi$. Thus the cut factor
remains $O(q)$, and the balance factor $\beta/2$ remains
$\Omega(1/\log^5 n)$, as required by \cref{thm:intro-main}.

\paragraph{Running time.}
Let $m$ be the number of edges in the given graph.
We assume the graph is preprocessed using the algorithm of Benczúr and Karger \cite{BK96} to only contain $\tO(n)$ edges in $\tO(m)$ time such that (1) all cuts remain within a constant factor of their original capacities, and (2) all cut capacities are at most the original ones.
This preserves the sparsity of the computed cuts, and expansion of the full graph, but not necessarily the expansion certificate after pruning. We hence use the sparsified graph for the oracle calls, but execute \algSP{} in the original (unsparsified) graph, using the set of artificial edges the oracle provides.

The oracle only adds $O(n)$ artificial edges per call, as the greedy construction in
Case~B2b uses up a vertex in each step. Hence, all augmented oracle graphs have at most
$\tO(n)+O(nT)=\tO(n)$ edges. If an artificial edge would have very small capacity, we
round its capacity up to $\alpha\beta/(n\Pi)$. This does not change the flow, so the oracle
response stays valid with the same width, and it increases the added capacity by at most
$\alpha\beta/\Pi=O(\alpha\beta)$ per call.

To apply \cref{thm:fair-cut}, we check that all instances of \algFC{} are polynomially
bounded. By \eqref{ass:weights} and \eqref{ass:phi}, we have $\pi\geq1$, $\Pi\leq n^{O(1)}$,
and $\alpha=288\phi\Pi\in[288,\,288W\Pi]$, so $\alpha\leq n^{O(1)}$.
\begin{itemize}
    \item \emph{Edge capacities.} The sparsified graph has capacities between $\Omega(1)$ and
    $O(W)$, as sampling only increases the capacity of kept edges and all degrees are
    preserved up to constant factors. Artificial edges have capacity at least
    $\alpha\beta/(n\Pi)\geq1/n^{O(1)}$ and total capacity $O(\alpha)$. The cycle edges of
    the reduction graph (\cref{sec:reduction-graph}) have capacity
    $M=c_M\nH(\capc(E)+\alpha)\leq n^{O(1)}$.
    \item \emph{Sources and sinks.} In Case~B, the values of $|s-t|$ lie between
    $\Omega(\alpha/\Pi^2)$ and $O(\alpha)$, as $k\in[1/\Pi,3]$. In \algMatching{}, they equal
    $d=8\alpha_H/(h\Delta)\in[\Omega(1/n),\,O(\alpha\log n)]$. In \algSP{}, every nonzero
    value of $|s-t|$ is either $d_F(v)$ or at least $\psi(v)/24$, and at most
    $d_F(v)+\psi(v)$, where $\psi(v)=72\phi\pi(v)\in[72/\Pi,\,72W\Pi]$ and every nonzero
    $d_F(v)$ is at least the smallest artificial edge capacity.
\end{itemize}
Hence, by \cref{thm:fair-cut}, every call to \algFC{} takes time $\tO(m')$ in a graph with
$m'$ edges. Each oracle call uses an expected number of $\tO(n^\kappa)$ calls to \algFC{} in
graphs with $\tO(n)$ edges, and \algSP{} uses two calls in the original graph. Accounting for
all extra work performed in the oracle, the total expected running time is thus
$\tO(m+n^{1+\kappa})$, as claimed.

\end{proof}

We now prove \cref{cor:sparsest-cut}, i.e., that the $\pi$-weighted Sparsest Cut can be
approximated within a factor $O(\sqrt{(\log n)/\kappa})$ in expected time $\tO(m+n^{1+\kappa})$.
Since balance is not required, this only needs the primal-dual algorithm with the new oracle of \cref{theorem:weighted-sparsest-cut-oracle} and does not require \algSP{}.

\begin{proof}[Proof of \cref{cor:sparsest-cut}]
Let $q=\sqrt{(\log n)/\kappa}$. It suffices to give a procedure that, for a given $\phi>0$,
either returns a cut $S$ with $\phi_G(S)=O(q\phi)$ or certifies $\phi_G^*\geq\phi$: as
$1/\bar r\leq\phi_G^*\leq2W/\bar r$ for $\bar r$ as in \cref{subsec:removing-assumptions}, we can
try all $O(\log n)$ powers of two in this range and return the cut for the smallest one that
yields a cut.

Under Assumptions \eqref{ass:weights} and \eqref{ass:phi}, we run the primal-dual algorithm as
in the proof of \cref{thm:intro-main}, but with $\beta=0$ in the oracle. Then the oracle never
adds edges, so no pruning is needed: either an oracle call returns a cut $S$ with
$\phi_G(S)=O(q\phi)$ by \eqref{eq:weighted-oracle-cut-guarantee}, or the dual certificate
shows $\phi_G^*\geq\alpha/(4\Pi)\geq\phi$. The running time is as in \cref{thm:intro-main}.
The assumptions are removed as in the proof of \cref{lem:removing-assumptions} with
$\beta=1/2$ (any constant $\beta\in(0,1/2]$ would work here). Its steps preserve the guarantee of either returning an $O(q\phi)$-sparse cut or
certifying $\phi_G^*\geq\phi$, up to a factor~$2$ in the sparsity.
\end{proof}

\subsection{Removing the Assumptions}\label{subsec:removing-assumptions}

In this subsection, we prove \cref{lem:removing-assumptions}. Throughout, we fix $q\geq1$,
$\beta\in(0,1/2]$, and the algorithm $\mathcal A$ as in the lemma, as well as a vertex weighting
$\pi:V\to\mathbb{R}_{\geq0}$ and a sparsity parameter $\phi>0$. Recall that every cut
$(S,V\setminus S)$ with $\emptyset\neq S\subsetneq V$ has capacity between $1$ and $W$, as $G$
is connected and all capacities are at least $1$. Moreover, scaling the weights does not change
the problem: for every $\lambda>0$, a set is $(q,\beta)$-valid for $(\pi,\phi)$ if and only if
it is $(q,\beta)$-valid for $(\lambda\pi,\phi/\lambda)$.

Let $\Pi=\pi(V)$, let $v^*$ be a vertex of
maximum $\pi$-weight, and let $r=\Pi-\pi(v^*)$ be the weight of all other vertices.
We call $v^*$ \emph{dominant} if $\pi(v^*)>\Pi/2$, i.e., if $v^*$ is heavier than all other
vertices combined. We define
\[
    \bar r=\min\{\Pi/2,\,r\}=
    \begin{cases}
        r & \text{if $v^*$ is dominant,}\\
        \Pi/2 & \text{otherwise.}
    \end{cases}
\]
Then $\bar r$ bounds the weight of every lighter side and of every
vertex other than $v^*$:
\begin{equation}\label{eq:rbar-bound}
    \pi(S)\leq\bar r\ \text{ for every lighter side $S$},
    \qquad
    \pi(v)\leq\bar r\ \text{ for every $v\neq v^*$}.
\end{equation}
Indeed, a lighter side $S$ always has $\pi(S)\leq\Pi/2$. If $v^*$ is not dominant, then
$\bar r=\Pi/2$, and every vertex has weight at most $\pi(v^*)\leq\Pi/2$. If $v^*$ is dominant,
then $\bar r=r$, and no lighter side can contain $v^*$, as it would weigh more than $\Pi/2$.
Hence, every lighter side and every vertex $v\neq v^*$ lies in $V\setminus\{v^*\}$ and has
weight at most $r$.

\paragraph{Bounds on $\phi$.}
Since every cut has capacity between $1$ and $W$, computing a $(q,\beta)$-valid set for
$(\pi,\phi)$ is trivial up to constants unless $1\leq\phi\bar r<W$:
\begin{itemize}
    \item If $\phi\bar r<1$, then every lighter
    side $S$ with $\emptyset\neq S\neq V$ satisfies
    $\capc(S,V\setminus S)\geq1>\phi\bar r \geq \phi\pi(S)$, where the last inequality is by \eqref{eq:rbar-bound}. Thus $G$ is
    $\pi$-expanding with quality $\phi$, and we return $\emptyset$.
    \item If $\phi\bar r\geq W$, then every cut whose lighter side $R$
    has $\pi(R)\geq\bar r/2$ is sparse, as
    $\capc(R,V\setminus R)\leq W\leq2\phi\pi(R)$, and we return such
    an $R$. If $v^*$ is dominant, then $\bar r=r$ and we take
    $R=V\setminus\{v^*\}$; here $G[V\setminus R]$ is a single vertex
    and thus trivially expanding. Otherwise, $\bar r=\Pi/2$ and all
    weights are at most $\Pi/2$. We add vertices to a set $S$ until
    $\pi(S)\geq\Pi/4$, which gives $\pi(S)<3\Pi/4$, and take $R$ as the
    lighter of $S$ and $V\setminus S$. Then $\pi(R)\geq\Pi/4=\bar r/2$,
    so $R$ is balanced and the expansion requirement does not apply.
\end{itemize}
In both cases, the returned set is $(2q,\beta/2)$-valid for $(\pi,\phi)$.
From now on, we assume
\begin{equation}\label{eq:nontrivial-scale}
    1\leq\phi\bar r<W ,
\end{equation}
which in particular implies $\Pi>0$.

\paragraph{Strictly positive weights.}
The primal-dual algorithm requires strictly positive weights, as
$D_\pi$ has to be positive definite. We therefore raise all small weights to a
common value $\varepsilon>0$, i.e., we define
\[
    \varepsilon=\frac1{4n}\min\Big\{\frac1{q\phi},\,\beta\Pi\Big\}
    \qquad\text{and}\qquad
    \pi'(v)=\max\{\pi(v),\varepsilon\}\quad\text{for $v\in V$}.
\]
Then $v^*$ is still a vertex of maximum $\pi'$-weight, and raising increases the weight of any
set by at most $\tau=\pi'(V)-\Pi\leq n\varepsilon\leq\min\{1/(4q\phi),\beta\Pi/4\}$.
We now show that this costs only constant factors.

\begin{claim}\label{claim:positive-weights}
If $S$ is $(q,\beta)$-valid for $(\pi',\phi)$, then the lighter $R$ of
$S$ and $V\setminus S$ with respect to $\pi$ is $(2q,\beta/2)$-valid
for $(\pi,\phi)$.
\end{claim}
\begin{proof}
By the bound on $\tau$, we have $\pi(R) \leq \pi'(R) \leq \pi(R) + \tau$.

\emph{Sparsity.} If $S=\emptyset$, then $R=\emptyset$ and there is
nothing to show. Otherwise, as $S$ is a lighter side for $\pi'$, we
have $\pi'(S)\leq \pi'(R)$ and thus
$1\leq\capc(S,V\setminus S)\leq q\phi\,\pi'(R)$. Hence
$\pi'(R)\geq1/(q\phi)\geq4\tau$, so $\pi(R)\geq \pi'(R)-\tau\geq \pi'(R)/2$ and, as $R$ and $S$ define the same cut, we obtain the desired $\capc(R,V\setminus R)\leq q\phi\,\pi'(R)\leq2q\phi\,\pi(R)$.

\emph{Expansion.} Suppose that $\pi(R)<(\beta/2)\Pi$. Then
\[
    \pi'(R)\leq \pi(R)+\tau<\tfrac34\beta\Pi\leq\tfrac12\Pi<\Pi-\pi(R)
    \leq\pi'(V\setminus R).
\]
So $R$ is the strictly lighter side for $\pi'$, i.e., $R=S$, and
$\pi'(S)<\beta\Pi\leq\beta\pi'(V)$. As $S$ is valid for $(\pi',\phi)$,
the graph $G[V\setminus R]$ is $\pi'$-expanding with quality $\phi$, and
hence also $\pi$-expanding with quality $\phi$, as $\pi'\geq\pi$.
\end{proof}

\paragraph{Polynomially bounded $\Pi$.}
After raising, all weights are at least $\varepsilon$, and by
\eqref{eq:rbar-bound} and \eqref{eq:nontrivial-scale} all vertices
except $v^*$ have weight below roughly $W/\phi$. If $v^*$ is not dominant,
the same holds for $v^*$, so only a dominant $v^*$ can be much heavier.
We cap its weight: let $r'=\pi'(V)-\pi'(v^*)\geq(n-1)\varepsilon>0$ be the $\pi'$-weight of all
other vertices, and let $\tilde\pi$ be obtained from $\pi'$ by setting
$\tilde\pi(v^*)=\min\{\pi'(v^*),\,r'/\beta\}$.
This does not change the problem, since $v^*$ remains dominant.

\begin{claim}\label{claim:cap-dominant}
Every $(q,\beta)$-valid set for $(\tilde\pi,\phi)$ is also
$(q,\beta)$-valid for $(\pi',\phi)$.
\end{claim}
\begin{proof}
We may assume that $\tilde\pi\neq\pi'$, as the statement is trivial otherwise.
Then $\pi'(v^*)>\tilde\pi(v^*)=r'/\beta>r'$, so under both weightings, $v^*$ is heavier than
all other vertices combined, and the two weightings agree
on all sets not containing $v^*$. Hence, in $G$ and in every induced
subgraph $G[U]$ with $v^*\in U$, the lighter sides are exactly the sets
not containing $v^*$, and they have the same weight under $\pi'$ and
$\tilde\pi$. As sparsity and expansion only depend on the weights of
lighter sides, both weightings define the same sparse cuts, and $G[U]$
is $\pi'$-expanding with quality $\phi$ if and only if it is
$\tilde\pi$-expanding with quality $\phi$. Finally, every lighter side
$S$ is unbalanced under both weightings, since
$\pi'(S)\leq r'<\beta\pi'(v^*)\leq\beta\pi'(V)$ and
$\tilde\pi(S)\leq r'<r'+\beta r'=\beta\tilde\pi(V)$.
Now let $S$ be valid for $(\tilde\pi,\phi)$. Then $S$ is also a lighter side
for $\pi'$, and $\capc(S,V\setminus S)\leq q\phi\,\tilde\pi(S)=q\phi\,\pi'(S)$.
As $S$ is unbalanced, $G[V\setminus S]$ is $\tilde\pi$-expanding with
quality $\phi$, and thus $\pi'$-expanding with quality $\phi$, since
$v^*\in V\setminus S$. Hence, $S$ is valid for $(\pi',\phi)$.
\end{proof}

\begin{proof}[Proof of \cref{lem:removing-assumptions}]
If $\phi\bar r<1$ or $\phi\bar r\geq W$, we can directly produce a $(2q,\beta/2)$-valid set for $(\pi,\phi)$, as described above.
Otherwise, \eqref{eq:nontrivial-scale} holds. Let $\mu=\min_v\tilde \pi(v)$, call $\mathcal A$
for $(\tilde \pi / \mu, \, \mu\phi)$ to obtain a set $S$, and return the lighter side $R$ of $S$
and $V\setminus S$ with respect to the original $\pi$.

The set $S$ is $(q,\beta)$-valid for $(\tilde \pi / \mu, \, \mu\phi)$, hence for $(\tilde \pi, \, \phi)$ by scaling, and for $(\pi',\phi)$ by \cref{claim:cap-dominant}.
By \cref{claim:positive-weights}, $R$ is $(2q,\beta/2)$-valid for $(\pi,\phi)$. Computing
$\pi'$, $\tilde\pi$, $\mu$, and $R$ takes $O(n)$ time.

It remains to show that $(\tilde \pi / \mu, \, \mu\phi)$ satisfies the requirements of
$\mathcal A$ in \eqref{eq:prerequisites}. Clearly every weight is at least $1$.
To bound the total weight, we show that all weights of $\tilde \pi$ lie between $\varepsilon$ and $2\bar r/\beta$.
For the lower bound, $\tilde\pi$ agrees with $\pi'\geq\varepsilon$ on all vertices except $v^*$, and
$\tilde\pi(v^*)=\min\{\pi'(v^*),r'/\beta\}\geq\varepsilon$ as $r'\geq\varepsilon$. Hence $\mu\geq\varepsilon$.

For the upper bound, first note that $\varepsilon$ is tiny compared to $\bar r$: as $\phi\bar r\geq1$ by
\eqref{eq:nontrivial-scale}, we have $\varepsilon\leq1/(4nq\phi)\leq\bar r/(4n)$.
Hence every vertex $v$ with $\pi(v)\leq\bar r$ satisfies
$\tilde\pi(v)\leq\pi'(v)=\max\{\pi(v),\varepsilon\}\leq\bar r$.
By \eqref{eq:rbar-bound}, this covers all $v\neq v^*$, and also $v^*$ if it is not dominant, as
then $\pi(v^*)\leq\Pi/2=\bar r$.
If $v^*$ is dominant, then $\bar r=r$, and since raising adds at most $n\varepsilon\leq\bar r/4$ to the weight of
$V\setminus\{v^*\}$, we have $r'\leq r+n\varepsilon\leq2\bar r$ and thus
$\tilde\pi(v^*)\leq r'/\beta\leq2\bar r/\beta$.
Together with $\mu\geq\varepsilon$, we obtain for every $v\in V$
\[
    \frac{\tilde\pi(v)}{\mu}
    \leq\frac{2\bar r}{\beta\varepsilon}
    =\frac{8n}{\beta}\max\Big\{q\phi\bar r,\,\frac{\bar r}{\beta\Pi}\Big\}
    \leq\frac{8n}{\beta}\max\Big\{qW,\,\frac1{2\beta}\Big\}
    \leq\frac{4nqW}{\beta^2},
\]
where we use $\phi\bar r<W$ by \eqref{eq:nontrivial-scale}, $\bar r\leq\Pi/2$, and
$\max\{a,b\}\leq ab$ for $a,b\geq1$. Summing over all vertices gives
$\tilde\pi(V)/\mu\leq4qn^2W/\beta^2$.

Finally, we check the bounds on the scaled sparsity parameter $\mu\phi$.
On the one hand, capping only changes the weight of $v^*$, so
$\tilde\pi(V)\geq\tilde\pi(V\setminus\{v^*\})=r'\geq r\geq\bar r$. Hence
$\mu\phi\cdot\tilde\pi(V)/\mu=\phi\tilde\pi(V)\geq\phi\bar r\geq1$.
On the other hand, for any $v\neq v^*$, we have
$\mu\phi\leq\phi\tilde\pi(v)\leq\phi\bar r<W$.
\end{proof}

\section{Applications}

\subsection{Expander Decomposition}\label{subsec:expander_decomposition}

We prove \cref{cor:exp-dec} to obtain our algorithm for expander decomposition using \cref{thm:intro-main}.
    Let $c_1, c_2$ be the range constants of \cref{thm:intro-main} for $G$. Fix $\kappa$ in the admissible range. Choose $\beta = \Theta(1/\log^5 n) \leq 1/2$ with a sufficiently small constant such that $\beta$ is a lower bound on the balance of all recursive calls.

    Let $\Pi = \pi(V)$ and assume that $\Pi > 0$, otherwise, return $V$ as one cluster. We define the scaled vertex weights as $\hat{\pi}(v) = \max\{1, n\pi(v)/\Pi\}$ for all $v \in V$, which gives that $1 \leq \hat{\pi}(v) \leq n$ and $n \leq \hat{\pi}(V) \leq 2n$. Similarly, we scale $\hat{\phi} = \Pi \phi / n$.

    Begin by processing $U = V$. If $U$ has constant size we handle it by explicit cut enumeration. If $G[U]$ is disconnected, we instead process each of its connected components, which cuts no edges. Otherwise,  
    we apply \cref{thm:intro-main} to $(G[U], \hat\pi|_U, \hat\phi, \kappa_U)$, where $\kappa_U = \max\{\kappa, \, c_1 / \log |U|\}$. 
    
    Let $R$ be the output of some call on $G[U]$. If $\hat\pi(R) \geq \beta \hat \pi(U)$, recursively process both $R$ and $U \setminus R$. Otherwise, output $U \setminus R$ as a final cluster and recursively process $R$ unless $R = \emptyset$.

    Consider the event that all calls to \cref{thm:intro-main}
    satisfy their guarantees.
    By construction, all final clusters $C$ were added when they were $C = U \setminus R$ for a recursive call on $G[U]$ with result $R$ or were handled explicitly because they have constant size.
    By \cref{thm:intro-main}, it is therefore w.h.p. $\hat \phi \hat\pi|_C$-expanding, which gives the first property as $\hat \phi \hat\pi \geq \phi \pi$.
    
    For the capacity of the inter-cluster edges, observe that for every split $(R, U \setminus R)$, it holds $\capc(R, U \setminus R) \leq q \hat \phi \hat\pi(R)$
    with $q = O(\sqrt{(\log n)/ \kappa_U})= O(\sqrt{(\log n)/ \kappa})$, as $\kappa_U \geq \kappa$.
    Using a standard charging argument, we charge these cut edges to the vertices in $R$. Each $v \in R$ is charged $q\hat\phi\hat \pi(v)$. 
    As $R$ is the smaller side, 
    each charge halves the weight of the cluster containing v; every charged vertex has $\hat\pi(v) \geq 1$, hence every vertex is charged at most $\log (\hat\pi(V)) = O(\log n)$ times.
    It follows that the total cut capacity is at most 
    $
        O(q\hat\phi \hat\pi(V) \log n)
        = O(\phi \Pi \cdot q \log n)
    $.
    For the running time, note that every call to \cref{thm:intro-main} decreases the remaining $\hat\pi$-weight by at least a factor $1-\beta$, and between two such calls, we split into connected components at most once. The recursion depth is hence $O(\log(\hat\pi(V)) / \beta) = O(\polylog n)$. At every recursion level, the recursive instances are disjoint, so their total number of edges is at most $|E|$. Since $|U|^{1+\kappa_U}=O(|U|^{1+\kappa})$, the running time at a fixed
    depth satisfies
    \[
        \sum_U |U|^{1+\kappa_U}
        =O\!\left(\sum_U |U|^{1+\kappa}\right)
        = O\!\left(n^\kappa\sum_U |U|\right)
        = O(n^{1+\kappa}).
    \]
    Thus \cref{thm:intro-main} gives
    $\tO(m+n^{1+\kappa})$ expected work at each depth. Summing over
    the polylogarithmic depth gives the stated running time.

    Finally, a union bound on the $O(n)$ calls to \cref{thm:intro-main} gives a success with high probability.

\subsection{Hierarchical Congestion Approximator}\label{subsec:congestion_approximator}
We consider a sparsest cut oracle with balance guarantees,
parametrized by a quality factor $\q \geq 1$ and a
balance factor $\bal \in [0,1/2)$.

\begin{subroutine*}[\algSC$(G,\pi,\phi)$]\label{bb:algSC}
    Given a graph $G=(V,E)$ with nonnegative edge capacities $\capc$, vertex weights $\pi: V \to \mathbb{R}_{\geq 0}$ and a
    sparsity parameter $\phi \in (0,1)$, the algorithm \algSC{} computes a (potentially
    empty) set $R \subseteq V$, with  $\pi(R) \leq \pi(V\setminus R)$ such that
    \begin{enumerate}
    \item $R$ is $\phi$-sparse w.r.t.\ $\pi$, i.e.,
    $\capc(R, V \setminus R) \leq\phi \pi(R)$; and %
    \item if $R$ is very imbalanced, i.e.,
    $\pi(R)\leq\bal\pi(V)$, then $G$ is
    $(\phi/\q)\cdot\pi|_{V\setminus R}$-expanding with high
    probability. 
    \end{enumerate}
\end{subroutine*}

The algorithm of Henzinger, Münk and Räcke~\cite{DBLP:conf/stoc/HenzingerMR26} can be seen as a reduction, where if one has an algorithm for \algFC{} and can implement \algSC{} with quality $q$ and balance $\Theta(1/\polylog n)$, then one obtains an algorithm that constructs a hierarchical congestion approximator with approximation quality $O(q \log n \log \log n)$ in near-linear time.
Given our main theorem, it is a direct corollary that we can implement \algSC{} with quality $q = \sqrt{(\log n)/\kappa}$ for $\kappa$ in the range $[\Theta(1/\log n), \  \Theta(1)]$.
The analysis of Henzinger, Münk and Räcke however has the technical assumption that $q = \Omega(\log n)$, we hence cannot apply it directly. In this section we adapt the analysis of their algorithm to work without this assumption. Plugging in our improved implementation of \algSC{} into their framework while leaving the rest of the algorithm unchanged then gives our result for hierarchical congestion approximators.

\begin{corollary}\label{thm:sparsest_cut_apx}
    Assume we are given a graph $G=(V,E)$ with $n = |V|$ and $m=|E|$.
    There are constants $c_1, c_2>0$ such that for every $\kappa \in [c_1/\log{n}, \, c_2]$, we can implement \algSC{} with approximation quality
    $
        \q = O (\sqrt{(\log{n})/\kappa}  )
    $
    and balance factor $\bal =  \Theta(1/\log^5{n})$.
    The expected running time is $\Tsc = \tO(m+n^{1+\kappa})$.
\end{corollary}

\subsubsection{Definitions and Preliminaries}

We repeat relevant definitions from \cite{DBLP:conf/stoc/HenzingerMR26}.

For a set $S \subseteq V$, let the \emph{boundary} or \emph{border} $\pp{S}$
denote the set of edges with exactly one endpoint in $S$. For a collection of (not necessarily disjoint)
subsets ${\mathcal C}=\{S_1,\dots,S_k\}$ we use $\partial{\mathcal C}$ as a
shorthand for $\bigcup_{S\in{\mathcal C}}{\partial S}$.

\paragraph{Partition.} A \emph{partition $\X$ of a subset $S$ of  $V$} is a family of disjoint non-empty subsets
$X_1,\dots,X_k$ such that $\bigcup_{i=1}^k X_i=S$.
Note that $\X = \{S\}$ means that the partition contains exactly one set, namely $S$, i.e., it is a trivial partition.

For a partition $\X$ we use $\pp{\X}$ to denote the set of edges such that one endpoint belongs to one set $A$ of $\X$  and the other endpoint does not belong to $A$. Given two partitions $\X$ and
$\X'$ of two disjoint vertex sets $X$ and $X'$ we use $\X \uplus \X'$ to denote
the union of the two families, $\X\uplus\X'=\{S:S\in\X\text{ or }S\in\X'\}$.

\paragraph{Congestion approximator.} Let $\alpha \ge 1$. An
\emph{$\alpha$-congestion approximator $\C$} for a graph $G=(V,E)$ with edge
capacities $\capc$ is a collection of subsets of $V$ such that for any demand
$d$ satisfying for all $X \in \C$, $|d(X)| \le \partialc{\pp{\C}}(X)$, there
exists a flow in $G$ routing $d$ with congestion $\alpha$. Note that if the
condition is violated for at least one set $X \in \C$ then we know that no such
flow with congestion 1 exists, but we do not know that no flow with congestion
$\alpha>1$ exists. Thus, the existence of a flow routing $d$ can be checked
simply by checking this condition for all $X \in \C$. We refer to $\alpha$ as
the \emph{approximation guarantee} of the congestion approximator.

\paragraph{Hierarchical decomposition.}
A (partial) \emph{hierarchical decomposition} of $G$
is a sequence $\P=(\P_1,\dots,\P_L)$ of distinct partitions
such that
\begin{itemize}
\item $\P_1$ is the partition $\{V\}$ with a single cluster, and
\item for every $i>1$, $\P_{i}$ is a \emph{refinement} of $\P_{i-1}$, i.e., for
$X\in \P_{i}$ there exists a cluster $P\in\P_{i-1}$ with $X\subseteq P$. We
call $P$ the \emph{parent cluster} of $X$ and denote it by $\parent_\P(X)$.
\end{itemize}

We refer to the unique cluster $V\in\P_1$ as the \emph{root-cluster} of $\P$ and use the \emph{height}  $L$ to denote the number of partitions in the hierarchical decomposition.
We define $\parent_\P(V)=V$. If $\P_L=\{\{v\}\mid v\in V\}$ is the partition
into singletons, we call $\P$ \emph{complete}.

A hierarchical decomposition can be represented in a natural way by a tree
structure $\mathcal T$ where each cluster $X$ in a partition is represented by
a node in the tree (and by abuse of notation we also call that node $X$) and
$X$ is a child of $\parent(X)$. Thus all nodes that belong to the same
partition are on the same level of $\mathcal T$.

\paragraph{\mathversion{bold}$\lambda$-border routability.\mathversion{normal}}

While constructing the hierarchy we will use the concept of border routability.
Given a set $X\subseteq V$, a subset $U \subseteq X$ and $\lambda >0$,  
we say that a cut $E(U,X\setminus U)$ is \emph{$\lambda$-border-routable 
through  $U$}, if for any non-negative vertex weight function $\v{s}$ with $|\v{s}| \le \deg_{E(U,X \setminus U)}$ there exists a non-negative vertex weight $\v{t}$ with $|\v{t}| \le\deg_{E(U,V \setminus X)}/\lambda$ and an $(\v{s},\v{t})$-flow in $G[U]$ with
congestion $2$\footnote{Any constant would work.}. Note that if $G[X]$ is connected and $X$ does not have any outgoing edges (e.g.~$X = V$),  then $\v{t}$ must be the all-0 vector while $\v{s}$ does not need to be an all-0 vector, which implies that $X$ cannot be $\lambda$-border-routable for any $\lambda>0$.

\subsubsection{Approximation Guarantee}

Our goal is to design an algorithm that constructs a hierarchical decomposition that fulfills certain properties and will then show that this naturally gives a congestion approximator.
More specifically, we call every set that belongs to a partition of the constructed (partial) hierarchical decomposition a \emph{cluster}.
Our goal is to design a hierarchical decomposition in which every
  cluster fulfills certain expansion properties w.r.t.\ its partitioning into
  sub-clusters. Formally, we define for a hierarchical decomposition
  $\P=(\P_1,\dots,\P_L)$ the function $f_\P$ for a level-$i$ cluster $X$ in the hierarchy as
\[
  f_\P(X):=\left\{
  \begin{array}{ll}
       1                                         & i=1\\
       \log_2({|\parent_\P(X)|}/{|X|}) & \text{otherwise.}
  \end{array}\right.
\] 
For each level $i$, we denote by $X_v^{(i)}$ the unique
cluster in $\P_i$ containing vertex $v$, and by
$X_e^{(i)}$ a smallest cluster in $\P_i$ containing
at least one endpoint of edge $e$. Furthermore, we define an $m$-dimensional congestion vector $\cong$ with non-negative entry $\con$ for each edge $e$.
We say a level $i$ cluster $X$ is
\emph{subcluster routable with congestion $\cong$} if every demand $d$ with $|d|\le\deg_{\partial \P_{i+1}}|_X$ can be
routed
in $G[X]$ with congestion vector at most $\cong$.
Our hierarchy construction algorithm \algCH{} will build a complete hierarchical decomposition so that (A) every level-$i$ non-leaf cluster is subcluster routable with congestion $\cong$ with $\cong_e:= \mycong$ for $e \in G[X]$ and 0 otherwise, and (B) $L= O(\log n)$. The next theorem states that the set of clusters in such a decomposition is a ``high-quality'' congestion approximator.
For constant $\kappa$, we have $\q=\Theta(\sqrt{\log n})$ and thus $\gamma = \Theta(1/\sqrt{\log n})$, which gives the desired approximation
ratio of $O(\log^{1.5}n \log \log n)$ for our congestion approximator.

\begin{theorem}
Let $\gamma = 1/(500e\q)$.
A complete hierarchical decomposition of logarithmic height $L$ in which each
level-$i$ non-leaf cluster $X$ is subcluster routable with congestion $\cong$
given by $\cong_e:=\mycong$ for $e\in G[X]$ and $\cong_e:=0$ otherwise gives a congestion approximator with approximation guarantee $\fcong$.
\end{theorem}

\begin{proof}
Throughout this proof we use $X_v^{(i)}\in\P_i$ to denote the level-$i$ cluster
that contains $v$ within the partition $\P_i, i\ge1$ from the hierarchy.

Suppose we are given a demand vector $d:V\rightarrow \mathbb{R}$ such that
$|d(X)|\le\partialc{\partial\P_i}(X)$ holds for every $X\in \P_i$ and every 
$i\in\{1,\dots,L\}$. \emph{We have to show that we can route $d$ in $G$ with congestion at
most $\fcong$.}
This shows that $\P$ is a congestion approximator with approximation guarantee $\fcong$. 

To do so, we use the following steps:
(1) Decomposition of $d$ into level-based flows $d_i$ such that (a) $d_{i+1}-d_i$ can be routed inside the graphs $G[X]$ for all $X \in \P_i$  and (b) the sum $\sum_i (d_{i+1}-d_i)$ equals $d$.
(2) Show that $(d_{i+1}-d_i)|_X$  can be routed within $G[X]$ with suitable congestion.
(3) Summing up the congestion resulting from all flows $d_{i+1}-d_i$ along any edge $e$ will then give the desired congestion bound. 

(1) We next explain how we route $d$. The basic idea is to
route $d$ level by level. To do so we need to define a suitable demand $d_i$ for each level $i$.

For level 1, we define $d_1(v) = 0$ for every $v \in V$.
For $i>1$ we define the \emph{level-$i$ demand} $d_i(v)$ of a vertex $v$ as 
$$
  d_i(v)=\frac{\partialc{\partial\P_i}(v)}{\partialc{\partial\P_i}(X_v^{(i)})}d(X_v^{(i)})\enspace.
$$
Recall that wlog the graph is connected and, thus, $\partial\P_i(X)\neq 0$ for each $X \in \P_i$.
Further observe that $d_i(X) = \sum_{v \in X} d_i(v) = \sum_{v\in
  X}\frac{\partialc{\partial\P_i}(v)}{\partialc{\partial\P_i}(X)}d(X) = d(X)$
for each $X\in\P_i$. From this we get
$\sum_v d_i(v)=\sum_{X\in\P_i}d_i(X)=\sum_{X\in\P_i}d(X)=\sum_{v}d(v)=0$, i.e., $d_i$ is a proper
demand vector.

Note that if the hierarchical decomposition is complete, i.e., $\P_L$ consists of only singleton clusters, then the definition of $d_i$ implies that $d_L = d$.
Next we assume we have  for
$i\in\{1,\dots,L-1\}$ a flow that routes demand $d_{i+1}-d_{i}$. 
Summing all these flows gives a flow that routes demand $d_L-d_1=d$.
Thus, we are left with giving a flow that routes the demand $d_{i+1}-d_i$. 

Again, we partition the demand into several sub-demands, one for each cluster $X\in\P_i$. Formally, the \emph{subflow for cluster} $X\in\P_i$ routes demand vector $d_{i+1}|_X-d_i|_X$ \emph{inside} 
$G[X]$. Note that $d_{i+1}|_X-d_i|_X$ is indeed a proper demand vector for $G[X]$ as $\P_{i+1}$ is a refinement of $\P_i$ and, thus, 
$d_{i+1}(X)= \sum_{Z \in \P_{i+1}, Z \cap X \ne \emptyset} d_{i+1}(Z) = \sum_{Z \in \P_{i+1}, Z \cap X \ne \emptyset} d(Z) = d(X) = d_i(X)$ holds for any cluster $X\in\P_i$, so $\sum_{v\in X}(d_{i+1}|_X-d_i|_X)(v)=0$.

(2) Let $S\subseteq X$ be any subset in $X$ and assume wlog that
$\partialc{\partial\P_{i+1}}(S)\le \partialc{\partial\P_{i+1}}(X\setminus S)$
inside $G[X]$. 
We want to show that $d_{i+1}|_X - d_i|_X$ can be routed in $G[X]$
with congestion at most $2\cdot(\mycong)$ for any edge $e \in G[X]$. To apply \cref{lem:new} to the subflow for $X$, we show that
$|(d_{i+1}-d_i)|_X|\leq 2\deg_{\pp{\P_{i+1}}}|_X$.

Note that for $i>1$
\begin{equation*}
\begin{split}
\Big|\sum_{v\in S}d_{i+1}(v)-\sum_{v\in S}d_i(v)\Big|
   &\le \sum_{v\in S}|d_{i+1}(v)|+\sum_{v\in S}|d_i(v)|\\
   &= \sum_{v\in S}\frac{\partialc{\partial\P_{i+1}}(v)}{\partialc{\partial\P_{i+1}}(X^{(i+1)}_v)}|d(X^{(i+1)}_v)|+
        \sum_{v\in S}\frac{\partialc{\partial\P_{i}}(v)}{\partialc{\partial\P_{i}}(X_v^{(i)})}|d(X_v^{(i)})|\\
   &\le\partialc{\partial\P_{i+1}}(S)+\partialc{\partial\P_{i}}(S)\le
     2\partialc{\partial\P_{i+1}}(S)\enspace,
\end{split}
\end{equation*}
where the third inequality uses the fact that
$\partialc{\partial\P_j}(Y)\ge d(Y)$ holds for any level $j$ cluster $Y$. 

For $i=1$ the only cluster is $V$. The demand in the flow $d_{2}-d_1=d_{2}$
that has to cross the cut $S$ is
\begin{equation*}
\begin{split}
\Big|\sum_{v\in S}d_{2}(v)\Big|
   &\le \sum_{v\in S}|d_{2}(v)|
   = \sum_{v\in S}\frac{\partialc{\partial\P_{2}}(v)}{\partialc{\partial\P_{2}}(X^{(2)}_v)}|d(X^{(2)}_v)|\\
   &\le\partialc{\partial\P_{2}}(S)\enspace.
\end{split}
\end{equation*}

Applying \Cref{lem:new} shows that the subflow problem for any cluster $X$ in the hierarchical
decomposition can be solved with congestion $2\cdot(\mycong)$ for any edge $e \in G[X]$. 

(3) Now fix an edge
$e=(u,v)$ and let $k$ denote the largest level in the hierarchy such that
$u$ and $v$ are contained in the same $k$-level cluster. Let $X_i$,
$i\in\{1,\dots,k\}$ denote the $i$-level cluster that contains $e$ and let $X_{k+1}$ denote the child of $X_k$ with smaller cardinality (note that $e$ has exactly one endpoint in $X_{k+1}$). As the clusters $X_L$ are singletons, $k<L$, so $X_{k+1}$ is well-defined. The
congestion of $e$ due to all flow problems is at most 
\begin{equation*}
\begin{split}
&6 \log \log n \sum_{i=1}^k (1+f_\P(X_i))/\gamma + 22 \sum_{i=1}^{k} \log(|X_i|/|X_{i+1}|)\\
&= 6\log\log n\,\big((k+1)+\log|X_1|-\log|X_k|\big)/\gamma + 22 \log (|X_1|/|X_{k+1}|)\\
&\le\fcong.
\end{split}
\end{equation*}
Here, we use that $f_\P(X_1)=1$ and $f_\P(X_i)=\log|X_{i-1}|-\log|X_i|$ for $i\geq2$, as
$X_{i-1}=\parent_\P(X_i)$, so that the sum telescopes, as well as $k+1\leq L$ and $|X_1|=|V|=n$.
This completes the proof of the desired congestion bound for routing $d$ in $G$.
\end{proof}

\subsubsection{Hierarchy Construction Algorithm}
\label{sec:hierarchy}\label{subsec:ConstructingHierarchy}

In this section we give an algorithm that efficiently constructs a
complete hierarchical decomposition  $\P=(\P_1,\dots,\P_L)$ of logarithmic height in which each
level-$i$ non-leaf cluster $X$ is subcluster routable with congestion $\cong$
given by $\cong_e:=\mycong$ for $e\in G[X]$ and $\cong_e:=0$ otherwise.
To build the hierarchy $\P=(\P_1,\dots,\P_L)$ we need the following subroutine,
called \magicpart{}, whose implementation in time $\tilde O(m)$ is given in~\cite{DBLP:conf/stoc/HenzingerMR26}. Note that the hierarchy construction algorithm 
is identical to the algorithm in~\cite{DBLP:conf/stoc/HenzingerMR26}. However, \magicpart{} uses our new, improved subroutine \algSC{} from \cref{thm:sparsest_cut_apx}.

\begin{subroutine*} [\magicpart{}$(G,X,\X,\phi)$]\label{bb:part}
We are given a graph $G=(V,E)$, a subset $X\subseteq V$, a partition $\X$
of $X$ with $z:=\max_{C\in\X}|C|$, and an expansion
parameter $\phi$ with $0<\phi\le1/4$. Set $\t:=\min\{1/(440\q),\bal\}$ as in
\cite{DBLP:conf/stoc/HenzingerMR26}. The procedure \magicpart{} returns
a (possibly empty) subset $U \subset X$ with $|U| \le |X|/2$ and a new
partition $\Y$ of $X$ with
$U\in\Y$ (if $U\neq\emptyset$) and $|Y|\le\max\{z,|X|/2\}$ for all $Y\in\Y$. Furthermore,
\begin{enumerate}
  \item the cut $E(U,X\setminus U)$ is $1/\phi$-border routable through $U$
    with congestion $2$, w.h.p.\ \label[property]{prop:partition:border-routable}
      \item \textbf{either}
 $\deg_{\partial \Y}(U) \ge (\t/20) \cdot \deg_{\partial \Y}(X)$ and
      $\deg_{\partial\Y}(X)\le \deg_{\partial\X}(X)+2\capc(U,X\setminus U)$

      \noindent
      \textbf{or} $G[X \setminus U]$ is $\deg_{\partial \mathcal{Y}}$-expanding
      with quality $\phi/(500\q)$, w.h.p.\label[property]{prop:partition:expansion}
  \end{enumerate}
\end{subroutine*} 
Starting with an initial partition that consists only of the set
$V$, the hierarchy construction algorithm applies \magicpart{} repeatedly to the leaf clusters of the current
partial hierarchical decomposition until each leaf cluster consists of a
singleton vertex. As was observed in~\cite{DBLP:conf/stoc/HenzingerMR26} in the first call to
\magicpart{} no bad child event occurs, i.e., the returned set $U$ is the empty
set.
\begin{observation}\label{obs:part-no-bdry}
    Let $\X$ be the partition of $V$ into singletons.
   Executing \magicpart{}$(G, V, \X, \phi)$ returns an empty set $U$ together with a partition $\Y$ and $G$ is $\deg_{\pp{\Y}}$-expanding with quality $\phi/(500\q)$.
\end{observation}

Let $\gamma = 1/(500 e \q)$ and $g_\P(X) = 3\log \log n(1+f_\P(X))$. Note that for $\phi = 1/g_\P(X)$ it holds that $\phi/(500\q) = e\gamma/g_\P(X)$. We next give the details of \algCH{} as given in~\cite{DBLP:conf/stoc/HenzingerMR26}.

{
\makeatletter
\@beginparpenalty=10000
\makeatother

\pagebreak[1]
\bigskip\par\noindent
\textbf{Algorithm} \algCH{($G$)}\label{bb:algCH}
\begin{itemize}
\item \textbf{Construct levels 1 and 2.}~~Let $\P$ be the (partial)
hierarchical decomposition consisting only of one level, $\P_1$, that
contains only the root-cluster $V$, i.e., $\P_1=\{V\}$. Let $\X$ be the partition of
$V$ into singletons.
Call
\magicpart{}$(G, V, \X,1/g_\P(V))$ to obtain a set $U$ and a partition $\Y$
of $V$. Note that then $G[V]$ is $\deg_{\partial \Y}$-expanding with quality
$e\gamma/g_\P(V)$, as $U$ must be empty (see
\cref{obs:part-no-bdry}). We set $\P_1 = \{V\}$ and $\P_2 = \Y$. Then
$\P=(\P_1,\P_2)$ is a partial hierarchical decomposition with height $L=2$.

\item
\textbf{Construct further levels.}~~
\begin{enumerate}
\item Assume $\P =(\P_1 , \ldots, \P_L)$ is the partial hierarchical
decomposition constructed so far. If every cluster is a singleton cluster, return $\P$ and terminate the algorithm. Otherwise, mark every non-singleton cluster
$X \in \P_L$ as unprocessed and initialize $\X_X$ as the partition of
singletons for each such $X$. 
\label[step]{nextlevel}
  
\item \textbf{While} there is an unprocessed cluster $X \in \P_L$, process $X$
by calling \magicpart{}$(G,X,\X_X,1/g_\P(X))$ to obtain a set $U \subset X$,
$|U| \le |X|/2$, and a partition $\Y$ of $X$.\label[step]{step:two}
\begin{itemize}
\item If $U = \emptyset$, update $\X_X\gets\Y$, mark $X$ as processed, and
end this iteration of the while loop, i.e. go to the beginning of
\cref{step:two}.
  \item \emph{Bad child event.} Otherwise,  $U$ is called the \emph{bad child} and we split $X$ in $\P_L$ into two parts by removing $X$
  from $\P_L$ and inserting $U$ and $X \setminus U$. Note that $U \in \Y$, so by
  removing $U$ from $\Y$ we obtain a partition $\Y'$ of $X \setminus U$.  Set $\X_{X \setminus U} \gets \Y'$ and $\X_U \gets \{U \}$
  \footnote{
  This operation can be seen as a fuse operation, namely $\X_U = (\X_U - U)\cup \{U\}$}.

  \item If $\deg_{\partial \Y}(U) \ge \t/20 \cdot \deg_{\partial \Y}(X)$ and
      $\deg_{\partial\Y}(X)\le \deg_{\partial\X}(X)+2\capc(U,X\setminus
      U)$
  (\enquote{either}-case of \cref{prop:partition:expansion}), mark both new clusters $U$ and
  $X \setminus U$ as unprocessed.
    \item Otherwise, mark $U$ as unprocessed and $X \setminus U$ as processed.
  \end{itemize}

  \item Once all clusters are processed, set
  $\P_{L+1} = \bigcup_{X\in\P_L} \X_X$, add $\mathcal{P}_{L+1}$ to
  $\mathcal{P}$, and increment $L$.  
\end{enumerate}
\end{itemize}
}

\def\CO{11}
\def\pcong{\gamma /g_\P(X)}
\begin{lemma}\label{lem:new}
    Let $\gamma = 1/(500e\q)$.
    Then for each non-leaf level-$i$ cluster $X \in \P_i$ any demand $s$ with
    $|s|\le\deg_{\pp{\P_{i+1}}}|_X$
    can be routed in $G[X]$ with congestion at most $\mycong$ on edge $e\in G[X]$.
\end{lemma}
\begin{proof}
 
  Fix a non-leaf cluster $X$
  on some level $i$ in the final hierarchy. 
  
  \paragraph{\mathversion{bold}(Step 1)} We first show that $X$ is
  $\deg_{\pp{\P_{i+1}}}$-expanding with quality $e\pcong$,
  where $e$ is the Euler's constant, \emph{just after level $i+1$ of the hierarchy has been
  constructed}. This is equivalent to showing that any demand $s$ with $|s|\le\deg_{\pp{\P_{i+1}}}|_X$ can be routed in $G[X]$ with congestion on each edge at most $g_\P(X)/(e\gamma)$ at that point in time.

  Let $A$ denote the child of $X$ that contains both endpoints of $e$ right after the level $i+1$ has been constructed, if such a child exists. If no such child exists, then $e$ is an inter-cluster edge in $\P_{i+1}$ at this point and also at the completion of the algorithm and no additional flow needs to be routed through $e$. Thus, $e$'s congestion at the end of the construction algorithm is  $g_\P(X)/(e\gamma)$.
If $A$ exists and it also exists at the end of the construction algorithm, then $A$ was marked as processed cluster during the construction of level $i+2$ and, thus, no further modifications of $\P_{i+1}$ happen within $A$. Specifically, no bad child event partitions $A$ further. Thus, no further flow needs to be sent through $e$ and its congestion at the end of the construction algorithm is  $g_\P(X)/(e\gamma)$.
  
  However, if $A$ does not exist at the end of the construction algorithm then $A$ was processed by \magicpart{} during the construction of level $i+2$, which caused bad child events that subdivided $A$ further in
  $\P_{i+1}$. This in turn may worsen the expansion
  property of the level-$i$ cluster $X$, which can lead to further congestion on the edges in $G[A]$. We analyze this case in Step 2.
  
  \paragraph{\mathversion{bold}(Step 2)} We will show that \emph{after the construction of level $i+2$ is finished}, $X$ fulfills the desired property, i.e., any demand $s$ with $|s|\le\deg_{\pp{\P_{i+1}}}|_X$ can be routed in $G[X]$ with congestion at most $g_\P(X)/\gamma + 11 f_\P(X^{(i+1)}_e) =\mycong$  on edge $e \in G[X]$. The
  construction of further levels of the hierarchy does not change $\P_{i+1}$ anymore, and, hence,
  $X$ has the desired property in the end of the algorithm. As this holds for any $X$ the lemma
  follows.

   \paragraph{\mathversion{bold}Step 1: Analysis of the expansion of level $i$ clusters after the
    construction of level $i+1$.\mathversion{normal}}%
  \mathversion{normal} To construct $\P_{i+1}$ Algorithm \algCH{} calls the
  subroutine \magicpart{} on every non-processed clusters until no such
  clusters are left and then the union of the partition $\X_X$ of each
  processed cluster $X$ forms the new partition $\P_{i+1}$. Thus, to show that
  each cluster is $\deg_{\pp{\P_{i+1}}}$-expanding with quality
  $e\pcong$ just after level $i+1$ has been constructed, it
  suffices that each processed cluster $X$ is $\deg_{\pp{\X_X}}$-expanding with
  quality $e\pcong$ when it is marked as being processed.

  To process an unprocessed cluster $X$, algorithm \algCH{} calls
  \magicpart{}$(G, X, \X_X, 1/g_\P(X))$ which returns a set $U$ and a new
  partition $\Y$.
  Let us denote $\X_X$ at the time of the call by $\X$.
  \algCH{} then proceeds as follows. It makes sure that the
  cluster $X \setminus U$ is part of $\P_i$ either because $U=\emptyset$ and
  $X$ already belongs to $\P_i$ or because $U \ne \emptyset$ and $X$ is removed
  from $\P_i$ and $X \setminus U$ (and also $U$) are added to $\P_i$. The
  cluster $U$ is marked as unprocessed. The cluster $X \setminus U$ is marked
  as processed if (i) either $U=\emptyset$ or (ii) the conditions of the
  \enquote{either}-case of \cref{prop:partition:expansion} of \magicpart{} do
  not hold (i.e., $\deg_{\pp{\Y}}(U) < \t/20 \cdot \deg_{\pp{\Y}}(X)$ or
  $\deg_{\pp{\Y}}(X) > \deg_{\pp{\X}}(X) + 2\capc(U, X \setminus U)$).

  In both cases, the output of \magicpart{} satisfies the second alternative of
  \cref{prop:partition:expansion} of \magicpart{}, i.e., $G[X\setminus U]$ is
  $\deg_{\pp{\X_{X\setminus U}}}$-expanding with quality at least
  $1/(500\q g_\P(X))$.
  As $\gamma = 1/(500e\q)$ it follows
  that this quality equals $e\pcong$.

  The construction of level $i+1$ only ends once all clusters are marked as
  processed and, thus, each cluster $X$ in $\P_i$ is
  $\deg_{\pp{\X_X}}$-expanding with quality $e \pcong$. Note
  that once all clusters in $\P_i$ are marked as processed it follows that each
  cluster $X$ in $\P_i$ is $\deg_{\pp{\P_{i+1}}}$-expanding with quality
  $e \pcong$ as
  $\deg_{\pp{\X_X}}|_X = \deg_{\pp{\P_{i+1}}}|_X$.

   \paragraph{\mathversion{bold}Step 2: Analysis of the expansion of level $i$ clusters after the
    construction of level $i+2$.\mathversion{normal}}%
   Fix a non-leaf level-$i$ cluster $X$ and  let $\X$ denote the partition of $X$ right after level $i+1$ has been constructed. During the construction of level $i+2$ the partition of $X$ on level $i+1$ may
  change due to bad child events happening while a child of $X$ is processed by \magicpart{}. Let $\Y$ denote the partition of $X$  after
  the construction of level $i+2$ has finished. Observe that $\Y$ is a
  refinement of $\X$. We need to show that
  any demand $s$ with $|s|\le\deg_{\pp{\P_{i+1}}}|_X$ can be routed in $G[X]$ with congestion on edge $e\in G[X]$ at most $\mycong$ when
  the construction of level $i+2$ is complete. As $\Y$ equals $\P_{i+1}$  restricted to $X$ when the construction of level $i+2$ is complete, this is equivalent to showing
  that any demand $s$ with $|s|\le\deg_{\pp{\Y}}|_X$ can be routed in $G[X]$ with congestion on edge $e \in G[X]$ at most $\mycong$.

Let $\mb{d}$ be an arbitrary demand
  vector in $X$ with $|\mb{d}|\le\deg_{\pp{\Y}}|_X$. We show that we can route $\mb{d}$ with the desired
  congestion  inside $G[X]$.
  The idea is to (a) first route $\v{d}$ from $\deg_{\pp{\Y}}$ to
  $\deg_{\pp{\X}}$ with small congestion (using border-routability), calling the resulting flow the \emph{to-border flow for $X$}, and (b)
  then apply the fact that we know from above how to route any demand $\v{d'}$
  with $|\v{d'}| \le \deg_{\pp{\X}}$ with small congestion.

  Recall that $X_e^{(i+1)}$ denotes a smallest cluster in $\P_{i+1}$ containing at least one endpoint of edge $e$.
  More formally, in order to route $\v{d}$ we will (a) 
  route a
  to-border $(\mb{d},\mb{t})$-flow for some suitable demand $\mb{t}$ with
  $|\mb{t}|\le\alpha\deg_{\pp{\X}}|_X$ for some constant $\alpha\le e \approx 2.718 $ with
  congestion $\con \le 4 
  \alpha\log(|X|/|X^{(i+1)}_e|) \le \CO f_\P(X^{(i+1)}_e)$ for every edge $e \in G[X]$. 
  Then (b) we are left with routing demand
  $\mb{t}$ inside $G[X]$, but we know already that we can do that with small
  congestion: We are guaranteed by the above that $G[X]$ is
  $e \gamma/g_\P(X)\cdot\deg_{\pp{\X}}$-expanding, and, thus, by
  \cref{lem:cutflow}, we can route any demand $\mb{d'}$ with
  $|\mb{d'}|\le \alpha \deg_{\pp{\X}}|_X$ with congestion
  $\alpha g_\P(X)/(e\gamma ) \le  g_\P(X)/\gamma$ inside $G[X]$. The sum of the two flows then has congestion at most
  $g_\P(X)/\gamma  + \CO \log(|X|/|X^{(i+1)}_e|)$ on every edge $e \in G[X]$ and routes $\v{d}$.

  \textbf{Existence and congestion of to-border flow for $X$.}
  It remains to show that for any demand vector $\mb{d}$ with
  $|\mb{d}|\le\deg_{\pp{\Y}}|_X$ there exists a demand vector $\mb{t}$ with
  $|\mb{t}|\le\alpha\deg_{\pp{\X}}|_X$ for some suitable constant $\alpha\le e$
  such that we can route a to-border $(\mb{d},\mb{t})$-flow with  congestion $\con \le 4\alpha \log (|X|/|X^{(i+1)}_e|)$ for every edge $e \in G[X]$. 
  We need to find a demand $\mb{t}$ and route the $(\mb{d},\mb{t})$-flow $f$
  inside $X$ with this congestion. 
  As $\mb{d}$ is a demand (i.e., $\sum_u \mb{d}(u) = 0$)
  and the flow $f$ routes the demand $\v{d}-\v{t}$, it follows that $\v{t}$ will be
  a demand as well (i.e., $\sum_u \v{t}(u) = 0$). Thus, it is sufficient to show that there exists a \emph{vertex
    weight vector} $\v{t}$ such there exists a $(\mb{d},\mb{t})$-flow $f$
  inside $X$ with congestion vector $\cong$.
  
  To do so we will show that \emph{(*) for every cluster $A\subseteq X$ with $A \in\X$ there
  exists a vertex weight vector $\v{t}|_A$ with
  $|\v{t}|_A| \le \alpha \deg_{\pp{\X}}|_A$ so that we can route the flow
  $(\v{d}|_A,\v{t}|_A)$ in $G[A]$ with congestion $\con$ for every edge $e \in G[A]$.}
  Note that $\v{d}$ equals $\sum_{A \in \X} \v{d}|_A$ and let
  $\v{t} := \sum_{A \in \X} \v{t}|_A$. As $\v{t}$ will be a vertex weight
  vector with $|\mb{t}|\le\alpha\deg_{\pp{\X}}|_X$, the combination of the
  resulting $(\mb{d}|_A,\mb{t}|_A)$-flows over all clusters $A \in \X$ will 
  route exactly the $(\mb{d},\mb{t})$-flow inside $X$.
  
  Fix a cluster $A\in\X$. During the construction of level $i+2$, $A$ might be
  repeatedly partitioned due to bad child events. We represent this partitioning process by  a binary tree
  $T$: the root vertex is $A$, the
  internal vertices are intermediate clusters created during the partitioning
  process, and the leaf vertices are the  level-$(i+1)$ child-clusters of $A$ in $\Y$, and, thus, in the final hierarchical decomposition. Thus
  nodes in $T$ are always clusters that are created during the construction of level $i+2$ in \algCH{}. Only the root and the 
  leaves of $T$ exist when the construction of level $i+2$ ends, internal nodes are temporary clusters with one bad child that are partitioned further in \algCH{}.
  
  To prove (*) (and \emph{not} in the algorithm) at every internal node $S$ of $T$ a flow is constructed between
  its two children, namely the bad child $U$ and the child $S \setminus U$ that only uses the edges between $U$ and $S \setminus U$ and the edges in $G[U]$. The to-border flow for $X$ will be the \emph{sum} of all these flows.
  We assume
  wlog.~that $U$ is the left child in the binary tree and say an internal
  node has \emph{left-depth} $\ell$ in $T$, if the number of left edges on its path
  to the root is $\ell$. The root $A$ has thus left-depth 0. Let $h$ denote the
  \emph{left height} of $T$, i.e., the maximum left depth of any node in $T$.
  \begin{claim}
  Let $A$ be the root of tree $T$ and let $S$ at left depth $\ell$. 
  Then $S$ has $|S|\le |A|/2^{\ell}$ and $T$ has left height at most $\log n$.
  \end{claim}
  \begin{proof}The first statement follows inductively because a bad child $U$ of a parent $P$ has
  $|U|\le|P|/2$. The second statement follows as, thus, the
  left-depth of any cluster is at most $\log_2|A|\leq\log_2 n$.
  \end{proof}

  Now by restricting $\v{d}|_A$ to a node $S$ of $T$ we receive $\v{d}|_S := (\v{d}|_A)|_S$.
  \begin{claim}\label{cla:routable}
  Let $A$ be the root of tree $T$, let $S$ be an internal node of $T$,  and let $U$ be a bad child of $S$ at left depth $\ell>0$. Then for any $\mb{s}$ with $|\mb{s}|\le\deg_{E(U,S\setminus U)}|_U$ there exists a $\mb{t}$ with
  $|\mb{t}|\le \deg_{\partial S}|_U/(3\ell\log\log n)$ such that we can route the $(\mb{s}$,$\mb{t})$-flow \textbf{in} $G[U]$ with congestion $2$.
  \end{claim}
  \begin{proof}
  During the construction of the hierarchy we obtain the bad child $U$ of a
  cluster $S$ by calling the subroutine \magicpart{}$(G,S, \X_S, 1/g_\P(S))$ on
  some cluster $S$ and we are guaranteed that the edge
  set $E(U,S\setminus U)$ is 
  $g_\P(S)$-border routable in $S$, through $U$ with congestion 2. As $S$ has left depth $\ell-1$, we have $|S|\le|A|/2^{\ell-1}$, i.e.,
  $\log(|A|/|S|)\ge\ell-1$. The parent of $S$ in the hierarchy is the level-$i$ cluster
  $X\supseteq A$, so $f_\P(S)=\log(|X|/|S|)\ge\log(|A|/|S|)$. Thus, it holds that
  $g_\P(S)=3\log\log n(1+f_\P(S))\ge3\log\log n(1+\log(|A|/|S|))\ge3\ell\log\log n$. 
    Now the definition of $g_\P(S)$-border routability guarantees that for any $\mb{s}$ with $|\mb{s}|\le\deg_{E(U,S\setminus U)}|_U$ 
  there exists a $\mb{t}$ with
  $|\mb{t}|\le \deg_{E(U,V\setminus S)}|_U/g_\P(S) \le \deg_{E(U,V\setminus S)}|_U/(3\ell\log\log n)$ such that we can route the 
 $(\mb{s}$,$\mb{t})$-flow in $G[U]$ with congestion $2$.
  \end{proof}

  \noindent
  Now we are ready to give for the proof of (*) a construction for the vertex weight vector  $\mb{t}|_A$ and explain how to route the $(\mb{d}|_A,\mb{t}|_A)$-flow inside cluster $A$ with congestion at most $4\alpha \log n$.

  Define for a left depth $\ell\in\{0,\dots,h-1\}$
  $$\alpha_\ell=\prod_{j=h-1}^\ell\Big(1+\frac{1}{(j+1)\log\log
    n}\Big)=\Big(1+\frac{1}{(\ell+1)\log\log n}\Big)\alpha_{\ell+1}\enspace,$$
  and $\alpha_{h} = 1$. Note that $\alpha_{\ell} > \alpha_{\ell + 1} \ge 1$ for $0 \le \ell < h$ and
  \begin{equation*}
  \begin{split}
  \alpha :=\alpha_0 & =\prod_{j=h-1}^0\Big(1+\tfrac{1}{(j+1)\log\log n}\Big)
        \le \exp\Big(\tfrac{1}{\log\log n}{\textstyle\sum_{j=1}^h}\tfrac{1}{j}\Big)\le
        e\enspace,
  \end{split}
  \end{equation*}
  where we used $h\le\log_2n$. 

We prove via induction over $T$ (from leaves to the root $A$) the following  claim.
 \begin{claim}
 For any node $S$ of $T$ at left depth $\ell$
 there exists a vertex weight vector $\mb{t}|_S$ with $|\mb{t}|_S|\le \alpha_\ell\deg_{\partial S}|_S$ and
  we can route the flow
  $(\mb{d}|_S, \mb{t}|_S)$ inside $S$ such that the congestion on an edge $e$ of $G[S]$ is 0 if $S$ is a leaf cluster, and the congestion is $4\alpha_\ell \log (|S|/|X^{(i+1)}_e|)$ if $S$ is a non-leaf cluster.
  \end{claim}

\begin{proof}
  Note that for any vertex weight function $\v{t}$ and any vertex set $S$, $\v{t}(v) = \v{t}|_S(v)$ for $v \in S$, we write $\v{t}$ whenever possible to simplify the notation.

  We prove the claim by induction on the tree $T$.
  For a leaf cluster $S$ (which means $S\in\Y$) we have
  $|\v{d}|_S|\le\deg_{\pp{\Y}}|_S=\deg_{\partial S}|_S\le \alpha_i \deg_{\partial S}|_S$ for any $0 \le i \le h$, so we set $ \mb{t}|_S=  \mb{d}|_S$, i.e.,  we fulfill the condition without any routing, and, thus, with congestion 0. 

Now suppose that we have
  a non-leaf cluster $S$ at some  left depth $\ell<h$ that has a bad child $U$. Further,
  assume that we inductively already found vertex weight vectors $\v{t'}|_U$ and $\v{t'}|_\sa$ and (i) a $(\mb{d}|_U, \mb{t'}|_U)$-flow with congestion 
  $4\alpha_{\ell+1} \log(|U|/|X^{(i+1)}_f|)$ for edges $f \in G[U]$ 
  and (ii) a 
  $(\mb{d}|_{S\setminus U}, \mb{t'}|_{S\setminus U})$-flow with congestion
  $4\alpha_{\ell} \log(|S \setminus U|/|X^{(i+1)}_g|)$ with $g \in G[S \setminus U])$
  so that  $|\mb{t'}_U| \le \alpha_{\ell+1}\deg_{\partial U}|_U$ and 
  $|\mb{t'}_\sa| \le \alpha_{\ell}\deg_{\partial (S\setminus U)}|_{S \setminus U}$
  (observe that the left depth of $U$ is $\ell+1$).

  We first route a $(\mb{t'}|_\sa,\mb{t^*})$-flow (with $\mb{t^*}$ defined below) from vertices of $S\setminus U$ that are incident to $U$ to their neighbors in $U$.
  For this, a vertex $v\in S\setminus U$ with $\mb{t'}(v) \ge 0$ sends
  $\alpha_\ell\deg_{E(U,S\setminus U)}(v)$ flow along its incident
  $E(U,S\setminus U)$-edges to $U$ ($v$ may send less if it is running out of ``supply'') and if $\mb{t'} (v)< 0$ $v$ receives  $\alpha_\ell\deg_{E(U,S\setminus U)}(v)$ flow ($v$ may receive less flow if its ``deficit'' becomes zero) across each edge of 
  $E(U,S\setminus U)$ that is incident to $v$.
  More formally, for $v \in \sa$, we set $\mb{t^*}(v) = \max(0, \mb{t'}(v) - \alpha_\ell\deg_{E(U,S\setminus U)}(v))$  if $\mb{t'}(v) \ge 0$ and $\mb{t^*}(v) = \min(0,\mb{t'}(v) + \alpha_\ell\deg_{E(U,S\setminus U)}(v))$ otherwise.
  Note that this can be done with congestion $\alpha_{\ell}$ on the edges $E(U,S\setminus U)$  and congestion 0 on edges with both endpoints in $U$ or both endpoints in $S \setminus U$. Also note that for $v \in \sa$,
   $|\v{t^*}(v)| \le \alpha_\ell\deg_{\partial (S\setminus U)} (v)-\alpha_\ell\deg_{E(U,S\setminus
    U)}(v)=\alpha_\ell\deg_{\partial S}(v)$, i.e.,~the flow ``left'' at $v$ corresponds to the amount of vertex weight that $\v{t_S}$ is ``allowed to put on $v$''.

\noindent    
 We define $\v{t^*}(v)$ for $v \in U$ correspondingly to reflect that it receives this flow.
   After this step  $\v{t^*}(v)$ at a vertex  $v \in U$ fulfills
\begin{equation*}
\begin{split}
  |\v{t^*}(v)| 
   &\le |\v{t'}|_U|(v) + \alpha_{\ell}\deg_{E(U,S\setminus U)}(v) 
   \le  \alpha_{\ell+1}\deg_{\partial U}(v)+\alpha_{\ell}\deg_{E(U,S\setminus U)}(v)\\
   &=\alpha_{\ell+1}\deg_{\partial S}(v)+(\alpha_{\ell}+\alpha_{\ell+1})\deg_{E(U,S\setminus U)}(v)\enspace.
\end{split}
\end{equation*}
  As $\v{t_S}$ is ``allowed to put on $v \in U$'' at most $\alpha_{\ell+1}\deg_{\partial S}(v)$ vertex weight, we reduce in a second step   $|\v{t^*}(v)|$ for each $v \in U$ to at most $\alpha_{\ell+1}\deg_{\partial S}(v)$. Recall that $U$ is a bad child at left depth $\ell+1$ . Thus, we use \cref{cla:routable} that shows for every 
   $\mb{\tilde s}$ with $|\mb{\tilde s}| \le (\alpha_{\ell}+\alpha_{\ell+1})\deg_{E(U,S\setminus U)}$ 
  there exists a vertex weight $\mb{\tilde t}$ with $|\mb{\tilde t}| \le (\alpha_{\ell}+\alpha_{\ell+1}) \deg_{\partial S}|_U/(3(\ell+1)\log\log n)$
      and also a $(\mb{\tilde s},\mb{\tilde t})$-flow in $G[U]$
 with congestion $2(\alpha_{\ell}+\alpha_{\ell+1}) \le 4 \alpha_{\ell}$. 
 Thus, we apply the claim with (a) for $v \in U$, $\v{\tilde s}(v) := \v{t^*}(v) - \alpha_{\ell+1}\deg_{\pp{S}}(v)$ if $\v{t^*}(v) >\alpha_{\ell+1}\deg_{\pp{S}}(v)$, $\v{\tilde s}(v) := \v{t^*}(v) + \alpha_{\ell+1}\deg_{\pp{S}}(v)$ if $\v{t^*}(v)< -\alpha_{\ell+1}\deg_{\pp{S}}(v)$, and (b)  for $v \not\in U$,   $\v{\tilde s}(v)=0$.
 Note that $|\mb{\tilde s}| \le \max(0, |\v{t^*}|_U| - \alpha_{\ell+1}\deg_{\pp{S}}|_U) \le (\alpha_{\ell}+\alpha_{\ell+1})\deg_{E(U,S\setminus U)}|U$, i.e., it fulfills the requirements of \cref{cla:routable}.
  Finally, we set $\mb{t}|_S(v) = \mb{t^*}(v)$ for $v \in \sa$ and $\mb{t}|_S(v) = \mb{t^*}(v) -\mb{\tilde s}(v) + \mb{\tilde t}(v)$ for $v \in U$.
 
  Thus, $|\v{t}|(v)$ at any vertex $v \in U$ is at most 

  \begin{equation*}
  \begin{split}      
  |\v{t}|(v)
    &\le | \mb{t^*}(v) -\mb{\tilde s}(v)| + |\mb{\tilde t}(v)|\\
    &\le  \Big(\alpha_{\ell+1}+\frac{\alpha_{\ell+1}+\alpha_{\ell}}{{3(\ell+1)\log\log
      n}}\Big) \deg_{\partial S}(v)\\
    &\le \Big(\alpha_{\ell+1}+\frac{\alpha_{\ell+1}}{(\ell+1)\log\log
      n}\Big) \deg_{\partial S}(v)
  = \alpha_\ell \deg_{\partial S}(v)\\
   \end{split} 
  \end{equation*}
  where we used $\alpha_\ell\le2\alpha_{\ell+1}$, and for a vertex $v \in \sa$
  it is at most $\alpha_\ell\deg_{\partial S}(v)$. This shows that a desired vertex weight vector $\v{t}|_S$ exists.
 
  Finally we analyze the congestion. The edges in $E(U,\sa)$ have no congestion
  in the recursive flows $(\mb{d}|_U, \mb{t'}|_U)$-flow and 
  $(\mb{d}|_{S\setminus U}, \mb{t'}|_{S\setminus U})$-flow, receive
  congestion $\alpha_\ell$ in step one, and no congestion in step two. Thus, they have congestion $\alpha_\ell$ in total inside $G[S]$. By the inductive assumption an edge
  $f$
  in $G[U]$ has congestion 
  $4\alpha_{\ell+1} \log(|U|/|X^{(i+1)}_f|) < 4\alpha_\ell \log(|U|/|X^{(i+1)}_f|)$ in $G[U]$ and it receives no congestion in step 1 and 
  congestion $4\alpha_\ell$ in step two. Recall that $|S| \ge 2 |U|$. Thus the total congestion of
  $f$ in $G[S]$ is
  $4 \alpha_{\ell}(1 + \log(|U|/|X^{(i+1)}_f|)) \le 4 \alpha_{\ell}\log (|S|/|X^{(i+1)}_f|).$ 
  By the inductive assumption an edge $g$ in $G[\sa]$ 
  has congestion
  $4\alpha_{\ell} \log(|S \setminus U|/|X^{(i+1)}_g|)$ in $G[\sa]$ 
  and receives no additional
  congestion in either step one or step two. Thus the total congestion of $g$ is
  still
  $4\alpha_{\ell} \log(|S \setminus U|/|X^{(i+1)}_g|) \le 4\alpha_{\ell} \log(|S|/|X^{(i+1)}_g|)$.
  It follows that we can route the flow $(\v{d}|_S, \v{t}|_S)$ inside $S$ with  congestion  $4\alpha_{\ell} \log(|S|/|X^{(i+1)}_e|)$ for every edge $e \in G[S]$.
    
\end{proof}

  Applying this claim to the root $A$ (which has left depth 0) it follows that 
  there exists a $(\mb{d}|_A,\mb{t}|_A)$-flow inside cluster $A$ for some vertex weight vector $\mb{t}|_A$ with $|\mb{t}|_A| \le \alpha \deg_{\pp{\X}}|_A$ such that the congestion on an edge $e \in G[A]$ is at most $4\alpha  \log (|A|/|X^{(i+1)}_e|) \le \CO \log (|A|/|X^{(i+1)}_e|)$. This concludes the proof of (*) and, thus, of the lemma.
\end{proof}
\bgroup\hbadness=2000
\section*{Acknowledgements}
\noindent\begin{minipage}[t]{\dimexpr\linewidth-5.5cm\relax}%
\vspace{0pt}%
\indent This research was supported by the European Research Council (ERC) under the European Union's Horizon 2020 research and innovation programme (Grant agreement No.\ 101019564), and the Austrian Science Fund (FWF) under grant DOI 10.55776/Z422.
\end{minipage}
\begin{minipage}[t]{5cm}%
\vspace{0pt}%
\includegraphics[width=5cm]{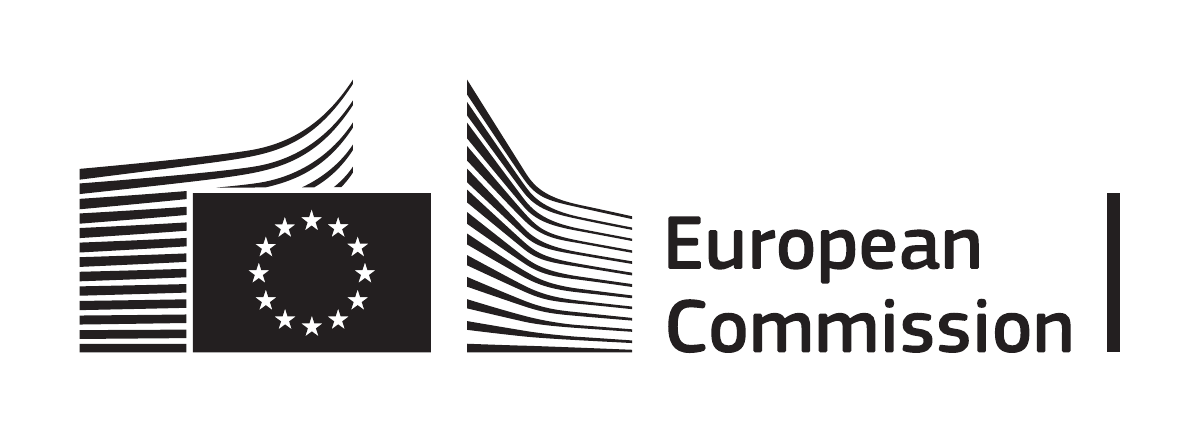}%
\end{minipage}

\smallskip
\noindent For open access purposes, the authors have applied a CC BY public copyright license to any author-accepted manuscript version arising from this submission. Views and opinions expressed are however those of the author(s) only and do not necessarily reflect those of the European Union or the European Research Council Executive Agency. Neither the European Union nor the granting authority can be held responsible for them.

This project has received funding from the Deutsche Forschungsgemeinschaft (DFG, German
Research Foundation) – 498605858.

\section*{AI Disclosure}
The algorithm and its key technical ideas are original work of the authors. AI tools were used to help revise the wording of the manuscript, to work out details of some proofs, and to check the manuscript for errors and consistency. All parts prepared with AI assistance were checked and, where necessary, rewritten by the authors. The authors take full responsibility for the contents of this paper.

\bibliographystyle{alpha}
\bibliography{references}
\egroup

\appendix
\section{Approximate Gram Representation}\label{sec:projections}

We now supply the deferred proofs from \cref{sec:eff-impl}.
The following lemma of \cite{AK16} will be helpful.

\begin{lemma}[\cite{AK16}]\label{lemma:exp-apx}
    Let $A$ be a symmetric matrix with $\|A\|_2 \leq L$ and define $p_k(A) = \sum_{i=0}^{k} \frac{A^i}{i!}$ for $k \geq 0$. Then
    \begin{enumerate}
        \item for any vector $u$, the product $p_k(A) u$ can be computed in $O(k t_A)$ time; and
        \item for all $\varepsilon > 0$ and $k \geq \max\{e^2 L, \ \ln (1/\varepsilon)\}$ it holds $\|p_k(A) - \exp(A)\|_2 \leq \varepsilon$.
    \end{enumerate}
\end{lemma}

We restate each lemma for convenience.

\approxgramlemma*
\begin{proof}
Fix $E=e^{A/2}$, $\Gamma=D_\pi^{-1/2}$, and let $\varepsilon=\gamma/C_0$ for a sufficiently large absolute constant $C_0$. 
Applying \cref{lemma:exp-apx} to $A/2$ with error tolerance $\varepsilon e^{-L/2}$ gives a $k=O(L+\log(1/\varepsilon))$ and an approximation matrix $B = p_k(A/2)$ such that $\|B-E\|_2\leq\varepsilon e^{-L/2}$.
Since $\|Eu\|\geq e^{-L/2}\|u\|$, it follows that $\|(B-E)u\|\leq\varepsilon\|Eu\|$ for all $u$. Hence, by the triangle inequality,
\begin{equation}\label{eq:Eu-Bu}
(1-\varepsilon)\|Eu\|
\leq\|Bu\|
\leq(1+\varepsilon)\|Eu\|.
\end{equation}
In particular, this holds for $u = \Gamma e_i$ and $u = \Gamma (e_i - e_j)$, where $e_i,e_j$ are unit vectors. 

Sample an independent Gaussian matrix $S \in \mathbb{R}^{r \times n}$ with entries distributed as $\mathcal{N}(0, 1/r)$ for $r = O(\ln(n/\delta)/\varepsilon^2)$ and $0<\delta<1$. We apply the Johnson--Lindenstrauss bound to the collection
\[
    \mathcal U = \{\Gamma e_i : i \in [n]\} \ \cup \ \{\Gamma (e_i - e_j) : 1 \leq i < j \leq n\},
\]
sketching the $O(n^2)$ vectors $Bu$ where $u \in \mathcal U$. With probability at least $1-\delta$, for all $u \in \mathcal U$ we thus have
\[
    (1-\varepsilon) \|Bu\|^2 \leq \|S B u\|^2 \leq (1+\varepsilon) \|Bu\|^2 . 
\]
Combining this with \cref{eq:Eu-Bu} and using $\beta_{-} = (1-\varepsilon)^3$ and $\beta_{+} = (1+\varepsilon)^3$ gives for all $u \in \mathcal U$
\begin{equation}\label{eq:jl}
    \beta_{-} \|Eu\|^2 \leq \|S B u\|^2 \leq \beta_{+} \|Eu\|^2 . 
\end{equation}
Define the vectors $z_i=SB\Gamma e_i$ for $i\in[n]$, which will yield the $\wv_i$ vectors after a suitable scaling. For this let $h=\sum_i\pi(i)\|z_i\|^2$ and $h_0=\operatorname{Tr}(e^A)$.
Since $\Gamma e_i=e_i/\sqrt{\pi(i)}$, we have
\[
    \sum_i\pi(i)\|E\Gamma e_i\|^2
    =\sum_i\|Ee_i\|^2
    =\operatorname{Tr}(E^\top E)=h_0.
\]
Multiplying the bounds of \cref{eq:jl} by $\pi(i)$  for $u=\Gamma e_i$ and
summing over all $i$ therefore gives
$
    \beta_-h_0\leq h\leq\beta_+h_0
$.
Define the returned vectors by
\[
    \widetilde v_i:=\sqrt{\frac{\Pi}{h}}\,z_i.
\]
Note that this scaling ensures
$
    \sum_i\pi(i)\|\widetilde v_i\|^2
    =\frac{\Pi}{h}\sum_i\pi(i)\|z_i\|^2=\Pi,
$
as desired for the oracle implementation.
For the analysis, we may choose $v_i=\sqrt{\Pi/h_0}\,E\Gamma e_i$
as a Gram representation of $X$, since all Gram representations
have the same norms and pairwise distances. The bounds for
$u=\Gamma(e_i-e_j)$ give
\begin{align*}
    \|\widetilde v_i-\widetilde v_j\|^2
    &=\frac{\Pi}{h}\|SB\Gamma(e_i-e_j)\|^2\\
    &\leq\frac{\Pi}{\beta_-h_0}\,
        \beta_+\|E\Gamma(e_i-e_j)\|^2\\
    &=\frac{\beta_+}{\beta_-}\|v_i-v_j\|^2.
\end{align*}
The lower bound follows similarly, so
\[
    \frac{\beta_-}{\beta_+}\|v_i-v_j\|^2
    \leq\|\widetilde v_i-\widetilde v_j\|^2
    \leq\frac{\beta_+}{\beta_-}\|v_i-v_j\|^2.
\]
Consequently,
\[
    \big|\|\widetilde v_i-\widetilde v_j\|^2-\|v_i-v_j\|^2\big|
    \leq\left(\frac{\beta_+}{\beta_-}-1\right)
        \|\widetilde v_i-\widetilde v_j\|^2.
\]
Since
\[
    \frac{\beta_+}{\beta_-}-1
    =\left(\frac{1+\varepsilon}{1-\varepsilon}\right)^3-1
    =O(\varepsilon)\leq\gamma
\]
for sufficiently large $C_0$, this proves the distance guarantee.
The norm guarantee follows by the same argument with $u=\Gamma e_i$.

Finally, note that $B$ need not be formed explicitly. By symmetry,
$SB=(p_k(A/2)S^\top)^\top$, so we can compute $SB$ by evaluating
$p_k(A/2)$ on each of the $r$ columns of $S^\top$.
This uses $O(rk)$ matrix-vector products with $A$ and $O(nrk)$
extra work. Column scaling by $\Gamma$ and
the common normalization then take $O(nr)$ operations.
Taking $\delta=n^{-c}$ for a sufficiently large constant $c$ gives
high probability. Since $\varepsilon=\gamma/C_0$ and
$\gamma^{-1}=\log^{O(1)}n$, we have
\[
\begin{aligned}
 r&=O(\gamma^{-2}\log n)=\log^{O(1)}n,\\
 k&=O(L+\log(1/\gamma))=\log^{O(1)}n.
\end{aligned}
\]
Thus the total running time is $O((t_A+n)rk)=\tO(t_A+n)$.
\end{proof}

\relaxedoraclelemma*
\begin{proof}
Let $\bar{Z}=\frac1T\sum_{t=1}^T Z^{(t)}$.
Applying the regret bound from
\Cref{theorem:mmw} with matrices
$P^{(t)}=\frac1\Pi D_\pi^{1/2}X^{(t)}D_\pi^{1/2}$ and
$M^{(t)}=\frac1\rho D_\pi^{-1/2}Z^{(t)}D_\pi^{-1/2}$,
and rearranging gives
\[
\lambda_{\min}\left(
D_\pi^{-1/2}\bar{Z}D_\pi^{-1/2}
\right)
\ge
\frac1{T\Pi}\sum_{t=1}^T
Z^{(t)}\bullet X^{(t)}
-\rho\Big(\eta+\frac{\ln n}{\eta T}\Big)\enspace.
\]
By the relaxed oracle condition, the first term on the RHS is at least
$-\alpha/(10\Pi)$. Choosing $\eta$ and $T$ such that
\(
\rho(\eta+\frac{\ln n}{\eta T})
\le\frac{\alpha}{10\Pi},
\)
gives
\(
\bar{Z}\succeq-\tfrac{\alpha}{5\Pi}D_\pi.
\)
Let $\bar{y}$ be the average of the dual solutions
returned by the oracle. Since
$b^\top y^{(t)}\ge\alpha$ in every iteration, we have
$b^\top\bar{y}\ge\alpha$. Since $F^{(t)}\preceq C_{\mathrm{final}}$
for every $t$, we have
\[
\Cfin-\textstyle\sum_j\bar{y}_jA_j
\succeq\bar{Z}
\succeq-\frac{\alpha}{5\Pi}D_\pi.
\]
Increasing the multiplier of the constraint
$(-D_\pi)\bullet X\ge-\Pi$ by an additive value of $\alpha/(5\Pi)$
therefore yields a feasible dual solution, whose objective
value is at least
$\alpha-\frac{\alpha}{5}=\frac{4\alpha}{5}$.
\end{proof}

\approxoraclelemma*
\begin{proof}
Generate vectors $(\wv_i)_i$ with Gram matrix $\widetilde{X}$ according to \cref{lem:apx-gram} for a value $\gamma$ to be chosen below and run the oracle using that $\widetilde{X}$. Note that all guarantees not involving $X$ remain intact. In particular, nonnegativity of the multipliers, feasibility
of $F$, the width bounds, and the cut and added-capacity guarantees
remain valid. Also returned cuts require no further analysis. The goal is to show $Z \bullet X \geq -\alpha/10$ and $t_Z = \tO(m + n)$ for all return cases.

We group successful responses into three types.

\medskip\noindent
\textbf{Centering responses.}
In Case A, the feedback matrix is set as
$Z=(5\alpha/\Pi^2)J_\pi-(\alpha/\Pi)D_\pi$ and we have that 
$J_\pi\bullet\widetilde X\geq\Pi^2/5$.
Since $J_\pi=\pi\pi^\top$ and $\sum_i\pi(i)\|v_i\|^2=\Pi$,
expanding the squared distances gives
\[
\begin{aligned}
 \sum_{i,j}\pi(i)\pi(j)\|v_i-v_j\|^2
 &=2\Pi\sum_i\pi(i)\|v_i\|^2
   -2\sum_{i,j}\pi(i)\pi(j)\langle v_i,v_j\rangle\\
 &=2\Pi^2-2J_\pi\bullet X.
\end{aligned}
\]
The same identity holds for $(\wv_i)_i$ and $\widetilde X$, since its weighted trace is also $\Pi$.
Subtracting the two identities cancels the $2\Pi^2$
terms, and the distance guarantee of \cref{lem:apx-gram} yields
\[
\begin{aligned}
 |J_\pi\bullet X-J_\pi\bullet\widetilde X|
 &=\frac12\left|\sum_{i,j}\pi(i)\pi(j)
   \bigl(\|\widetilde v_i-\widetilde v_j\|^2-\|v_i-v_j\|^2\bigr)\right|\\
 &\leq\frac12\sum_{i,j}\pi(i)\pi(j)
   \left|\|\widetilde v_i-\widetilde v_j\|^2-\|v_i-v_j\|^2\right|\\
 &\leq\frac{\gamma}{2}\sum_{i,j}\pi(i)\pi(j)
   \|\widetilde v_i-\widetilde v_j\|^2\\
 &=\gamma\bigl(\Pi^2-J_\pi\bullet\widetilde X\bigr)
 \leq\gamma\Pi^2.
\end{aligned}
\]
The last inequality uses
$J_\pi\bullet\widetilde X=\|\sum_i\pi(i)\widetilde v_i\|^2\geq0$.
Consequently,
\[
\begin{aligned}
 Z\bullet X
 &=\frac{5\alpha}{\Pi^2}J_\pi\bullet X-\alpha\\
 &\geq\frac{5\alpha}{\Pi^2}
   \bigl(J_\pi\bullet\widetilde X-\gamma\Pi^2\bigr)-\alpha\\
 &\geq-5\gamma\alpha\geq-\alpha/10
\end{aligned}
\]
for $\gamma\leq1/50$.

\medskip\noindent
\textbf{Flow responses.}
Cases B1 and B2b, as well as the flow outcome of Case C, produce a flow
response. Consider the feasible flow $\mathcal F$ underlying such a response. The identity
$\sum_p f_pT_p=F-D_{\mathcal F}$ gives
$Z=D_{\mathcal F}-(\alpha/\Pi)D_\pi$.
The flow-response guarantee on the approximate input, together with
$D_\pi\bullet\widetilde X=\Pi$, gives
\[
 0\leq Z\bullet\widetilde X
 =D_{\mathcal F}\bullet\widetilde X-\alpha.
\]
Since the demand weights are nonnegative, the distance guarantee gives
\[
\begin{aligned}
 D_{\mathcal F}\bullet X
 &=\sum_{i<j}\mathcal F_{ij}\|v_i-v_j\|^2\\
 &\geq(1-\gamma)\sum_{i<j}\mathcal F_{ij}
   \|\widetilde v_i-\widetilde v_j\|^2\\
 &=(1-\gamma)D_{\mathcal F}\bullet\widetilde X
 \geq(1-\gamma)\alpha.
\end{aligned}
\]
Using $D_\pi\bullet X=\Pi$, we conclude that
\[
 Z\bullet X=D_{\mathcal F}\bullet X-\alpha
 \geq-\gamma\alpha\geq-\alpha/10
\]
for $\gamma\leq1/10$.
The flow outcome of Case C has the same form after the conversion in
\cref{sec:translate}, since contracting a demand graph again yields a
demand graph with nonnegative weights. Thus the same argument applies.

\medskip\noindent
\textbf{Violating-sequence responses.}
We now analyze the remaining case, when Case C returns a response based on the violating-sequence construction of \cite{Kol24} in \cref{theorem:kol}.

Consider the reduction graph $H$ of \cref{sec:reduction-graph} and let $z:=|V(H)|=\Theta(n)$, $\alpha_H:=\alpha/R^2$, and let
$\widetilde X_H$ be the Gram matrix used in the reduction, based on the approximate vectors.
Writing $\widetilde T_q$ for the path inequality matrix on $H$, the
response has $F_H=0$ and nonnegative multipliers
$(g_q)_{q\in\mathcal P_z}$ such that
$ Q_H=\sum_{q\in\mathcal P_z}g_q\widetilde T_q$ and $Q_H\bullet\widetilde X_H\leq-\alpha_H$.
By construction, every sequence $q$ with $g_q>0$ lies entirely in $A_H$ and satisfies
$\widetilde T_q\bullet\widetilde X_H\leq-\Delta/2$, where
$\Delta=\Theta(\sqrt{\kappa/\log z})$ \cite{Kol24}.

We compare this response with the exact vectors before translating
the certificate to $G$.
Recall that for a copy $h$ of $i\in A'$, the original vectors are given as $x_h=(v_i-v_{i_0})/R$, for $i \in A'$ and $x_h = 0$ otherwise. We accordingly define $\widetilde x_h=(\widetilde v_i-\widetilde v_{i_0})/R$, for $i \in A'$ and $\widetilde x_h = 0$, such that $\widetilde{X}_H$ is the Gram matrix of the $\widetilde x_h$ vectors.
Note that the multiplicative distance error bound of \cref{lem:apx-gram}
also applies to the terminal vectors $x_h$ and $\widetilde x_h$,
because the common translation cancels in their differences and
scaling by $1/R$ preserves the relative error.

For a sequence $q=(q_1,\ldots,q_k)$ with $g_q>0$, write
\[
 s_q=\sum_{\ell=1}^{k-1}
       \|\widetilde x_{q_\ell}-\widetilde x_{q_{\ell+1}}\|^2,
 \qquad
 d_q=\|\widetilde x_{q_1}-\widetilde x_{q_k}\|^2.
\]
As noted above, the output guarantees give $\widetilde{T}_q \bullet \widetilde X_H = s_q-d_q\leq-\Delta/2$, while the norm
bound $\|\widetilde x_h\|^2\leq2$ on $A_H$ gives $d_q\leq8$.
Since $s_q\leq d_q$, the distance guarantee yields
\[
\begin{aligned}
 \widetilde T_q\bullet X_H
 &\leq s_q-d_q+\gamma(s_q+d_q)\\
 &\leq s_q-d_q+16\gamma\\
 &\leq\tfrac9{10}(s_q-d_q)
 =\tfrac9{10}\widetilde T_q\bullet\widetilde X_H
\end{aligned}
\]
for $\gamma\leq\Delta/320$, where the last inequality uses
$16\gamma\leq\Delta/20\leq-(s_q-d_q)/10$.
Summing with the nonnegative weights $g_q$ gives
\[
 Q_H\bullet X_H
 = \sum_{q\in\mathcal P_z}g_q\widetilde T_q \bullet X_H
 \leq \tfrac9{10} \sum_{q\in\mathcal P_z}g_q\widetilde T_q \bullet \widetilde X_H
 =\tfrac9{10}Q_H\bullet\widetilde X_H
 \leq-\tfrac9{10}\alpha_H.
\]
We apply the conversion of \cref{sec:translate} with the original
multipliers. The resulting certificate $Q_G$ satisfies
\[
 Q_G\bullet X=R^2Q_H\bullet X_H
 \leq-\tfrac9{10}R^2\alpha_H=-\tfrac9{10}\alpha.
\]
Consequently, $Z=-(\alpha/\Pi)D_\pi-Q_G$ satisfies
$Z\bullet X\geq-\alpha/10$.

\paragraph{Choice of accuracy and running time.}
Since $z=\Theta(n)$ and $\kappa\geq c_1/\log n$, we have
$\Delta=\Omega(1/\log n)$. We may therefore choose
$\gamma=c_\gamma/\log n$ for a sufficiently small constant
$c_\gamma>0$ such that
$\gamma\leq\min\{1/100,\Delta/320\}$.
This meets the accuracy requirements of all three response types,
so $Z\bullet X\geq-\alpha/10$. Moreover,
$\gamma^{-1}=O(\log n)$, as required by \cref{lem:apx-gram}.

It remains to bound $t_Z$. Write $m$ for the number of edges in
the current graph. 
For a flow response, only the endpoint pairs of a path decomposition and their amounts are
needed, not the paths themselves. Such an endpoint-only decomposition with at most $m$ pairs can
be computed in $O(m\log n)$ time using dynamic trees~\cite{ST81}, giving $O(m+n)$ weighted demand
edges.
The violating-sequence construction represents $Q_H$ as a linear
combination of $\tO(z)=\tO(n)$ unit-edge Laplacians. The conversion to $G$ only maps
the endpoints of these terms, so their number does not increase.

Hence, our feedback matrices consist of a linear combination of at most $O(\polylog n)$ matrices of two types: either (type 1) matrices (such as $F, D_\pi,$ and $T_p$) with $\widetilde O(m+n)$ non-zero entries; or (type 2) the matrix $\mb{J}_\pi = \pi \pi^\top$.
Multiplying a vector $u$ with a matrix of (1) the first type can be done in time $\widetilde O(m+n)$ as only the non-zero element in a row need to be added up, and (2) multiplying a vector $u$ with a matrix of the second type can be done in time $O(n)$ by first multiplying $\pi^\top u$ and then multiplying the resulting scalar with $\pi$.

It follows that $t_Z=\tO(m+n)$ in all cases.

\end{proof}

\end{document}